\documentclass[a4paper,11pt]{article}
\usepackage{jheppub}
\usepackage{lineno}
  
\usepackage{amsmath}
\usepackage{xr-hyper} 
\usepackage{hyperref}
\usepackage{bookmark}
\usepackage{mathtools}
\usepackage{bbm}
\usepackage{cleveref}
\usepackage{esint}
\crefformat{equation}{(#2#1#3)}
\crefrangeformat{equation}{(#3#1#4--#5#2#6)}
\crefmultiformat{equation}{(#2#1#3}{, #2#1#3)}{, #2#1#3}{, #2#1#3)}
\crefname{section}{Section}{Sections}
\Crefname{section}{Section}{Sections}
\crefname{table}{Table}{Tables}
\Crefname{table}{Table}{Tables}
\crefname{figure}{Figure}{Figures}
\Crefname{figure}{Figure}{Figures}
\crefname{appendix}{Appendix}{Appendices}
\Crefname{appendix}{Appendix}{Appendices}

\usepackage{textcomp}
\usepackage[T1, T2A]{fontenc}
\usepackage[russian, english]{babel}
\usepackage{amsmath, amssymb}
\usepackage{physics}
\usepackage{tensor}
\usepackage{color}
\usepackage{enumerate}
\usepackage{subcaption}
\usepackage{graphicx}
\usepackage{etoolbox}
\usepackage{ifthen}
\usepackage{pifont}
\usepackage[nodayofweek,level]{datetime}
\usepackage{fontawesome}
\usepackage{varwidth}
\usepackage{cancel}
\usepackage[table]{xcolor}
\usepackage{amsmath,amssymb}
\usepackage{graphicx}
\usepackage{tikz}
\usepackage{multirow}
\usepackage{placeins}
\definecolor{solA}{rgb}{0.368,0.507,0.710}
\definecolor{solB}{rgb}{0.881,0.611,0.142}
\definecolor{solC}{rgb}{0.560,0.692,0.195}
\definecolor{solD}{rgb}{0.923,0.386,0.209}
\definecolor{solE}{rgb}{0.528,0.471,0.701}
\definecolor{solF}{rgb}{0.772,0.432,0.102}
\definecolor{solG}{rgb}{0.364,0.619,0.782}
\definecolor{solH}{rgb}{1,0.75,0}
\newcommand{\swatch}[1]{\tikz[baseline=-0.55ex]\fill[#1,draw=black!60,line width=0.3pt] (0,-2.5pt) rectangle (12pt,2.5pt);}

\DeclareMathAlphabet{\mathpzc}{OT1}{pzc}{m}{it}

\newcommand{\iu}{\ensuremath{\mathrm{i}}}
\newcommand{\eu}{\ensuremath{\mathrm{e}}}

\usepackage{bbm}

\title{\boldmath Hyperbolic black holes and twisted SCFTs}

\author[a]{Vasil Dimitrov,}
\author[b]{Akshat Pandey,}
\author[b]{and Nikolay Bobev}
\affiliation[a]{INRNE, Bulgarian Academy of Sciences, Tsarigradsko Chaussee 72, 1784 Sofia, Bulgaria}
\affiliation[b]{Institute for Theoretical Physics and Leuven Gravity Institute, KU Leuven, Celestijnenlaan 200D, B-3001 Leuven, Belgium}
\emailAdd{vasild@inrne.bas.bg, apandey.physics@gmail.com, nikolay.bobev@kuleuven.be}

\abstract{We construct new solutions of 5d $\mathcal{N}=4$ gauged supergravity which describe static black holes with horizons given by a hyperbolic 3-manifold $\Sigma$. The solutions feature an ${\rm SU(2)}\times {\rm U}(1)$ gauge field and scalar hair. These backgrounds are in general non-supersymmetric and their on-shell action is fully determined by the behavior of the supergravity fields at the horizon and near the AdS$_5$ asymptotic boundary. This facilitates the analysis of their thermodynamics which we present in detail. For special values of the parameters the supergravity backgrounds in Euclidean signature are regular, supersymmetric and have an $S^1\times \Sigma$ boundary. These supersymmetric solutions are holographically dual to the topologically twisted index of the dual 4d $\mathcal{N}=2$ SCFT on $S^1\times \Sigma$. We find that the logarithm of the index takes a simple form in terms of the $a$-anomaly of the large $N$ SCFT, the hyperbolic volume and the Chern--Simons invariant of $\Sigma$. The modulus of this supergravity expression for the index is in perfect agreement with QFT results for 4d $\mathcal{N}=2$ theories of class $\mathcal{S}$, and its phase with the gravity saddles of M5-branes wrapped on $\Sigma$. More generally, our results apply to all string and M-theory setups that admit an AdS$_5$ vacuum with $\mathcal{N}=2$ supersymmetry, including the familiar example of AdS$_5\times S^5$ and its dual $\mathcal{N}=4$ SYM theory.}

\begin{document}
\maketitle
\flushbottom 

\section{Introduction}\label{sec:intro}
At large $N$ the partition function of a holographic superconformal field theory (SCFT) on a compact space is the exponential of minus the on-shell action of a gravitational saddle. When the background preserves supersymmetry and has an $S^1$ factor in the boundary of anti-de Sitter space (AdS), the partition function becomes an index, which can often be computed exactly in the field theory. Over the last decade this has made it possible to count the microstates of supersymmetric black holes in AdS from the dual SCFT \cite{Benini:2015eyy,Cabo-Bizet:2018ehj,Choi:2018hmj,Benini:2018ywd}, see \cite{Zaffaroni:2019dhb,Cassani:2025sim} for reviews.

On the gravity side a well-trodden route leads there in three steps \cite{Cabo-Bizet:2018ehj,Cassani:2019mms,Bobev:2020pjk,Bobev:2025xan,Bobev:2026jqd}. One first constructs the thermal black holes, real Lorentzian solutions with a temperature and chemical potentials, and derives their thermodynamics. One then imposes supersymmetry at finite $\beta$. The supersymmetric solutions are no longer thermal states but rather (complex) saddles of the Euclidean path integral, Euclidean black saddles \cite{Bobev:2020pjk}, whose on-shell action gives the index at large $N$. Finally, the limit $\beta\to\infty$ leads to real extremal supersymmetric black holes, whose entropy is determined by the index\footnote{Supersymmetric indices count ground states with signs, i.e. they are not in general equal to the total number of supersymmetric states. Nevertheless in many string theory and supergravity setups the two objects are equal, at least to leading order, in the limit of large charges.}.

 In this paper we follow this route for 4d $\mathcal N=2$ SCFTs on $S^1\times\Sigma$, with $\Sigma=\mathbb H^3/\Gamma$ a compact hyperbolic 3-manifold. In this setup supersymmetry can be preserved by implementing a topological twist with the $\text{SU}\qty(2)_R$ R-symmetry, and this twist admits a one-parameter family of deformations. The supersymmetric partition function on this background is a twisted index, and it behaves differently from the better known example of a topologically twisted 4d SCFT on $T^2 \times C_{\mathfrak{g}}$ with $C_{\mathfrak g}$ a compact Riemann surface. In the latter case one can use anomaly matching between the 4d SCFT and the IR 2d SCFT on $T^2$ to deduce the large $N$ behavior of the index in terms of the Euler characteristic of $C_{\mathfrak g}$ and the conformal and 't Hooft anomalies of the 4d SCFT \cite{Hosseini:2016cyf,Hosseini:2020vgl,Bobev:2026jqd}. Reducing the 4d theory on a 3-manifold instead leaves a one-dimensional effective theory at low energies and thus one cannot invoke anomaly inflow to determine the IR physics. One could perhaps expect that supersymmetric localization of the 4d SCFT on $S^1\times\Sigma$ can be used to evaluate the index of interest but we are not aware of any general analysis to this end in the literature. We therefore resort to supergravity to analyze the large $N$ limit of the index. To this end we are motivated by the work of Nieder and Oz \cite{Nieder:2000kc} who found a 5d supersymmetric black hole solution with an $\text{AdS}_2\times\Sigma$ horizon. Its entropy is $\mathsf a\,\mathrm{Vol}_\Sigma/\pi$ \cite{Bobev:2017uzs}, with $\mathsf a$ the conformal anomaly and $\mathrm{Vol}_\Sigma$ the hyperbolic volume of $\Sigma$. By Mostow rigidity the hyperbolic volume is a topological invariant, but unlike the Euler characteristic it is not a characteristic number, and thus cannot be immediately obtained by integrating an anomaly polynomial. One of the main results of our analysis is to generalize this supergravity solution to Euclidean signature and thus construct the relevant supergravity saddle dual to the topologically twisted index on $S^1\times\Sigma$.
 
On the field theory side the twisted index on $S^1\times\Sigma$ is known at large $N$ for the theories of class $\mathcal S$ \cite{Gaiotto:2009we}, obtained from $N$ M5-branes on a Riemann surface $C_{\mathfrak g}$. No localization formula is available for the 4d twisted index on a hyperbolic 3-manifold, and Bae, Gang and Lee computed it from the 6d $\mathcal N=\qty(2,0)$ theory on $S^1\times C_{\mathfrak g}\times\Sigma$ instead \cite{Bae:2019poj}. Its partition function is expected not to change as the two factors are resized. Shrinking $\Sigma$ rather than $C_{\mathfrak g}$ then gives a 3d $\mathcal N=2$ theory of class $\mathcal R$ on $S^1\times C_{\mathfrak g}$ \cite{Dimofte:2011ju,Dimofte:2011py}, whose twisted index the 3d--3d correspondence expresses through torsions of flat $\text{SL}\qty(N,\mathbb C)$ connections on $\Sigma$ \cite{Gang:2018hjd,Gang:2019uay}. At large $N$ two flat connections are expected to dominate. They give $\log\abs{Z}\simeq\mathsf a\,\mathrm{Vol}_\Sigma/\pi$, the entropy of Nieder and Oz, and leave the relative phase of the two contributions undetermined \cite{Bae:2019poj}. The index does not depend on $\beta$, so no Cardy-like limit is available to fix the phase independently. The same 3d class $\mathcal{R}$ theory has its own gravity dual, the 4d gauged supergravity arising from M5-branes on $\Sigma$ \cite{Pernici:1984nw,Gauntlett:2000ng}, in which the index is described by two Euclidean Bolt saddles \cite{Toldo:2017qsh,Gang:2018hjd,Gang:2019uay}. Choi, Gang and Kim showed that their actions differ by a phase, which comes from a purely imaginary $\vartheta$-term and is set by the Chern--Simons invariant $\mathrm{cs}_\Sigma$ \cite{Choi:2020baw}, see also \cite{Genolini:2021qbi}. Together with the volume, $\mathrm{cs}_\Sigma$ makes up the complex volume of $\Sigma$.

We work in Romans' $\mathcal N=4^+$ $\text{SU}\qty(2)\times\text{U}\qty(1)$ gauged supergravity \cite{Romans:1985ps}. It is the universal sector of the holographic duals of 4d $\mathcal N=2$ SCFTs: a consistent truncation of type IIB supergravity on $S^5$ \cite{Lu:1999bw} and of every supersymmetric $\text{AdS}_5$ solution of eleven-dimensional supergravity with sixteen supercharges \cite{Gauntlett:2007sm}, the duals of class $\mathcal S$ \cite{Gaiotto:2009gz} among them. Our solutions therefore describe every such SCFT at large $N$.

Our black holes have boundary $\mathbb R_t\times\Sigma$. The $\text{SU}\qty(2)$ gauge field realizes the twist, deformed by the one radial function $\upsilon$ that the symmetries of $\Sigma$ allow, and the $\text{U}\qty(1)$ gauge field is electric\footnote{This ansatz is similar to the one in \cite{Radu:2006va}, where such black hole solutions are studied numerically.}. We construct the thermal black holes numerically on a compact $\Sigma$. They are real Lorentzian solutions with a regular horizon, and they form a four-parameter family, labeled by the temperature, the electric potential $\Phi$, the source of the scalar field in the 5d theory and the boundary value $\upsilon_0$ of the deformation. The value $\upsilon_0=0$ corresponds to the pure topological twist on $\Sigma$.

Although the solutions are numerical, their thermodynamics is analytic in the boundary and horizon data. The reason is a localization of the on-shell action that is a feature of these supergravity solutions even in the absence of supersymmetry. On our ansatz the field equations reduce to a one-dimensional radial problem, and the radial Lagrangian scales homogeneously under a rescaling of time. On shell it is therefore a total derivative, and the action is the sum of a contribution from the horizon and one from the boundary, for every solution within the ansatz.

The Chern--Simons coupling between the $\text{U}\qty(1)$ one-form $B$ and the $\text{SU}\qty(2)$ two-forms $F^I$, $B\wedge F^I\wedge F^I$, adds a subtlety. It gives two notions of electric charge, Maxwell and Page \cite{Marolf:2000cb}, and two on-shell actions that differ by a boundary term, each obeying the quantum statistical relation with one of the two charges. The quantization of the charge of the $\text{U}\qty(1)_r$ R-symmetry, dual to $B$, selects the Page charge, and with it the action that carries the Chern--Simons invariant of $\Sigma$. The twist is an $\text{SU}\qty(2)$ connection on a trivial bundle, so no patches are needed. This is unlike the black strings of \cite{Bobev:2026jqd}, where the twist is a $\text{U}\qty(1)$ flux.

For special values of the parameters the solutions preserve supersymmetry. This can be analyzed order by order near the AdS boundary and near the horizon. Supersymmetry  fixes two of the four sources near the AdS boundary. The source of the scalar is set by $\upsilon_0$, and the electric potential must satisfy
\begin{align}\label{eq:introsusy}
  \beta\qty(\Phi-\Phi_*)=\pm\frac{2\pi\iu}g\,,
\end{align}
with $\Phi_*$ a real shift proportional to $\upsilon_0$. No solution with real $\beta$ and real $\Phi$ obeys this, so the supersymmetric solutions are complex, and the language of thermodynamics applies to them only formally. The parameter $\beta$, the potential and the area of the horizon are complex, and $\beta$ is not the inverse of a physical temperature. The entropy and the charges are defined by the quantum statistical relation. These are the Euclidean black saddles described above, and their action is minus the logarithm of the supersymmetric partition function at large $N$. We find them analytically where the $\text{SU}\qty(2)$ connection is flat. In general we construct them numerically, in two steps. We first solve on a real section of the complexified equations, on which the metric and the scalar are real and the gauge fields are imaginary. We then continue the horizon data into the complex plane, until $\upsilon_0$ is real.

The on-shell action of the supersymmetric saddles with the Page charge splits as $I_{\text P}=\mathcal I_{\text P}+\beta\,\mathcal E_{\text P}$, into a part independent of $\beta$ and a part linear in it. For every $\upsilon_0$ at which we construct the saddles we find
\begin{align}\label{eq:introIP}
  \mathcal I_{\text P}=-\frac{\mathsf a}{\pi}\qty(\mathrm{Vol}_\Sigma\mp\iu\,\mathrm{cs}_\Sigma)\,,
\end{align}
minus $\mathsf a/\pi$ times the complex volume of $\Sigma$ or its conjugate, which is the Chern--Simons functional of a flat $\text{SL}\qty(2,\mathbb C)$ connection. The derivation is analytic once a regular supersymmetric horizon exists, so we expect it to hold for every $\upsilon_0$. The phase enters through the Page charge, and the on-shell action with the Maxwell charge misses it. This is one of our main results. It can be compared with the literature on wrapped M5-branes in two ways. The modulus of the index agrees with the large $N$ twisted index of class $\mathcal S$ theories \cite{Bae:2019poj}, which is a field theory result. The full expression, phase included, equals the actions of the two Bolt saddles of Choi, Gang and Kim \cite{Choi:2020baw}. This second agreement is between two gravity computations, related by the 6d argument above. Our computation uses only the 5d theory, so it gives the phase for every holographic 4d $\mathcal N=2$ SCFT. In field theory the phase has so far been conjectured and checked in examples in \cite{Choi:2020baw}.

The part linear in $\beta$ calls for some care, and we treat it separately in \cref{sec:anomalies,sec:Escheme}. It vanishes at the pure twist, but not for $\upsilon_0\neq0$, although the index is not expected to depend on $\upsilon_0$. Such a term is $\beta$ times a local functional of the sources on $S^1\times\Sigma$, which a finite counterterm can shift. Similar terms in other holographic computations are shifted by finite curvature counterterms \cite{Cassani:2019mms}, and have been removed by tuning them \cite{Hong:2026xmu,Bobev:2025xan}, or traded for the supersymmetric Casimir energy by boundary terms that are not both diffeomorphism and gauge invariant \cite{BenettiGenolini:2016qwm,BenettiGenolini:2016tsn}. We do not follow this route but adopt the logic of \cite{Papadimitriou:2017kzw,Ntokos:2021duk} and show that $\mathcal E_{\text P}$ is accounted for by anomalies. Read as the rate of a Weyl rescaling along the circle, $\upsilon_0$ maps the boundary to a cone over $\Sigma$, on which the twisted theory is topological \cite{BenettiGenolini:2017zmu}. The rescaling picks up the $\mathsf a$-anomaly \cite{Komargodski:2011vj} while the $R$-symmetry rotation that glues the two ends of the shell is related to the mixed anomaly between $\text{U}\qty(1)_r$ and $\text{SU}\qty(2)_R$.

In the limit $\beta\to\infty$ we construct the BPS black holes directly from their extremal horizon. We find numerically a real one-parameter family that deforms the solution of Nieder and Oz \cite{Nieder:2000kc} by any real $\upsilon_0$, with the same $\text{AdS}_2\times\Sigma$ horizon and the same entropy. Their Page charge is consistent with the limit $\beta\to\infty$ of that of the saddles. At $\upsilon_0=0$ we recover the solution of Nieder and Oz. At large $\upsilon_0$ the flows linger near a supersymmetric Lifshitz fixed point with dynamical exponent $z=\sqrt7-1$. 

The paper is organized as follows. \Cref{sec:theory,sec:setup} present the theory, the ansatz, the charges and the radial problem, including the localization of the action. \Cref{sec:thermal,sec:thermo} construct the thermal black holes and derive their thermodynamics. \Cref{sec:susy} imposes supersymmetry and constructs the complex saddles, \cref{sec:holo} gives their holographic interpretation, and \cref{sec:bps} takes the BPS limit. We conclude in \cref{sec:discussion}. The appendices collect our conventions and discuss finite counterterms.

\section{The theory}\label{sec:theory}
We work with the 5d $\mathcal{N} = 4$ $\text{SU}\qty(2) \times \text{U}\qty(1)$ gauged supergravity constructed by Romans \cite{Romans:1985ps}. The field content is
\begin{center}
\renewcommand{\arraystretch}{1.3}
\begin{tabular}{llll}
\hline
& field & & $\text{SU}\qty(2)\times\text{U}\qty(1)$\\
\hline
\multirow{5}{*}{bosons} & $g_{\mu\nu}$ & metric & $\mathbf 1_0$\\
& $X>0$ & real scalar & $\mathbf 1_0$\\
& $A^I$, $I=1,2,3$ & $\text{SU}\qty(2)$ gauge field & $\mathbf 3_0$\\
& $B$ & $\text{U}\qty(1)$ gauge field & $\mathbf 1_0$\\
& $\mathcal A^{\mathfrak a}$, $\mathfrak a=1,2$ & two real 2-forms & $\mathbf 1_{+1}$ (as $\mathcal A^1+\iu\mathcal A^2$)\\
\hline
\multirow{2}{*}{fermions} & $\psi_\mu$ & gravitini & $\mathbf 2_{+1/2}\oplus\mathbf 2_{-1/2}$\\
& $\chi$ & dilatini & $\mathbf 2_{+1/2}\oplus\mathbf 2_{-1/2}$\\
\hline
\end{tabular}
\end{center}
The bold number is the $\text{SU}\qty(2)$ representation, and the subscript is the $\text{U}\qty(1)$ charge in units of $g_1$, the coupling to $B$. Only the two 2-forms and the fermions are charged. The 2-forms $\mathcal A^1$ and $\mathcal A^2$ are $\text{SU}\qty(2)$ singlets that the $\text{U}\qty(1)$ rotates into each other, so their complex combination $\mathcal A^1+\iu\mathcal A^2$ has charge $+1$. The gravitini and the dilatini each transform in the $\mathbf 4$ of the R-symmetry $\text{USp}\qty(4)$, which under its subgroup $\text{SU}\qty(2)\times\text{U}\qty(1)$ splits into two $\text{SU}\qty(2)$ doublets of opposite charge, $\mathbf 4\to\mathbf 2_{+1/2}\oplus\mathbf 2_{-1/2}$. The gauged $\text{SU}\qty(2)\times\text{U}\qty(1)$ is thus a subgroup of the R-symmetry, and the gauge fields $A^I$ and $B$ couple to the supersymmetry parameters.

The bosonic Lagrangian, in mostly plus signature, is given in \cite{Lu:1999bw}
\begin{align}\label{eq:LB}
  \mathcal{L}_B ={}& \qty(R+V)\star1-3X^{-2}\star\dd{X}\wedge\dd{X}-\frac12X^4\star G\wedge G-\frac12X^{-2}\qty(\star F^I\wedge F^I+\star\mathcal A^{\mathfrak a}\wedge\mathcal A^{\mathfrak a})\nonumber\\
&+\frac1{2g_1}\epsilon_{\mathfrak a\mathfrak b}\,\mathcal A^{\mathfrak a}\wedge\mathcal F^{\mathfrak b}-\frac12\,F^I\wedge F^I\wedge B\,,
\end{align}
where $G = \dd{B}$, $F^I=\dd{A^I}+\frac12g_2\,\epsilon^{IJK}A^J\wedge A^K$, $\mathcal F^{\mathfrak a}=\dd{\mathcal A^{\mathfrak a}}+g_1\,\epsilon^{\mathfrak a\mathfrak b}B\wedge\mathcal A^{\mathfrak b}$, and the scalar potential is
\begin{align}
  V ={}& 2g_2\qty(g_2X^2+2\sqrt2\,g_1X^{-1})\,.
\end{align}
Here $g_1$ and $g_2$ are the $\text{U}\qty(1)$ and $\text{SU}\qty(2)$ couplings, and $\epsilon^{123}=\epsilon^{12}=+1$. The two couplings decide whether the theory has a vacuum. The potential is stationary where
\begin{align}
  V'\qty(X)=4g_2\qty(g_2X-\frac{\sqrt2\,g_1}{X^2})=0\qquad\Longleftrightarrow\qquad X^3=\frac{\sqrt2\,g_1}{g_2}\,,
\end{align}
which has a solution with $X>0$ only if $g_1g_2>0$. Romans distinguishes the three cases $g_1g_2>0$, $g_1g_2<0$ and $g_2=0$ as the $\mathcal N=4^+$, $\mathcal N=4^-$ and $\mathcal N=4^0$ gaugings \cite{Romans:1985ps}: the superscript is the sign of $g_2$ relative to $g_1$. Only the $\mathcal N=4^+$ theory has an $\text{AdS}_5$ vacuum preserving all supersymmetries; the $\mathcal N=4^-$ potential has no extremum, and the $\mathcal N=4^0$ potential vanishes. We work with $\mathcal N=4^+$ and place the vacuum at $X=1$\footnote{This is a choice of normalization, not of vacuum: $X\to\lambda X$, $A^I\to\lambda A^I$, $\mathcal A^{\mathfrak a}\to\lambda\mathcal A^{\mathfrak a}$, $B\to\lambda^{-2}B$, $g_1\to\lambda^2g_1$, $g_2\to\lambda^{-1}g_2$ leaves the Lagrangian and the supersymmetry variations below invariant, and moves the vacuum value $X^3=\sqrt2\,g_1/g_2$ to 1. One coupling, $g$, remains.}, which fixes
\begin{align}
  g_1=g\,,\qquad g_2=\sqrt2\,g\,.
\end{align}
There $V=12g^2$, and the vacuum is $\text{AdS}_5$ of radius $1/g$. Only in this section we keep $g_1$ and $g_2$ generic, in all subsequent sections we work exclusively with $\mathcal{N} = 4^+$. The equations of motion, derived from the above Lagrangian, read
\begin{align}\label{eq:eom}
  \begin{aligned}
R_{\mu\nu}&=3X^{-2}\partial_\mu X\partial_\nu X-\frac13V g_{\mu\nu}+\frac12X^4\qty(G_{\mu\rho}G_\nu{}^\rho-\frac16g_{\mu\nu}G_{\rho\sigma}G^{\rho\sigma})\\
&\quad+\frac12X^{-2}\qty(F^I_{\mu\rho}F^I{}_\nu{}^\rho-\frac16g_{\mu\nu}F^I_{\rho\sigma}F^{I\rho\sigma}+\mathcal A^{\mathfrak a}_{\mu\rho}\mathcal A^{\mathfrak a}{}_\nu{}^\rho-\frac16g_{\mu\nu}\mathcal A^{\mathfrak a}_{\rho\sigma}\mathcal A^{\mathfrak a\rho\sigma})\,,\\
\dd\qty(X^{-1}\star\dd{X})&=\frac13X^4\star G\wedge G-\frac16X^{-2}\qty(\star F^I\wedge F^I+\star\mathcal A^{\mathfrak a}\wedge\mathcal A^{\mathfrak a})-\frac X6V'\qty(X)\star1\,,\\
\dd\qty(X^4\star G)&=-\frac12F^I\wedge F^I-\frac12\mathcal A^{\mathfrak a}\wedge\mathcal A^{\mathfrak a}\,,\\
D\qty(X^{-2}\star F^I)&=-F^I\wedge G\,,\\
X^2\star\mathcal F^{\mathfrak a}&=g_1\,\epsilon_{\mathfrak a\mathfrak b}\,\mathcal A^{\mathfrak b}\,,
  \end{aligned}
\end{align}
with $D\omega^I=\dd\omega^I+g_2\,\epsilon^{IJK}A^J\wedge\omega^K$\footnote{We note a typo in the $g_2$ term of the $\text{SU}\qty(2)$ equation presented in \cite{Lu:1999bw}. Only the sign above follows from $\mathcal L_B$, and only it makes the equation covariant: $D$ is the derivative for which $DF^I=0$.}.

The fermions are the gravitini $\psi_\mu$ and the dilatini $\chi$, each carrying a suppressed $\text{USp}\qty(4)$ index. Our conventions for the spacetime and the R-symmetry gamma matrices are collected in \cref{app:conv}, which also explains how the signs in the operators below are fixed. The supersymmetry variations are
\begin{align}
\delta\psi_\mu=\mathcal D_\mu\varepsilon\,,\qquad \delta\chi=\Delta\varepsilon\,,
\end{align}
with the supercovariant derivative and the dilatino operator
\begin{align}
  \begin{aligned}
\mathcal D_\mu&=D_\mu+\iu\,\mathcal T\gamma_\mu\Gamma_{45} \\&\quad+\frac{\iu}{12\sqrt2}\qty(\gamma_\mu{}^{\nu\rho}-4\delta_\mu^\nu\gamma^\rho)\qty(X^{-1}F^I_{\nu\rho}\Gamma_I+X^{-1}\mathcal A^{\mathfrak a}_{\nu\rho}\Gamma_{\mathfrak a}+\frac1{\sqrt2}X^2G_{\nu\rho})\,,\\
\Delta&=-\frac{\iu\sqrt3}{2X}\gamma^\mu\partial_\mu X-\mathfrak A\,\Gamma_{45}-\frac1{4\sqrt6}\gamma^{\mu\nu}\qty(X^{-1}F^I_{\mu\nu}\Gamma_I+X^{-1}\mathcal A^{\mathfrak a}_{\mu\nu}\Gamma_{\mathfrak a}-\sqrt2\,X^2G_{\mu\nu})\,,
  \end{aligned}
\end{align}
where
\begin{align}
\begin{aligned}
D_\mu&=\nabla_\mu+\frac{g_1}2B_\mu\Gamma_{45}+\frac{g_2}2A^I_\mu\Gamma_I\Gamma_{45}\,,\\
\mathcal T&=\frac{g_2X}{3\sqrt2}+\frac{g_1}{6X^2}\,,\qquad \mathfrak A=\frac{g_2X}{\sqrt6}-\frac{g_1}{\sqrt3\,X^2}\,.
\end{aligned}
\end{align}
At $\mathcal A^{\mathfrak a}=0$ the fermionic Lagrangian, to quadratic order in the fermions, is
\begin{align}
  \mathcal L_F&= \qty[ \bar\psi_\mu\gamma^{\mu\nu\rho}\mathcal D_\nu\psi_\rho+\bar\chi\qty(\gamma^\mu D_\mu+\mathcal M)\chi-\qty(\bar\chi\gamma^\mu\Delta\psi_\mu+\text{c.c.}) ] \star 1\,,\\
\mathcal M&=-\iu\qty(\frac{g_2X}{3\sqrt2}-\frac{5g_1}{6X^2})\Gamma_{45}+\frac{\iu}{12\sqrt2\,X}F^I_{\mu\nu}\gamma^{\mu\nu}\Gamma_I-\frac{5\iu}{24}X^2G_{\mu\nu}\gamma^{\mu\nu}\,, \nonumber
\end{align}
and the entire action is $S = \frac{1}{16 \pi G_5} \int \qty(\mathcal L_B+\mathcal L_F)$. The equations of motion for the fermions are
\begin{align}
  \begin{aligned}
\gamma^{\mu\nu\rho}\mathcal D_\nu\psi_\rho+\bar\Delta\gamma^\mu\chi&=0\,,\\
\qty(\gamma^\mu D_\mu+\mathcal M)\chi-\gamma^\mu\Delta\psi_\mu&=0\,,
  \end{aligned}
\end{align}
with the Dirac conjugate of $\Delta$
\begin{align}
\bar\Delta=-\frac{\iu\sqrt3}{2X}\gamma^\mu\partial_\mu X+\mathfrak A\,\Gamma_{45}+\frac1{4\sqrt6}\gamma^{\mu\nu}\qty(X^{-1}F^I_{\mu\nu}\Gamma_I-\sqrt2\,X^2G_{\mu\nu})\,,
\end{align}
defined by $\qty(\bar\chi\gamma^\mu\Delta\psi_\mu)^*=-\bar\psi_\mu\bar\Delta\gamma^\mu\chi$.

\section{The ansatz and the radial problem}\label{sec:setup}
\subsection{The ansatz}\label{sec:ansatz}
We look for solutions whose boundary is $\mathbb{R}_t \times \Sigma$, with $\Sigma = \mathbb{H}^3/\Gamma$ a compact hyperbolic 3-manifold. Here $\Gamma$ is a discrete subgroup of $\text{PSL}\qty(2,\mathbb C)$, the isometry group of $\mathbb H^3$, acting freely and cocompactly, so that the quotient is smooth and compact. Locally $\Sigma$ is $\mathbb H^3$, and all the global data of $\Sigma$, such as its volume, will enter only through integrals over it. Additionally, we demand the following:
\begin{enumerate}[(i)]
  \item\label{cond:stationarity} \textit{Stationarity}: $\partial_t$ is an isometry, and all the fields are invariant under it, up to a gauge transformation.
  \item\label{cond:homogeneity} \textit{Homogeneity and isotropy of $\Sigma$}: every local isometry of $\mathbb H^3$ is a symmetry of the fields, up to a gauge transformation. Since these are local, the fields then descend to every quotient $\mathbb H^3/\Gamma$.
  \item\label{cond:twist} \textit{Topological twist (with a deformation)}: the gauge transformation that accompanies a rotation of $\Sigma$ is that same rotation, acting on the $\text{SU}\qty(2)$ index. This forces the $\text{SU}\qty(2)$ connection to contain the spin connection of $\Sigma$ at unit strength, the topological twist, and leaves exactly one invariant way of deforming it.
\end{enumerate}
In conformally flat coordinates $x^I$, $I=1,2,3$, the unit-radius $\Sigma$ is locally
\begin{align}
  \dd[]{s}^2_\Sigma ={}& \hat{e}^I \hat{e}^I \,, \qquad \hat{e}^I = \frac{2\,\dd[]{x^I}}{1 + \kappa\, x^2} \,, \qquad x^2=x^Ix^I\,,
\end{align}
with $\kappa = -1$, for which the chart is the ball $x^2<1$. We keep $\kappa$ symbolic, so that $S^3$ ($\kappa = 1$) and $T^3$ ($\kappa = 0$) are available as control cases. We give the coframe $\hat{e}^I$ the same $\text{SU}\qty(2)$ index as the gauge field --- this will allow us to easily implement the topological twist. Locally, $\Sigma$ has six Killing vectors: three rotations with parameters $\vec{R}$ and three transvections with parameters $\vec{P}$
\begin{align}
  \xi ={}& \vec R\times\vec x+\qty(1-\kappa\, x^2)\vec P+2\kappa\qty(\vec P\cdot\vec x)\vec x\,,
\end{align}
with $\xi=\xi^I\partial_I$. An $\text{SU}\qty(2)$ gauge transformation with parameter $\lambda^I$ acts on the connection and on a triplet $\phi^I$, such as $F^I$ or the coframe $\hat e^I$, as
\begin{align}\label{eq:gauge}
\delta_\lambda A^I&=\dd\lambda^I+\sqrt2\,g\,\epsilon^{IJK}A^J\lambda^K\,, \quad \delta_\lambda\phi^I =\sqrt2\,g\,\epsilon^{IJK}\phi^J\lambda^K\,.
\end{align}
A field $\phi$, with its indices suppressed, is invariant if each Killing vector $\xi$ is accompanied by a compensating gauge transformation $\lambda_\xi$
\begin{align}\label{eq:inv}
\pounds_\xi\phi+\delta_{\lambda_\xi}\phi=0\,.
\end{align}
Condition~(\ref{cond:twist}) demands this of the coframe, $\pounds_\xi\hat e^I+\sqrt2\,g\,\epsilon^{IJK}\hat e^J\lambda^K_\xi=0$, which fixes
\begin{align}\label{eq:compensator}
\lambda_\xi=\frac1{\sqrt2\,g}\qty(\vec R+2\kappa\,\vec P\times\vec x)\,.
\end{align}
A rotation $\vec R$ is compensated by the same rotation $\vec R$ of the $\text{SU}\qty(2)$ frame, constant over $\Sigma$. On a curved $\Sigma$ a transvection turns the frame as well, by $2\kappa\,\vec P\times\vec x$, which depends on the position. The spin connection of $\Sigma$ follows from Cartan's structure equation
\begin{align}
\dd\hat e^I+\epsilon^{IJK}\hat\omega^J\wedge\hat e^K=0 \quad \implies \quad \hat\omega^I=-2\kappa\,\frac{\epsilon^{IJK}x^J\dd{x^K}}{1+\kappa\,x^2}\,.
\end{align}
The connection $A_0^I=\hat\omega^I/\qty(\sqrt2\,g)$ keeps the coframe covariantly constant and is invariant in the sense of \eqref{eq:inv}. Setting the physical gauge field $A^I = A^I_0$ implements the \textit{pure topological twist}.

These conditions (\ref{cond:stationarity})--(\ref{cond:twist}) fix all the fields up to a handful of functions of the radial coordinate $r$ only. Contract each of the fields ($A^I-A^I_0$ for the gauge field) with the frame $\qty(\dd t,\dd r,\hat e^I)$. By (\ref{cond:twist}), the rotations about a point of $\Sigma$ turn the frame index and the $\text{SU}\qty(2)$ index alike, so at that point the components are $\text{SO}\qty(3)$-invariant tensors. The compensators then act trivially on them, and \eqref{eq:inv} makes them constant along every Killing vector. Since the isometries act transitively on $\Sigma$, every component depends on $r$ alone. No invariant tensor has one index, and the only one with two is $\delta_{IJ}$. The 2-forms are therefore $\mathcal A^{\mathfrak a}=\varpi^{\mathfrak a}\,\dd t\wedge\dd r$, for which $\mathcal F^{\mathfrak a}=0$, and the 2-form equation in \eqref{eq:eom} sets $\varpi^{\mathfrak a}=0$. Removing $g_{tr}$ and $B_r$ by $t\to t+\tau\qty(r)$ and a $\text{U}\qty(1)$ gauge transformation, this leaves
\begin{align}\label{eq:ansatz}
  \begin{aligned}
    \dd{s}^2&=-g_{tt}\,\dd{t}^2+g_{rr}\,\dd{r}^2+g_\Sigma\,\dd{s}^2_\Sigma\,,&\qquad X&=X\qty(r)\,,\\
    A^I&=A_0^I+\frac{\upsilon}{\sqrt2\,g}\,\hat e^I\,,& B&=b\,\dd{t}\,,\\
    \mathcal A^{\mathfrak a}&=0\,,
  \end{aligned}
\end{align}
with $g_{tt},g_{rr},g_\Sigma>0$, $\upsilon$ and $b$ functions of $r$. The function $\upsilon$ \textit{deforms the twist}, which, as we shall see, still leaves room to eventually preserve supersymmetry. The field strengths are
\begin{align}\label{eq:Fansatz}
  F^I=\frac1{\sqrt2\,g}\qty(\frac{\upsilon^2-\kappa}2\,\epsilon^{IJK}\hat e^J\wedge\hat e^K+\upsilon'\,\dd r\wedge\hat e^I)\,,\qquad G=b'\,\dd r\wedge\dd t\,.
\end{align}
Note that the $\text{SU}\qty(2)$ gauge field $A^I$ is purely magnetic, while the $\text{U}\qty(1)$ gauge field $B$ is purely electric.

\subsection{The charges}\label{sec:charges}
At $\mathcal A^{\mathfrak a}=0$ the $\text{U}\qty(1)$ equation in \eqref{eq:eom} is a conservation law. With $F^I\wedge F^I=\dd\,\mathrm{CS}_3\qty(A)$ and
\begin{align}\label{eq:CS3}
\mathrm{CS}_3\qty(A)=A^I\wedge F^I-\frac{\sqrt2\,g}6\,\epsilon^{IJK}A^I\wedge A^J\wedge A^K
\end{align}
it states that a 3-form is closed
\begin{align}\label{eq:closed}
\dd\qty(X^4\star G+\frac12\,\mathrm{CS}_3\qty(A))=0\,.
\end{align}
Its integral over $\Sigma$ is therefore the same on every slice of constant $r$. This is the Page charge, and the electric flux alone is the Maxwell charge \cite{Marolf:2000cb}
\begin{align}\label{eq:QMQP}
Q_{\text M}=\frac1{16\pi G_5}\int_\Sigma X^4\star G\,,\qquad Q_{\text P}=\frac1{16\pi G_5}\int_\Sigma\qty(X^4\star G+\frac12\,\mathrm{CS}_3\qty(A))\,.
\end{align}
$Q_{\text M}$ is gauge invariant but not conserved. $Q_{\text P}$ is conserved, and invariant under small $\text{SU}\qty(2)$ gauge transformations but not under large ones. The integral of $\mathrm{CS}_3$ over $\Sigma$ requires $A^I$ in a global gauge on $\Sigma$, which exists because the $\text{SU}\qty(2)$ bundle over $\Sigma$ is trivial\footnote{A principal $G$-bundle over a 3-manifold $M$ is trivialized skeleton by skeleton, and the obstruction to extending a trivialization from the $k$-skeleton to the $\qty(k+1)$-skeleton lies in $H^{k+1}\qty(M;\pi_k\qty(G))$. For $G=\text{U}\qty(1)$, $\pi_1=\mathbb Z$ and the obstruction in $H^2\qty(M;\mathbb Z)$ is the first Chern class: the magnetic flux of the black string through $\Sigma_{\mathfrak g}$. For $G=\text{SU}\qty(2)\simeq S^3$, $\pi_0=\pi_1=\pi_2=0$, and the first possible obstruction lies in $H^4\qty(M;\mathbb Z)$, which vanishes for $\dim M=3$.}.

On the ansatz both terms of \eqref{eq:closed} are along $\dd r\wedge\mathrm{vol}\qty(\Sigma)$
\begin{align}\label{eq:fluxes}
\begin{aligned}
X^4\star G&=q_{\text M}\,\mathrm{vol}\qty(\Sigma)\,,&\qquad q_{\text M}&=\frac{\eu^{-a+3c}X^4}N\,b'\,,\\
\frac12F^I\wedge F^I&=h'\,\dd r\wedge\mathrm{vol}\qty(\Sigma)\,,& h&=\frac{\upsilon^3-3\kappa\upsilon}{2g^2}\,,
\end{aligned}
\end{align}
with $g_{tt}=\eu^{2a}$, $g_{rr}=N^2$, $g_\Sigma=\eu^{2c}$. By Stokes' theorem on a slab $\qty[r_1,r_2]\times\Sigma$, $\frac12\int_\Sigma\mathrm{CS}_3\qty(A)$ changes along the flow by $h\,\mathrm{Vol}_\Sigma$, so
\begin{align}\label{eq:q}
\begin{aligned}
Q_{\text M}&=\frac{\mathrm{Vol}_\Sigma}{16\pi G_5}\,q_{\text M}\,,&\qquad Q_{\text P}&=\frac{\mathrm{Vol}_\Sigma}{16\pi G_5}\,q_{\text P}\,,\\
q_{\text P}&=q_{\text M}+h+h_0\,,& h_0&=\frac1{2\,\mathrm{Vol}_\Sigma}\int_\Sigma\mathrm{CS}_3\qty(A_0)\,.
\end{aligned}
\end{align}
The constant $h_0$ is the Chern--Simons integral of the pure twist in a global gauge, a property of $\Sigma$\footnote{A gauge transformation $U\colon\Sigma\to\text{SU}\qty(2)$ of degree $n=\frac1{24\pi^2}\int_\Sigma\tr\qty(U^{-1}\dd U)^3\in\mathbb Z$ shifts
\[
\begin{aligned}
\int_\Sigma\mathrm{CS}_3\qty(A)&\to\int_\Sigma\mathrm{CS}_3\qty(A)-\frac{8\pi^2}{g^2}\,n\,,\\
Q_{\text P}&\to Q_{\text P}-\frac{\pi}{4G_5\,g^2}\,n\,,\\
h_0&\to h_0-\frac{4\pi^2}{g^2\,\mathrm{Vol}_\Sigma}\,n\,,
\end{aligned}
\]
$h_0$ and $Q_{\text P}$ are therefore defined modulo these steps, as is the Chern--Simons invariant of $\Sigma$.}. Unlike $h$, it is not the integral of a local density on $\Sigma$. The pure twist $A^I_0=\hat\omega^I/\qty(\sqrt2\,g)$ is the spin connection of $\Sigma$, so $h_0$ is the Chern--Simons invariant of its Levi-Civita connection \cite{Chern:1974ft}, $h_0=-\mathrm{cs}_\Sigma/\qty(g^2\mathrm{Vol}_\Sigma)$ in the normalization of \cite{Choi:2020baw}, see also \eqref{eq:CSabs}. For a hyperbolic $\Sigma$ it is a topological invariant independent of the volume, whose sign flips with the orientation of $\Sigma$. In the supergravity dual of M5-branes on $\Sigma$ it sets a $\vartheta$-angle \cite{Choi:2020baw,Genolini:2021qbi}. It cannot be computed in the coordinates $x^I$, which see only the local geometry of $\mathbb H^3$: the coframe $\hat e^I$ does not descend to a frame on $\Sigma$, since the elements of $\Gamma$ turn it by the compensator \eqref{eq:compensator}. Nor can the radial problem see it, as only the change $h$ enters the field equations. It enters through the thermodynamics, and is evaluated in \cref{sec:holo}.

\subsection{The radial problem}\label{sec:radial}
On the ansatz the field equations become ordinary differential equations in $r$, the Euler--Lagrange equations of a one-dimensional action. With $\dd t\wedge\dd r\wedge\mathrm{vol}\qty(\Sigma)$ positively oriented, the bosonic action per unit time and unit volume of $\Sigma$ is $\frac1{16\pi G_5}\int\dd r\,\qty(L_{\text M}+W')$, where
\begin{align}\label{eq:L1d}
L_{\text M}=\frac{\mathcal K}N+N\,U-b\,h'\,,\qquad W=-\frac2N\qty(\eu^{a+3c})'
\end{align}
with
\begin{align}\label{eq:KU}
\begin{aligned}
\mathcal K&=\eu^{a+3c}\qty(6a'c'+6c'^2-\frac{3X'^2}{X^2})-\frac3{4g^2}\,\frac{\eu^{a+c}}{X^2}\,\upsilon'^2+\frac12\,\eu^{-a+3c}X^4\,b'^2\,,\\
U&=\eu^{a+3c}\,V+6\kappa\,\eu^{a+c}-\frac3{4g^2}\,\frac{\eu^{a-c}}{X^2}\qty(\kappa-\upsilon^2)^2\,.
\end{aligned}
\end{align}
The lapse $N$ appears without derivatives. Its equation of motion
\begin{align}\label{eq:constraint}
\mathcal K=N^2U
\end{align}
is the $rr$ component of the Einstein equation, and it is the vanishing of the radial Hamiltonian. With $q^i=\qty(a,c,X,\upsilon,b)$, $\mathcal K$ is quadratic in the velocities $q^{i\prime}$ and the Chern--Simons term is linear in them, so that
\begin{align}\label{eq:H}
H=q^{i\prime}\frac{\partial L_{\text M}}{\partial q^{i\prime}}-L_{\text M}=\frac{2\mathcal K}N-b\,h'-L_{\text M}=\frac{\mathcal K-N^2U}N=-N\,\frac{\partial L_{\text M}}{\partial N}\,.
\end{align}
Since $L_{\text M}$ has no explicit dependence on $r$, the Euler--Lagrange equations of the $q^i$ give $H'=-N'\,\partial L_{\text M}/\partial N=N'H/N$. Hence $H/N$ is constant, and the constraint holds everywhere once it holds at one point. The five equations of the $q^i$ are the remaining field equations on the ansatz.

The field $b$ enters $L_{\text M}$ only through the Chern--Simons term $-b\,h'$. Its momentum is the Maxwell charge, $\partial L_{\text M}/\partial b'=q_{\text M}$, and its equation $q_{\text M}'=-h'$ is \eqref{eq:closed} on the ansatz. The Chern--Simons term of \eqref{eq:LB} can be alternatively expressed as
\begin{align}\label{eq:CS2forms}
-\frac12\,F^I\wedge F^I\wedge B=-\frac12\,G\wedge\mathrm{CS}_3\qty(A)+\frac12\,\dd\qty(B\wedge\mathrm{CS}_3\qty(A))\,.
\end{align}
The left-hand side is invariant under $\text{SU}\qty(2)$ gauge transformations and changes by a total derivative under $\text{U}\qty(1)$ ones. The first term on the right-hand side is invariant under $\text{U}\qty(1)$ gauge transformations and changes by a total derivative under small $\text{SU}\qty(2)$ ones. With the alternative expression the radial Lagrangian is
\begin{align}\label{eq:LP}
L_{\text P}=L_{\text M}+\Big(b\,\qty(h+h_0)\Big)'=\frac{\mathcal K}N+N\,U+b'\qty(h+h_0)\,.
\end{align}
The field $b$ is cyclic in $L_{\text P}$, and its conserved momentum is the Page charge, $\partial L_{\text P}/\partial b'=q_{\text P}$. The two Lagrangians have the same field equations and the same Hamiltonian \eqref{eq:H}. For $\kappa=-1$ the shift of $b$ is the only point symmetry of the radial problem, so $q_{\text P}$ is its only integral of motion.

\subsection{Localization}\label{sec:loc}
The time rescaling $t\to\lambda t$, under which $a\to a+\log\lambda$ and $b\to\lambda b$, is not a symmetry: it scales $L_{\text M}\to\lambda L_{\text M}$. At $\lambda=1$ this gives $\partial_aL_{\text M}+b\,\partial_bL_{\text M}+b'\,\partial_{b'}L_{\text M}=L_{\text M}$, and using the equations for $a$ and $b$ we have
\begin{align}\label{eq:Qt}
L_{\text M}=Q_t'\,,\qquad Q_t=\frac{\partial L_{\text M}}{\partial a'}+b\,\frac{\partial L_{\text M}}{\partial b'}=\frac6N\,\eu^{a+3c}c'+b\,q_{\text M}\,.
\end{align}
On shell the radial density is therefore a total derivative, for either Lagrangian
\begin{align}\label{eq:loc}
\begin{aligned}
L_{\text M}+W'&=\mu_{\text M}'\,,&\qquad \mu_{\text M}&=Q_t+W=-\frac2N\,\eu^{a+3c}a'+b\,q_{\text M}\,,\\
L_{\text P}+W'&=\mu_{\text P}'\,,&\qquad \mu_{\text P}&=\mu_{\text M}+b\,\qty(h+h_0)=-\frac2N\,\eu^{a+3c}a'+b\,q_{\text P}\,,
\end{aligned}
\end{align}
and the bulk on-shell action is $\mu_{\text M}$ or $\mu_{\text P}$ evaluated at the horizon and at the boundary. This localization effect holds for every solution within our ansatz, supersymmetric or not. The two potentials differ by $b\,\qty(h+h_0)$, the boundary term $\frac12B\wedge\mathrm{CS}_3\qty(A)$ of \eqref{eq:CS2forms} per unit time and volume. Under $b\to b+\epsilon$, $\mu_{\text P}$ shifts by the constant $\epsilon\,q_{\text P}$, which cancels between the two ends, while $\mu_{\text M}$ shifts by $\epsilon\,q_{\text M}$, which does not. That freedom is fixed by regularity of the $\text{U}\qty(1)$ gauge field $B$ on the horizon.

\section{The thermal solution}\label{sec:thermal}
A black hole is a solution of the radial problem that interpolates between
\begin{align}\label{eq:flow}
\text{locally AdS}_5\ \text{with boundary}\ \mathbb R_t\times\Sigma\qquad\longrightarrow\qquad\mathbb R^{1,1}_{t,r}\times\Sigma\ \text{near a regular horizon}\,.
\end{align}
We work in the radial gauge $N=1$, in which $r$ is proper radial distance. Since $L_{\text M}$ does not depend on $r$ explicitly, we place the horizon at $r=0$, and the boundary is at $r\to\infty$. There the fields approach
\begin{align}\label{eq:BCUV}
\begin{aligned}
\dd{s}^2&=\dd{r}^2+\eu^{2gr}\qty(-c_t^2\,\dd{t}^2+c_\Sigma^2\,\dd{s}^2_\Sigma)+\dots\,,&\qquad X&=1-X_0\,gr\,\eu^{-2gr}+\dots\,,\\
A^I&=A_0^I+\frac{\upsilon_0}{\sqrt2\,g}\,\hat e^I+\dots\,,& B&=\Phi\,\dd{t}+\dots\,,
\end{aligned}
\end{align}
and at the horizon $r \rightarrow 0$ 
\begin{align}\label{eq:BCIR}
\begin{aligned}
\dd{s}^2&=\dd{r}^2-\qty(\frac{2\pi}{\beta})^2r^2\,\dd{t}^2+L_h^2\,\dd{s}^2_\Sigma+\dots\,,&\qquad X&=X_h+\dots\,,\\
A^I&=A_0^I+\frac{\upsilon_h}{\sqrt2\,g}\,\hat e^I+\dots\,,& B&=0+\dots\,,
\end{aligned}
\end{align}
The radial gauge $N=1$ is the Fefferman--Graham gauge, written in the proper distance $r$. In the more familiar coordinate $z=\eu^{-gr}$ the metric near the boundary takes the standard Fefferman--Graham form
\begin{align}\label{eq:FG}
\dd{s}^2=\frac1{z^2}\qty(\frac{\dd{z}^2}{g^2}+g_{(0)})+\dots\,,\qquad g_{(0)}=-c_t^2\,\dd{t}^2+c_\Sigma^2\,\dd{s}^2_\Sigma\,,
\end{align}
so the boundary is $\mathbb R_t\times\Sigma$ with $\Sigma$ of radius $c_\Sigma$. The horizon conditions \eqref{eq:BCIR} are those of regularity:
\begin{enumerate}[(i)]
  \item The Euclidean section $t=-\iu\tau$, $\tau\sim\tau+\beta$, is smooth at $r=0$ only if $g_{tt}=\qty(2\pi/\beta)^2r^2+\dots$, so $\beta$ is the inverse temperature.
  \item $B=b\,\dd{t}$ is regular at $r=0$ only if $b\qty(0)=0$, since its holonomy around the shrinking circle is $-\iu\beta\, b\qty(0)$.
  \item $g_\Sigma$, $X$ and $\upsilon$ are finite at $r=0$.
\end{enumerate}
The constants in \eqref{eq:BCUV}--\eqref{eq:BCIR} are
\begin{center}
\renewcommand{\arraystretch}{1.3}
\begin{tabular}{lll}
\hline
& constant & meaning\\
\hline
\multirow{4}{*}{boundary} & $c_t$, $c_\Sigma$ & boundary metric $g_{(0)}$\\
& $\Phi=b\qty(\infty)-b\qty(0)$ & electric potential\\
& $\upsilon_0$ & $\text{SU}\qty(2)$ source, the deformation of the twist\\
& $X_0$ & source of $X$\\
\hline
\multirow{3}{*}{horizon} & $\beta$ & inverse temperature\\
& $L_h$ & radius of $\Sigma$\\
& $X_h$, $\upsilon_h$ & values of $X$ and $\upsilon$\\
\hline
\end{tabular}
\end{center}
The pure twist is $\upsilon_0=0$. The source $X_0$ multiplies a logarithm because the mass of $X$ saturates the Breitenlohner--Freedman (BF) bound \cite{Breitenlohner:1982bm,Breitenlohner:1982jf}.

\subsection{Asymptotic expansion}\label{sec:UVexp}

To construct asymptotically locally AdS$_5$ solutions satisfying the boundary conditions in \eqref{eq:BCUV}, we expand the fields near $z=0$, where $z=\eu^{-gr}$. The linearized equations of motion about the AdS$_5$ vacuum determine the leading fall-offs of the fields. In particular, since $X$ saturates the BF bound, its two independent modes have the same radial fall-off and we must allow for logarithmic terms in the expansion. More generally, we write
\begin{align}\label{eq:UVseries}
 f=\eu^{p_f gr}\sum_{n=0,2,4,\dots}
 \sum_{k=0}^{n/2}f^{(n,k)}\qty(gr)^k\eu^{-ngr}\,,
 \qquad
 p_f=
 \begin{cases}
 2\,, & f=g_{tt},g_\Sigma\,,\\
 0\,, & f=X,b,\upsilon\,.
 \end{cases}
\end{align}
The boundary conditions \eqref{eq:BCUV} fix
\begin{align}\label{eq:UVsources}
\begin{gathered}
 g_{tt}^{(0,0)}=c_t^2\,,\qquad
 g_\Sigma^{(0,0)}=c_\Sigma^2\,,\qquad
 X^{(0,0)}=1\,,\\
 X^{(2,1)}=-X_0\,,\qquad
 b^{(0,0)}=\Phi\,,\qquad
 \upsilon^{(0,0)}=\upsilon_0\,.
\end{gathered}
\end{align}
Substituting \eqref{eq:UVseries} into the equations of motion and solving order by order in $z$, we find that, in addition to the boundary data in \eqref{eq:UVsources}, the asymptotic solution is specified by four independent coefficients,
\begin{align}\label{eq:UVresponses}
 g_\Sigma^{(4,0)}\,,\qquad X^{(2,0)}\,,\qquad
 b^{(2,0)}\,,\qquad \upsilon^{(2,0)}\,.
\end{align}
These coefficients determine the expectation values of the operators dual to the bulk fields. For later convenience we introduce the quantity
\begin{align}\label{eq:m0}
 m_0=\frac{\kappa-\upsilon_0^2}{c_\Sigma^2}\,,
\end{align}
which determines the boundary value of the $\text{SU}\qty(2)$ field strength in the orthonormal frame of $g_{(0)}$. The coefficients appearing at order $z^2$ in \eqref{eq:UVseries} are
\begin{align}\label{eq:UVorder2}
\begin{aligned}
 g_{tt}^{(2,0)}&=\frac{c_t^2\kappa}{2g^2c_\Sigma^2}\,,
 &g_\Sigma^{(2,0)}&=-\frac{\kappa}{2g^2}\,,\\
 \upsilon^{(2,1)}&=\frac{\upsilon_0m_0}{g^2}\,,
 &g_{tt}^{(2,1)}&=g_\Sigma^{(2,1)}=b^{(2,1)}=0\,.
\end{aligned}
\end{align}
At order $z^4$, the coefficients in the expansion of the metric functions are
\begin{align}\label{eq:UVorder4}
\begin{aligned}
 g_{tt}^{(4,1)}&=c_t^2\qty(-\frac{3m_0^2}{16g^4}+X_0X^{(2,0)})\,,
 &g_\Sigma^{(4,1)}&=c_\Sigma^2\qty(\frac{m_0^2}{16g^4}+X_0X^{(2,0)})\,,\\
 g_{tt}^{(4,2)}&=-\frac12c_t^2X_0^2\,,
 &g_\Sigma^{(4,2)}&=-\frac12c_\Sigma^2X_0^2\,,\\
 g_{tt}^{(4,0)}&=\mathrlap{c_t^2\qty[\frac{\kappa^2}{4g^4c_\Sigma^4}+\frac{m_0^2}{16g^4}-\frac{X_0^2}{4}-2\qty(X^{(2,0)})^2-3\frac{g_\Sigma^{(4,0)}}{c_\Sigma^2}]\,.}
\end{aligned}
\end{align}
We will make use of these expressions in computing the holographic stress tensor and the renormalized on-shell action in \cref{sec:thermo}.
Note that the logarithmic terms in the expansion of the metric vanish when
\begin{align}\label{eq:logfree}
 \upsilon_0^2=\kappa\,,\qquad X_0=0\,.
\end{align}
The first condition corresponds to a flat $\text{SU}\qty(2)$ connection at the boundary. In contrast to the magnetic black strings studied in \cite{Bobev:2026jqd}, the pure topological twist does not remove the logarithmic terms from the asymptotic expansion. Moreover, for $\kappa=-1$, the flat connection is necessarily complex.

\subsection{Near-horizon expansion}\label{sec:IRexp}

We now turn to the near-horizon region of the geometry. To construct solutions satisfying the boundary conditions in \eqref{eq:BCIR}, we expand the fields around $r=0$ as
\begin{align}\label{eq:IRseries}
 f=\sum_{n=0}^{\infty}f^{(n)}r^n\,,
 \qquad f=g_{tt},g_\Sigma,X,b,\upsilon\,.
\end{align}
Regularity at the horizon requires
\begin{align}\label{eq:IRleading}
\begin{aligned}
 g_{tt}^{(0)}&=g_{tt}^{(1)}=0\,,\qquad
 g_{tt}^{(2)}=\frac{4\pi^2}{\beta^2}\,,\qquad
 g_\Sigma^{(0)}=L_h^2\,,\\
 X^{(0)}&=X_h\,,\qquad
 \upsilon^{(0)}=\upsilon_h\,,\qquad
 b^{(0)}=0\,.
\end{aligned}
\end{align}
Substituting \eqref{eq:IRseries} into the equations of motion, we find that all the odd powers of $r$ vanish and the remaining coefficients are determined in terms of five independent parameters,
\begin{align}\label{eq:IRparameters}
 \beta\,,\qquad L_h\,,\qquad X_h\,,\qquad
 \upsilon_h\,,\qquad b^{(2)}\,.
\end{align}
Analogously to \eqref{eq:m0}, we define
\begin{align}\label{eq:mh}
 m_h=\frac{\kappa-\upsilon_h^2}{L_h^2}\,.
\end{align}
The first subleading coefficients in the expansion of
$g_\Sigma$, $X$ and $\upsilon$ are given by
\begin{align}\label{eq:IRorder2}
\begin{aligned}
 g_\Sigma^{(2)}&=\kappa+L_h^2\qty[
 \frac{V(X_h)}{6}
 -\frac{m_h^2}{8g^2X_h^2}
 -\frac{\beta^2X_h^4\qty(b^{(2)})^2}{12\pi^2}
 ]\,,\\
 X^{(2)}&=-\frac{X_h^2V'(X_h)}{24}
 -\frac{m_h^2}{16g^2X_h}
 -\frac{\beta^2X_h^5\qty(b^{(2)})^2}{12\pi^2}\,,\\
 \upsilon^{(2)}&=\frac{m_h}{4}\qty(
 \frac{\beta b^{(2)}}{\pi}L_hX_h^2-2\upsilon_h
 )\,.
\end{aligned}
\end{align}
Note that even when $\upsilon_h=0$, the coefficient
$\upsilon^{(2)}$ is generically non-vanishing in the presence
of a non-trivial electric field. This is a consequence of
the Chern--Simons coupling between the $\text{SU}\qty(2)$
and $\text{U}\qty(1)$ gauge fields. The near-horizon expansion provides the initial conditions
for the numerical integration of the equations of motion
towards the asymptotic boundary.

\subsection{The UV--IR relation}\label{sec:UVIR}

The Page charge $q_{\text P}=q_{\text M}+h+h_0$ of \eqref{eq:q} is conserved, which relates the coefficients of the UV and IR expansions. At the two ends of the geometry
\begin{align}\label{eq:UVIRfluxes}
 \eval{q_{\text M}}_{r\to\infty}=-\frac{2gc_\Sigma^3}{c_t}\,b^{(2,0)}\,,\qquad
 \eval{q_{\text M}}_{r=0}=\frac{\beta L_h^3X_h^4}{\pi}\,b^{(2)}\,,
\end{align}
and equating $q_{\text M}+h$ at the two ends gives
\begin{align}\label{eq:UVIRrelation}
 \frac{\upsilon_0^3-3\kappa\upsilon_0}{2g^2}
 -\frac{2gc_\Sigma^3}{c_t}b^{(2,0)}
 =
 \frac{\upsilon_h^3-3\kappa\upsilon_h}{2g^2}
 +\frac{\beta L_h^3X_h^4}{\pi}b^{(2)}\,.
\end{align}
Thus, given the horizon data and the boundary value of
the $\text{SU}\qty(2)$ gauge field, the coefficient
$b^{(2,0)}$ is fixed once the normalization of the
boundary metric is specified. Alternatively, we can
trade $b^{(2,0)}$ and $b^{(2)}$ in the respective
expansions for the conserved charge $q_{\text P}$. We will use \eqref{eq:UVIRrelation} as a check on the
numerical solutions constructed in the next subsection.

\subsection{Numerics}\label{sec:numerics}
\begin{figure}[!t]
 \centering
 \includegraphics[width=\textwidth]{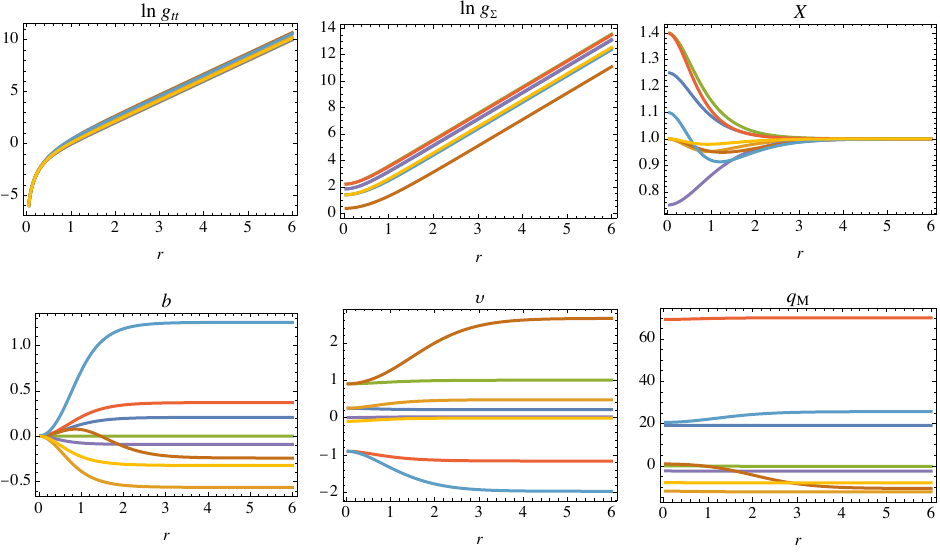}
 \caption{Radial profiles of the metric functions,
 $\ln g_{tt}$ and $\ln g_\Sigma$, the scalar $X$, the gauge
 fields $b$ and $\upsilon$, and the Maxwell flux $q_{\text M}$
 for eight thermal black hole solutions with
 $\kappa=-1$, $g=1$ and $\beta=2\pi$.
 The colors label the solutions as in
 \cref{tab:thermalflows}.}
 \label{fig:thermalflows}
\end{figure}

Before proceeding with the numerical construction of the
solutions, it is useful to discuss the symmetries of the
radial problem. In addition to translations of the radial
coordinate and constant shifts of $b$, which have been fixed
by placing the horizon at $r=0$ and setting $b(0)=0$,
respectively, the equations of motion are invariant under
\begin{align}\label{eq:scalings}
\begin{aligned}
 g_{tt}&\to\lambda^2g_{tt}\,,
 &b&\to\lambda b\,,\\
 g_\Sigma&\to\eta^2g_\Sigma\,,
 &\upsilon&\to\eta\upsilon\,,
 &\kappa&\to\eta^2\kappa\,.
\end{aligned}
\end{align}
The first corresponds to a rescaling of the time coordinate,
while the second allows us to set $\kappa=-1$ for hyperbolic
horizons. The equations are also invariant under the
simultaneous reversal of the two gauge fields,
$(b,\upsilon)\to(-b,-\upsilon)$. The freedom to choose the conformal representative of the
boundary metric, together with the rescaling of the time
coordinate, allows us to express the boundary data in terms
of four independent quantities,
\begin{align}\label{eq:UVinvariants}
 \widehat{\beta}=\frac{\beta c_t}{c_\Sigma}\,,
 \qquad
 \widehat{\Phi}=\frac{\Phi c_\Sigma}{c_t}\,,
 \qquad
 \widehat{X}_0=c_\Sigma^2X_0\,,
 \qquad
 \upsilon_0\,.
\end{align}
Similarly, the independent data at the horizon can be
taken to be
\begin{align}\label{eq:IRinvariants}
 L_h\,,\qquad X_h\,,\qquad
 \upsilon_h\,,\qquad \beta b^{(2)}\,.
\end{align}
In the numerical analysis below we set $g=1$ and
$\beta=2\pi$.

We construct the solutions by integrating the equations
of motion from the horizon towards the asymptotic
boundary. The initial conditions are obtained from the
near-horizon expansion in \cref{sec:IRexp}, which we
determine up to order $r^{10}$. Starting the integration
at $r=1/20$, we integrate outwards to $r=6$, where we
match the numerical solution and its derivatives to the
asymptotic expansion in \cref{sec:UVexp}, determined up
to order $\eu^{-8gr}$. This allows us to extract both the
sources and the responses from the numerics.
\begin{table}[!ht]
 \centering
 \begin{tabular}{c|cccc|cccc}
 \hline
 & \multicolumn{4}{c|}{Horizon data}
 & \multicolumn{4}{c}{Boundary data}\\
 \hline
 & $L_h$ & $X_h$ & $\upsilon_h$ & $b^{(2)}$
 & $\widehat{\beta}$ & $\widehat{\Phi}$
 & $\widehat{X}_0$ & $\upsilon_0$\\
 \hline
 \swatch{solA} & $5/2$ & $5/4$ & $1/4$ & $1/4$
 & $1.379$ & $0.941$ & $-0.437$ & $0.214$\\
 \swatch{solB} & $2$ & $1$ & $1/4$ & $-3/4$
 & $2.042$ & $-1.732$ & $1.267$ & $0.476$\\
 \swatch{solC} & $3$ & $7/5$ & $9/10$ & $0$
 & $1.054$ & $-0.003$ & $-1.474$ & $1.000$\\
 \swatch{solD} & $3$ & $7/5$ & $-9/10$ & $1/3$
 & $1.159$ & $1.999$ & $0.272$ & $-1.163$\\
 \swatch{solE} & $5/2$ & $3/4$ & $0$ & $-1/4$
 & $1.326$ & $-0.432$ & $4.177$ & $0.021$\\
 \swatch{solF} & $6/5$ & $1$ & $9/10$ & $1/4$
 & $5.137$ & $-0.294$ & $1.270$ & $2.654$\\
 \swatch{solG} & $2$ & $11/10$ & $-9/10$ & $7/8$
 & $2.530$ & $3.106$ & $3.928$ & $-1.972$\\
 \swatch{solH} & $2$ & $1$ & $-1/10$ & $-1/2$
 & $1.897$ & $-1.065$ & $0.499$ & $-0.014$\\
 \hline
 \end{tabular}
 \caption{The horizon and boundary data for the eight
 thermal black hole solutions in
 \cref{fig:thermalflows}, each row in the color of its curves, with
 $\kappa=-1$, $g=1$ and $\beta=2\pi$.}
 \label{tab:thermalflows}
\end{table}
In \cref{fig:thermalflows} we present eight
solutions obtained for different values of the horizon
data. The corresponding boundary data are collected in
\Cref{tab:thermalflows}. As expected from the
asymptotic expansion, both metric functions grow as
$\eu^{2gr}$ towards the boundary, the scalar approaches
its AdS$_5$ vacuum value $X=1$, and the gauge fields
$b$ and $\upsilon$ approach their respective sources
$\Phi$ and $\upsilon_0$.
Note that the Maxwell flux $q_{\text M}$ is in general
not constant along the radial direction, as can be
seen in the last panel of \cref{fig:thermalflows}.
Its variation is determined by the radial profile of
$\upsilon$ through the Chern--Simons coupling.
In contrast, the Page charge is conserved along the
flow.
As checks on the numerical solutions, we verify the
Hamiltonian constraint and the conservation of the
Page charge along the radial direction, as well as
the UV--IR relation \eqref{eq:UVIRrelation}.
For the solutions presented here, the Hamiltonian
constraint is satisfied to within $2\times10^{-13}$,
while the Page charge is conserved to within
$2\times10^{-25}$. The UV--IR relation is satisfied
to within $3\times10^{-10}$, consistently with the
precision with which we extract the asymptotic
coefficients.

\FloatBarrier
\section{Non-supersymmetric thermodynamics}
\label{sec:thermo}

In this section we compute the thermodynamic quantities
associated with the black holes constructed in the previous
section. In particular, we show that the quantum statistical
relation holds for both actions introduced in
\cref{sec:radial}, with the Maxwell and Page charges,
respectively.

\subsection{Holographic renormalization and thermodynamic quantities}
\label{sec:holren}

We work in Euclidean signature with $t=-\iu\tau$ and
$\tau\sim\tau+\beta$. Using \eqref{eq:loc} in the gauge
$N=1$, the regularized on-shell action reads
\begin{align}\label{eq:regaction}
 I_{\text M}=
 -\frac{\beta\,\mathrm{Vol}_\Sigma}{16\pi G_5}
 \eval{\mu_{\text M}}_0^{r_c}
 -\frac{1}{8\pi G_5}
 \int_{r=r_c}\dd{\tau}\dd[3]{x}
 \sqrt{-\bar g}\qty(K+\mathcal L_{\text{ct}})\,,
\end{align}
where $\bar g_{ij}$ is the induced metric on the cutoff
surface $r=r_c$ and we have expressed the integrand in
terms of the Lorentzian fields. The Gibbons--Hawking term
is given by the trace of the extrinsic curvature
$K_{ij}=\frac12\partial_r\bar g_{ij}$.
Substituting the asymptotic expansions of
\cref{sec:UVexp} into \eqref{eq:regaction}, we find that
the divergences as $r_c\to\infty$ are cancelled by the
following counterterms,
\begin{align}\label{eq:counterterms}
\begin{aligned}
 \mathcal L_{\text{ct}}={}&
 -3g-\frac{\bar R}{4g}
 -3g\qty(X-1)^2
 +\frac{3}{2r_c}\qty(X-1)^2
 +\frac{r_c}{8}F^I_{ij}F^{Iij}\\
 &-\frac{r_c}{8g^2}
 \qty(\bar R_{ij}\bar R^{ij}-\frac13\bar R^2)\,.
\end{aligned}
\end{align}
Here the curvature tensors are those of the induced
metric $\bar g_{ij}$, which is also used to raise the
indices on the field strengths. The gravitational
logarithmic counterterm vanishes on our ansatz and has
been included for completeness. The terms quadratic in
$X-1$ account for the logarithmic fall-off of the scalar,
whose mass saturates the BF bound. In what follows we
work in the scheme defined by \eqref{eq:counterterms}.
The effect of adding finite local covariant counterterms
is discussed in \cref{app:counterterms}.

The holographic stress tensor is given by
\begin{align}\label{eq:BYtensor}
 T_{ij}=\frac{1}{8\pi G_5}
 \qty[
 -K_{ij}+K\bar g_{ij}
 -\frac{2}{\sqrt{-\bar g}}
 \frac{\delta\qty(\sqrt{-\bar g}\mathcal L_{\text{ct}})}
 {\delta\bar g^{ij}}
 ]\,.
\end{align}
The energy associated with the Killing vector
$\partial_t$ can then be obtained as
\begin{align}\label{eq:energydefinition}
 E&=\lim_{r_c\to\infty}
 \int_\Sigma\dd[3]{x}\sqrt{\sigma}\,
 u^i T_{ij}\qty(\partial_t)^j =-\mathrm{Vol}_\Sigma
 \lim_{r_c\to\infty}\eu^{a+3c}T^t{}_t\,,
\end{align}
where $\sigma$ is the determinant of the induced spatial
metric and $u=\eu^{-a}\partial_t$ is the unit timelike
normal to a constant-$t$ slice. Using the asymptotic
expansions we find
\begin{align}\label{eq:thermalenergy}
 E=\frac{c_t\,\mathrm{Vol}_\Sigma}
 {16\pi G_5c_\Sigma}
 \qty[
 -\frac{3\qty(\kappa-\upsilon_0^2)^2}{16g^3}
 +12g c_\Sigma^2g_\Sigma^{(4,0)}
 +3g c_\Sigma^4X_0X^{(2,0)}
 +6g c_\Sigma^4\qty(X^{(2,0)})^2
 ]\,.
\end{align}
The trace of the renormalized stress tensor with respect
to the boundary metric $g_{(0)}$ reads
\begin{align}\label{eq:thermaltrace}
 \expval{T^i{}_i}=
 \frac{1}{16\pi G_5}
 \qty[
 -\frac{3\qty(\kappa-\upsilon_0^2)^2}
 {4g^3c_\Sigma^4}
 +3gX_0^2-12gX_0X^{(2,0)}
 ]\,.
\end{align}
Note that the last term in \eqref{eq:thermaltrace}
depends on the response of the scalar.
The entropy is given by the Bekenstein--Hawking formula,
which, using the near-horizon metric in
\eqref{eq:BCIR}, yields
\begin{align}\label{eq:thermalentropy}
 \mathcal S=\frac{L_h^3\,\mathrm{Vol}_\Sigma}{4G_5}\,.
\end{align}
Finally, the Maxwell and Page charges introduced in
\cref{sec:charges} can be expressed in terms of the
asymptotic data as
\begin{align}\label{eq:thermalcharges}
\begin{aligned}
 Q_{\text M}&=
 -\frac{\mathrm{Vol}_\Sigma}{16\pi G_5}
 \frac{2gc_\Sigma^3}{c_t}b^{(2,0)}\,,\\
 Q_{\text P}&=
 Q_{\text M}+
 \frac{\mathrm{Vol}_\Sigma}{16\pi G_5}
 \qty[
 \frac{\upsilon_0^3-3\kappa\upsilon_0}{2g^2}
 +h_0
 ]\,.
\end{aligned}
\end{align}
The Page charge can equivalently be expressed in terms
of the horizon data using the UV--IR relation \eqref{eq:UVIRrelation}.

\subsection{The on-shell action and the quantum statistical relation}
\label{sec:QSR}

The bulk contribution to the on-shell action in
\eqref{eq:regaction} receives contributions from the
horizon and the asymptotic boundary. Since $b(0)=0$,
the two potentials in \eqref{eq:loc} agree at the
horizon. Using \eqref{eq:BCIR} we obtain
\begin{align}\label{eq:actionhorizon}
 \mu_{\text M}(0)=\mu_{\text P}(0)
 =-L_h^3\lim_{r\to0}\frac{g_{tt}'}{\sqrt{g_{tt}}}
 =-\frac{4\pi L_h^3}{\beta}\,.
\end{align}
The contribution of the horizon to the on-shell action
is therefore precisely $-\mathcal S$. At the asymptotic boundary the bulk contribution
combines with the Gibbons--Hawking term and the
counterterms in \eqref{eq:counterterms}. On our ansatz,
$K=a'+3c'$ and
$T^t{}_t=(3c'+\mathcal L_{\text{ct}})/(8\pi G_5)$.
Using \eqref{eq:loc} and \eqref{eq:energydefinition}
we thus have
\begin{align}\label{eq:actionUV}
 -\frac{\beta\,\mathrm{Vol}_\Sigma}{16\pi G_5}
 \lim_{r_c\to\infty}
 \qty[
 \mu_{\text M}
 +2\eu^{a+3c}\qty(K+\mathcal L_{\text{ct}})
 ]
 &= \beta\qty(E-\Phi Q_{\text M})\,.
\end{align}
Combining the contributions from the two ends of the
geometry, we arrive at the quantum statistical relation
\begin{align}\label{eq:QSRM}
 I_{\text M}=\beta E-\mathcal S-\beta\Phi Q_{\text M}\,.
\end{align}
Recall that the two actions discussed in
\cref{sec:radial} differ by a boundary term. In Euclidean
signature this gives
\begin{align}\label{eq:CSboundaryaction}
 I_{\text P}-I_{\text M}
 =-\frac{\beta\Phi}{32\pi G_5}
 \int_\Sigma\mathrm{CS}_3(A_\partial)\,,
 \qquad
 A_\partial^I=A_0^I+
 \frac{\upsilon_0}{\sqrt{2}\,g}\hat e^I\,.
\end{align}
Since this term is independent of the metric, it does
not modify the stress tensor or the energy. Using the
definitions of the charges in \eqref{eq:thermalcharges}
we can write
\begin{align}\label{eq:actionshift}
 I_{\text P}-I_{\text M}
 =-\beta\Phi\qty(Q_{\text P}-Q_{\text M})\,.
\end{align}
It then follows from \eqref{eq:QSRM} that the quantum
statistical relation for $I_{\text P}$ reads
\begin{align}\label{eq:QSRP}
 I_{\text P}=\beta E-\mathcal S-\beta\Phi Q_{\text P}\,.
\end{align}
Both quantum statistical relations hold for generic
values of the sources and responses, without imposing
supersymmetry. They are also insensitive to the addition
of finite local covariant counterterms, which shift the
energy and the on-shell action by
$\Delta I=\beta\Delta E$, as discussed in \cref{app:scheme}.

\subsection{The choice of action}
\label{sec:choiceofaction}

We now explain which of the two actions,
$I_{\text M}$ and $I_{\text P}$, is appropriate for the
computation of the grand canonical partition function
of the dual SCFT. As discussed in \cref{sec:radial}, the field $b$ is
cyclic in the radial Lagrangian $L_{\text P}$ and its
conjugate momentum is the conserved Page charge.
The Maxwell charge, on the other hand, is not conserved
along the radial direction due to the Chern--Simons
coupling. The difference between the two charges is
entirely determined by the boundary value of the
$\text{SU}\qty(2)$ gauge field.
The action $I_{\text P}$ is invariant under
$\text{U}\qty(1)$ gauge transformations and, up to a boundary term, under small $\text{SU}\qty(2)$ ones, whereas the
action $I_{\text M}$ is invariant under
$\text{SU}\qty(2)$ gauge transformations. In the dual
SCFT the two actions thus correspond to different
assignments of the mixed
$\text{U}\qty(1)_r$--$\text{SU}\qty(2)_R$ anomaly, see \cref{sec:anomalies}.
Gauge invariance does not single out either of them; the quantization of the charge does. The grand canonical partition function
\begin{align}\label{eq:grandcanonical}
 Z=\mathrm{Tr}\,\eu^{-\beta(H-\Phi Q)}
\end{align}
is a trace over the Hilbert space on $\Sigma$, and $Q$ is the generator of the compact $\text{U}\qty(1)_r$. Its spectrum is fixed by the charges of the fields, independently of the sources: the gravitini and dilatini carry charge $\pm g/2$, so $Q\in\frac g2\mathbb Z$, with odd multiples for fermionic states. The Page charge $Q_{\text{P}}$ is conserved and quantized \cite{Marolf:2000cb}, and it plays the role of the generator $Q$ in \eqref{eq:grandcanonical}\footnote{Still $Q_{\text{P}}$ is not invariant under large $\text{SU}\qty(2)$ gauge transformations: by the footnote in \cref{sec:charges}, one of degree $n$ shifts it by $\pi n/\qty(4G_5g^2)=4\mathsf a\,n\cdot\frac g2$, with $\mathsf a$ of \eqref{eq:anomaly}, a whole number of quanta, so the lattice is mapped to itself. In the SCFT this is the spectral flow of the mixed anomaly: in an $\text{SU}\qty(2)_R$ background of instanton number $n$ each doublet of charge $q$, in units of $g/2$, has $n$ zero modes, so the charge flows by $\sum q\,n=2\mathsf k\,n$ quanta, with $\mathsf k=\pm2\mathsf a$ of \cref{sec:anomalies}. Each zero mode is a fermion, so the shift also preserves the relation between charge and fermion number.}. The Maxwell charge is not, since at the boundary, by \eqref{eq:q},
\begin{align}\label{eq:QPQMbdy}
 Q_{\text P}-Q_{\text M}=\frac{\mathrm{Vol}_\Sigma}{16\pi G_5}\qty(h\qty(\upsilon_0)+h_0)\,,
\end{align}
which moves continuously with the source $\upsilon_0$ and would shift the spectrum of $Q_{\text M}$ off the lattice. We therefore use $I_{\text P}$ in the following sections. The argument does not use supersymmetry, and holds for every saddle within the ansatz. In \cref{sec:susy} the supersymmetric saddles sit at $\varphi\equiv\beta\qty(\Phi-\Phi_*)=\pm2\pi\iu/g$, \eqref{eq:susypotential}, so that $Z=\mathrm{Tr}\,\eu^{-\beta(H-\Phi_*Q_{\text P})}\eu^{\varphi Q_{\text P}}$ with $\eu^{\varphi Q_{\text P}}=\qty(-1)^F$ by the same quantization, and $Z$ becomes an index.

Note that the boundary term in
\eqref{eq:CSboundaryaction} involves the Chern--Simons
functional of the full connection $A_\partial$ and not
the difference between the Chern--Simons functionals
of $A_\partial$ and $A_0$. The latter prescription
would amount to adding a further boundary term
proportional to
$B\wedge\mathrm{CS}_{\text{grav}}(\hat\omega)$.
On general boundary geometries such a term would shift
the mixed $\text{U}\qty(1)_r$--gravitational anomaly,
which is absent in the two-derivative bulk theory.
We therefore retain the contribution proportional
to $h_0$ in the Page charge. The holographic interpretation of the boundary term
\eqref{eq:CSboundaryaction}, including its dependence
on the global properties of $\Sigma$, will be discussed
in \cref{sec:holo}.

\section{Imposing supersymmetry}
\label{sec:susy}

We now look for supersymmetric solutions within the ansatz
\eqref{eq:ansatz}. To this end, we solve the Killing spinor
equations and determine the constraints imposed by
supersymmetry on the boundary and horizon data of the
solutions of \cref{sec:thermal}.

\subsection{Killing spinors and BPS equations}
\label{sec:BPSeqs}

The Killing spinor equations are obtained by setting the
supersymmetry variations of the gravitini and the dilatini
in \cref{sec:theory} to zero,
\begin{align}\label{eq:KSE}
 \mathcal D_\mu\varepsilon=0\,,
 \qquad
 \Delta\varepsilon=0\,.
\end{align}
We look for Killing spinors invariant under the isometries
of $\Sigma$ accompanied by the compensating
$\text{SU}\qty(2)$ gauge transformations discussed in
\cref{sec:ansatz}. The generators of the rotations of the
frame on $\Sigma$ and of the $\text{SU}\qty(2)$ gauge
transformations are, respectively,
\begin{align}
 J_I=-\frac14\epsilon_{IJK}\gamma^{\hat J\hat K}\,,
 \qquad
 T_I=\frac12\Gamma_I\Gamma_{45}\,.
\end{align}
The invariant spinors are singlets under the diagonal
$\text{SU}\qty(2)$ and thus satisfy
\begin{align}\label{eq:twistprojection}
 \qty(J_I+T_I)\varepsilon=0\,.
\end{align}
On the four-dimensional space of invariant spinors the
contribution of the twist connection $A_0^I$ to the
covariant derivative cancels that of the spin connection
on $\Sigma$. The three components of the gravitino
variation along $\Sigma$ then reduce to a single
independent equation. Furthermore, $\Gamma_{45}$
commutes with the Killing spinor operators on our ansatz,
which allows us to decompose the space of invariant
spinors into two two-dimensional eigenspaces,
\begin{align}\label{eq:Rprojection}
 \Gamma_{45}\varepsilon=\pm\iu\varepsilon\,.
\end{align}
Since the bosonic fields are independent of $t$, we can
take the Killing spinor to have a definite frequency
$\nu$. In each eigenspace we choose a basis
$\epsilon_1,\epsilon_2$ satisfying
\begin{align}
 \gamma^{\hat t}\gamma^{\hat r}\epsilon_1
 =\epsilon_1\,,
 \qquad
 \epsilon_2=\gamma^{\hat r}\epsilon_1\,,
\end{align}
and write the Killing spinor as
\begin{align}\label{eq:spinoransatz}
 \varepsilon=\eu^{-\iu\nu t}\zeta(r)
 \qty(\epsilon_1+\tan\frac{\alpha(r)}2\epsilon_2)\,,
\end{align}
where $\zeta$ and $\alpha$ are functions of $r$.

\newpage
In the radial gauge $N=1$, the dilatino variation and
the components of the gravitino variation along $t$
and $\Sigma$ determine the radial derivatives of the
bosonic fields and the electric potential $b$. The
radial component of the gravitino variation determines
the derivatives of $\alpha$ and $\zeta$. Introducing
\begin{align}\label{eq:BPSW}
 W=\frac{g}{3}\qty(\frac1{X^2}+2X)\,,
\end{align}
the Killing spinor equations \eqref{eq:KSE} for the spinor \eqref{eq:spinoransatz} on the ansatz \eqref{eq:ansatz} reduce to the BPS equations
\begin{align}\label{eq:BPSequations}
\begin{aligned}
 \frac{g_\Sigma'}{g_\Sigma}
 &=\pm\sin\alpha
 \qty(2W+\frac{\kappa-\upsilon^2}{g g_\Sigma X})\,,\\
 \frac{g_{tt}'}{g_{tt}}
 &=\pm\frac1{\sin\alpha}
 \qty(2(2+\cos 2\alpha)W
 +\cos 2\alpha\frac{\kappa-\upsilon^2}{g g_\Sigma X})
 +\frac{4\iu\upsilon\cot\alpha}{\sqrt{g_\Sigma}}\,,\\
 \frac{X'}{X}
 &=\mp\frac1{\sin\alpha}
 \qty[
 \frac{2g}{3}\qty((2+\cos 2\alpha)X
 -\frac{\sin^2\alpha}{X^2})
 +\cos 2\alpha\frac{\kappa-\upsilon^2}
 {2g g_\Sigma X}
 ]
 -\frac{2\iu\upsilon\cot\alpha}{\sqrt{g_\Sigma}}\,,\\
 \upsilon'
 &=\pm\frac{4gX\upsilon}{\sin\alpha}
 -\iu\cot\alpha
 \frac{4g^2g_\Sigma X^2+\kappa-\upsilon^2}
 {\sqrt{g_\Sigma}}\,,\\
 \alpha'
 &=\pm\cos\alpha
 \qty[
 g\qty(\frac1{X^2}+6X)
 +\frac{3(\kappa-\upsilon^2)}{2g g_\Sigma X}
 ]
 +\frac{6\iu\upsilon}{\sqrt{g_\Sigma}}\,,\\
 b&=\pm\frac{2\nu}{g}
 -\iu\cot\alpha\frac{\sqrt{g_{tt}}}{X^2}\,.
\end{aligned}
\end{align}
Here and in the following the upper and lower signs
correspond to the two eigenspaces in
\eqref{eq:Rprojection}. We omit the equation for
$\zeta$, which determines the normalization of the
Killing spinor along the flow. The first five equations in \eqref{eq:BPSequations}
constitute a closed system of first-order differential
equations, with $b$ determined algebraically by the
last equation. The two systems corresponding to the
two choices of sign are related by
$(b,\upsilon,\alpha)\to(-b,-\upsilon,-\alpha)$.
We have checked that \eqref{eq:BPSequations} imply
the equations of motion and the Hamiltonian constraint
of \cref{sec:radial}.

\subsection{Supersymmetric boundary conditions}
\label{sec:susyBC}

We now impose \eqref{eq:BPSequations} on the asymptotic
and near-horizon expansions obtained in \cref{sec:thermal}.
At the asymptotic boundary, the leading terms in the
first equation of \eqref{eq:BPSequations} require
$\alpha\to\pm\pi/2$. Solving the equations order by
order in $z=\eu^{-gr}$, we find that the frequency
of the Killing spinor and the scalar source are
given by
\begin{align}\label{eq:susyUVsources}
 \nu&=\pm\frac12\qty(
 g\Phi+\frac{c_t}{c_\Sigma}\upsilon_0)\,, \quad X_0 =\frac{\upsilon_0^2-\kappa}
 {2g^2c_\Sigma^2}\,.
\end{align}
Supersymmetry further imposes two relations among
the four independent responses in
\eqref{eq:UVresponses},
\begin{align}\label{eq:susyUVresponses}
\begin{aligned}
 b^{(2,0)}&=\frac{3c_t}{2gc_\Sigma}\qty(2\upsilon_0X^{(2,0)}-\upsilon^{(2,0)})\,,\\
 g_\Sigma^{(4,0)}&=\frac{\kappa^2+6\kappa\upsilon_0^2-3\upsilon_0^4}{64g^4c_\Sigma^2}+\frac{\qty(\kappa+3\upsilon_0^2)X^{(2,0)}-2\upsilon_0\upsilon^{(2,0)}}{8g^2}-\frac{c_\Sigma^2}2\qty(X^{(2,0)})^2\,.
\end{aligned}
\end{align}
The asymptotic solution is therefore specified by
$c_t$, $c_\Sigma$, $\Phi$, $\upsilon_0$ and the two
responses $X^{(2,0)}$ and $\upsilon^{(2,0)}$. Note that supersymmetry leaves the deformation of the
twist $\upsilon_0$ arbitrary and instead fixes the
source of the scalar. In contrast to the supersymmetric
black strings of \cite{Bobev:2026jqd}, imposing
supersymmetry does not remove the logarithmic terms
in the asymptotic expansion. The relation between
$X_0$ and $\upsilon_0$ in \eqref{eq:susyUVsources}
does, however, remove the dependence of the energy
and the on-shell action on constant Weyl rescalings
of the boundary metric, as discussed in
\Cref{app:counterterms}.

At the horizon, substituting \eqref{eq:IRseries}
into \eqref{eq:BPSequations} and requiring a horizon
of non-vanishing radius gives $\alpha(0)=0$ and
\begin{align}\label{eq:susyIR}
\begin{aligned}
 \nu&=\frac{\iu\pi}{\beta}\,,\qquad
 \upsilon_h=\pm\iu\qty(2gL_hX_h-\sqrt{-\kappa})\,,\\
 \beta b^{(2)}&=\pm2\pi\iu\,\frac{gL_h\qty(1+2X_h^3)-3X_h^2\sqrt{-\kappa}}{L_hX_h^4}\,.
\end{aligned}
\end{align}
Here we have chosen one of the two branches of the
horizon equations, corresponding to the choice of
sign of $\sqrt{-\kappa}$. The independent horizon
data are thus $\beta$, $L_h$ and $X_h$. The value of $\nu$ in \eqref{eq:susyIR} is the one
that regularity at the horizon requires. With
$t=-\iu\tau$ and $\tau\sim\tau+\beta$
\begin{align}
 \eu^{-\iu\nu t}
 =\eu^{-\iu\pi\tau/\beta}\,,
\end{align}
so the Killing spinor is antiperiodic in $\tau$, the
direction that shrinks at the horizon.
Equating the values of the frequency $\nu$ at the
asymptotic boundary and at the horizon, we obtain
\begin{align}\label{eq:susypotential}
 \varphi\equiv\beta(\Phi-\Phi_*)
 =\pm\frac{2\pi\iu}{g}\,,
 \qquad
 \Phi_*=-\frac{\upsilon_0c_t}{gc_\Sigma}\,.
\end{align}
This is the analogue of the supersymmetric constraint
on the chemical potentials found in
\cite{Bobev:2026jqd}. In terms of the $\Sigma$-normalized
sources introduced in \eqref{eq:UVinvariants}, the
supersymmetric locus is specified by the two
conditions
\begin{align}\label{eq:susylocus}
 \widehat{\beta}(g\widehat{\Phi}+\upsilon_0)
 =\pm2\pi\iu\,,
 \qquad
 \widehat{X}_0=\frac{\upsilon_0^2-\kappa}{2g^2}\,.
\end{align}
Of the four independent sources of the thermal black
holes, two remain free upon imposing supersymmetry.
We take these to be $\widehat{\beta}$ and $\upsilon_0$. For real $\widehat{\beta}$ and $\upsilon_0$, the electric
potential in \eqref{eq:susylocus} is complex, and the
boundary data corresponding to the two choices of sign
are complex conjugate to one another. Thus, at finite
$\beta$, supersymmetry requires us to consider
complex solutions of the BPS equations \eqref{eq:BPSequations}, which, as checked in \cref{sec:BPSeqs}, solve the equations of motion.

\subsection{The on-shell action on the supersymmetric locus}
\label{sec:susythermo}

We now evaluate the thermodynamic quantities of
\cref{sec:thermo} on the supersymmetric locus. Substituting
\eqref{eq:susyUVsources} and
\eqref{eq:susyUVresponses} into the expressions for
the energy and the Maxwell charge, we find
\begin{align}\label{eq:casimirrelation}
 E-\Phi_*Q_{\text M}=\mathcal E_{\text M}\,,
\end{align}
where
\begin{align}\label{eq:casimirenergy}
 \mathcal E_{\text M}
 =-\frac{3c_t\,\mathrm{Vol}_\Sigma}
 {64\pi G_5g^3c_\Sigma}
 \upsilon_0^2(\upsilon_0^2-2\kappa)\,.
\end{align}
In particular, the dependence on the responses
$X^{(2,0)}$ and $\upsilon^{(2,0)}$ cancels and
$\mathcal E_{\text M}$ is a function of the sources
alone. Similarly, using \eqref{eq:thermalcharges},
we find
\begin{align}\label{eq:pagecasimir}
 \mathcal E_{\text P}
 &\equiv E-\Phi_*Q_{\text P}
 =\mathcal E_{\text M}+\mathcal E_{\text{mix}}\,,
 \\
 \mathcal E_{\text{mix}}
 &=-\Phi_*(Q_{\text P}-Q_{\text M})\,,
 \nonumber
\end{align}
which also depends only on the sources. These
expressions are obtained in the renormalization
scheme defined by \eqref{eq:counterterms}. We discuss
the effect of finite counterterms on $\mathcal E_{\text M}$
and $\mathcal E_{\text P}$ in \cref{app:susycounterterms},
and what the term linear in $\beta$ means in \cref{sec:Escheme}.
Since the Page charge is conserved along the radial
direction, we can evaluate it using the horizon
data. From \eqref{eq:UVIRrelation} we have
\begin{align}
 q_{\text P}-h_0
 =\frac{\beta L_h^3X_h^4}{\pi}b^{(2)}
 +\frac{\upsilon_h^3-3\kappa\upsilon_h}{2g^2}\,.
\end{align}
Substituting the supersymmetric horizon data
\eqref{eq:susyIR}, we find
\begin{align}\label{eq:susyPage}
 q_{\text P}-h_0
 =\pm\iu\qty(
 2gL_h^3+\frac{\kappa\sqrt{-\kappa}}{g^2})\,.
\end{align}
Thus both the entropy and the Page charge on the
supersymmetric locus are determined by the horizon
radius.

Using $\beta\Phi=\varphi+\beta\Phi_*$, the quantum
statistical relations \eqref{eq:QSRM} and
\eqref{eq:QSRP} can be written as
\begin{align}\label{eq:susyactionsplit}
 \begin{aligned}
 I_{\text M}
 &=\beta\mathcal E_{\text M}+\mathcal I_{\text M}\,,
 \qquad
 \mathcal I_{\text M}=-\mathcal S-\varphi Q_{\text M}\,,
 \\
 I_{\text P}
 &=\beta\mathcal E_{\text P}+\mathcal I_{\text P}\,,
 \qquad
 \mathcal I_{\text P}=-\mathcal S-\varphi Q_{\text P}\,.
 \end{aligned}
\end{align}
Upon substituting the entropy
\eqref{eq:thermalentropy}, the Page charge
\eqref{eq:susyPage} and the constraint
\eqref{eq:susypotential}, the dependence on $L_h$
cancels and we obtain
\begin{align}\label{eq:susyIP}
 \mathcal I_{\text P}
 =\frac{\mathrm{Vol}_\Sigma}{8G_5g^3}
 \qty(\kappa\sqrt{-\kappa}\mp\iu g^2h_0)\,.
\end{align}
The corresponding expression for $\mathcal I_{\text M}$
follows from \eqref{eq:actionshift},
\begin{align}\label{eq:susyIM}
 \mathcal I_{\text M}
 &=\mathcal I_{\text P}
 +\varphi(Q_{\text P}-Q_{\text M}) =\frac{\mathrm{Vol}_\Sigma}{16G_5g^3}
 \qty[
 2\kappa\sqrt{-\kappa}
 \pm\iu(\upsilon_0^3-3\kappa\upsilon_0)
 ]\,.
\end{align}
Unlike $\mathcal I_{\text M}$, the action
$\mathcal I_{\text P}$ is independent of the
deformation of the twist $\upsilon_0$. The dependence
of $I_{\text P}$ on $\upsilon_0$ is entirely
contained in the term linear in $\beta$.
Furthermore, $\mathcal I_{\text P}$ retains the
contribution $h_0$ associated with the twist
connection, which cancels from $\mathcal I_{\text M}$.

\subsection{An analytical solution at the flat point}
\label{sec:flatpoint}

A family of supersymmetric solutions can be obtained
analytically at $\upsilon^2=\kappa$ with
$\upsilon'=0$, for which the $\text{SU}\qty(2)$
connection is flat. The equations of motion then
reduce to those of the single-charge truncation
of the STU model. Setting $g=1$ and $\kappa=-1$,
the supersymmetric solution reads
\begin{align}\label{eq:flatpointmetric}
 \dd s^2
 &=-H^{-2/3}f\,\dd t^2
 +\frac{H^{1/3}}{f}\dd\rho^2
 +H^{1/3}\rho^2\dd s_\Sigma^2\,,
 \\
 X&=H^{1/3}\,,\qquad
 \upsilon=\pm\iu\,,\qquad
 b=\pm\iu\qty(1+k_q-\frac1H)\,,
 \nonumber
\end{align}
where
\begin{align}
 H=1-\frac{k_q}{\rho^2}\,,\qquad
 f=\rho^2-1-k_q\,.
\end{align}
For $k_q>-1$, the horizon is located at
$\rho_h=\sqrt{1+k_q}$, where $b=0$.
Regularity at the horizon fixes $\beta$,
\begin{align}
 \beta=\frac{4\pi\sqrt{H(\rho_h)}}{f'(\rho_h)}
 =\frac{2\pi}{1+k_q}\,.
\end{align}
The solution is asymptotically locally AdS$_5$
with $c_t=c_\Sigma$ and boundary data
\begin{align}
 \Phi=\pm\iu k_q\,,\qquad
 \upsilon_0=\pm\iu\,,\qquad X_0=0\,.
\end{align}
These satisfy the supersymmetric constraint
\eqref{eq:susypotential}. The entropy is given by
\begin{align}
 \mathcal S=\frac{\mathrm{Vol}_\Sigma}{4G_5}(1+k_q)
 =\frac{\pi\,\mathrm{Vol}_\Sigma}{2G_5\beta}\,.
\end{align}
At $k_q=0$ the solution reduces to the massless
hyperbolic black hole.

\subsection{Numerics}
\label{sec:susynumerics}

The BPS equations admit a real section on which the metric
and the scalar are real, while the gauge functions are purely
imaginary. Indeed, setting
\begin{align}\label{eq:susyrealsection}
 \upsilon=\iu u\,,\qquad b=\iu B\,,\qquad
 g_{tt},g_\Sigma,X,\alpha,u,B\in\mathbb R\,,
\end{align}
the equations \eqref{eq:BPSequations} reduce to a real
system. We take the upper sign and set $g=1$, $\kappa=-1$
and $\beta=2\pi$. The horizon conditions \eqref{eq:susyIR}
then give
\begin{align}
 u_h=2L_hX_h-1\,,\qquad
 B^{(2)}=\frac{L_h(1+2X_h^3)-3X_h^2}{L_hX_h^4}\,.
\end{align}
The two real parameters $L_h$ and $X_h$ can be varied to
fix the two real boundary quantities $\widehat\beta$ and
$u_0=-\iu\upsilon_0$. The remaining sources are determined
by \eqref{eq:susylocus}, which on this section reads
\begin{align}
 \widehat\beta(\widehat B+u_0)=2\pi\,,\qquad
 \widehat X_0=\frac{1-u_0^2}{2}\,,\qquad
 \widehat B=-\iu\widehat\Phi\,.
\end{align}

\begin{figure}[t]
 \centering
 \includegraphics[width=\textwidth,trim=0 24pt 0 0,clip]{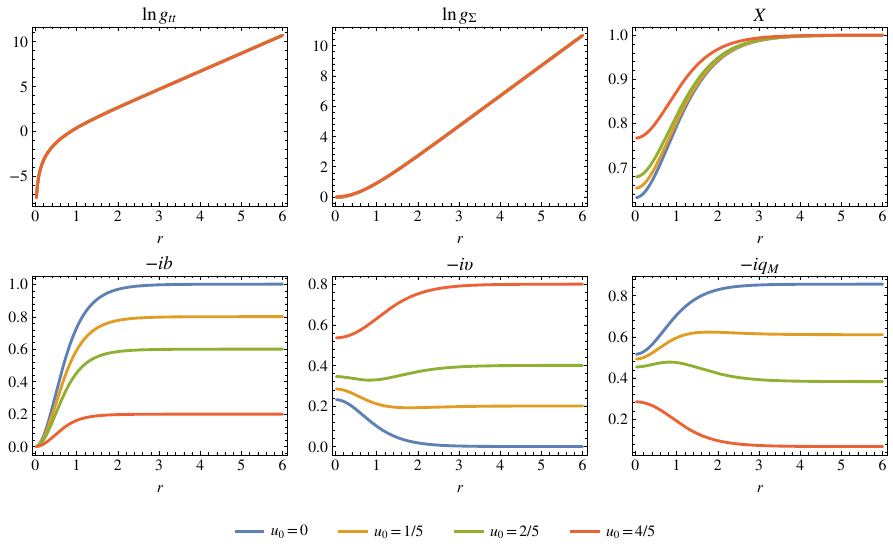}
 \caption{Radial profiles on the real section of the BPS
 equations for $g=1$, $\kappa=-1$, $\beta=2\pi$ and
 $\widehat\beta=2\pi$. The gauge functions and the Maxwell
 flux are shown after division by $\iu$.
 The colors label the solutions as in
 \cref{tab:susyreal}.}
 \label{fig:susyrealprofiles}
\end{figure}

We integrate outwards from the horizon, using the variables
\begin{align}
 \xi=r^2\,,\qquad
 \qty(\log\frac{g_{tt}}{r^2},\log g_\Sigma,
 \log X,u,\frac{\alpha}{r})\,.
\end{align}
These admit a Taylor expansion in $\xi$ at the horizon.
We use the expansion through order $\xi^5$ to start the
integration at $r=1/80$, integrate to $r=8$, and extract
the sources by matching the asymptotic expansion on
$4\leq r\leq8$. \Cref{fig:susyrealprofiles} shows
four flows at fixed $\widehat\beta=2\pi$, with the
corresponding horizon data in \cref{tab:susyreal}.

\begin{table}[t]
 \centering
 \begin{tabular}{c|c|cc}
 \hline
 & Boundary data
 & \multicolumn{2}{c}{Horizon data}\\
 \hline
 & $u_0=-\iu\upsilon_0$ & $L_h$ & $X_h$ \\
 \hline
 \swatch{solA} & $0$   & $0.975278$ & $0.631159$ \\
 \swatch{solB} & $1/5$ & $0.984033$ & $0.652382$ \\
 \swatch{solC} & $2/5$ & $0.991590$ & $0.678259$ \\
 \swatch{solD} & $4/5$ & $1.001730$ & $0.766347$ \\
 \hline
 \end{tabular}
 \caption{The boundary and horizon data of the four
 supersymmetric solutions in
 \cref{fig:susyrealprofiles}, each row in the color of its curves, with
 $\kappa=-1$, $g=1$, $\beta=2\pi$ and $\widehat\beta=2\pi$.}
 \label{tab:susyreal}
\end{table}

The residuals in the fitted values of $\widehat\beta$
and $u_0$ are below $2\times10^{-11}$. The scalar-source
relation is reproduced to within $10^{-7}$ and the
chemical potential constraint to within $10^{-11}$.
The conserved combination $-\iu(q_{\text P}-h_0)$,
computed along the flow, agrees with $2L_h^3-1$ to
within $4\times10^{-8}$ on $r\leq6$.

The real section has imaginary $\upsilon_0$, except at
the pure twist. To reach real $\upsilon_0$, we complexify
the horizon parameters. The BPS equations and the regular
horizon expansion are analytic in these parameters locally,
with a fixed choice of branches. On any finite radial interval on which the flow remains
regular, the solutions therefore admit local analytic
continuation. Where the asymptotically AdS flows persist
and the map from
$(L_h,X_h)$ to $(\widehat\beta,\upsilon_0)$ is locally
invertible, the continuation can also be parametrized by
the boundary sources. The numerical Jacobian of the real
shooting map, evaluated using the UV fit, is non-degenerate at the points in
\Cref{tab:susyreal}, in particular at the pure twist.

We check the continuation by shooting directly with complex
horizon data. At $\widehat\beta=2\pi$ we obtain solutions
with real $\upsilon_0=1/2,1,2$, starting from the pure twist.
We also obtain solutions at $\upsilon_0=1$ for
$\widehat\beta=\pi,4\pi,8\pi$. The complex solutions satisfy
the supersymmetric UV conditions and the Page charge relation
of \cref{sec:susythermo}. The opposite sign sector is obtained by complex
conjugation for real boundary data.

\section{Holographic interpretation}\label{sec:holo}
Romans' theory is a consistent truncation of type IIB supergravity on $S^5$ \cite{Lu:1999bw} and of every supersymmetric $\text{AdS}_5$ solution of eleven-dimensional supergravity with sixteen supercharges \cite{Gauntlett:2007sm}. Its solutions therefore describe a universal sector of every holographic 4d $\mathcal N=2$ SCFT, and our boundary conditions are the $\text{SU}\qty(2)_R$ topological twist of such an SCFT on $\Sigma$ \cite{Bobev:2017uzs}. At leading order at large $N$ its conformal anomalies are \cite{Henningson:1998gx}
\begin{align}\label{eq:anomaly}
  \mathsf a=\mathsf c=\frac{\pi}{8g^3G_5}\,.
\end{align}
We keep $\kappa$ general, and say where a result needs $\kappa=-1$. On the supersymmetric locus of \cref{sec:susy} the potential, measured from $\Phi_*=-\upsilon_0c_t/\qty(g\,c_\Sigma)$, is fixed
\begin{align}\label{eq:varphi}
  \varphi\equiv\beta\qty(\Phi-\Phi_*)=\pm\frac{2\pi\iu}g\,,
\end{align}
the sign being that of $\Gamma_{45}=\pm\iu$ on the preserved supersymmetry. Each sign gives a family of saddles, and at real $\beta$, $\upsilon_0$ the two families are complex conjugate to each other. With $\beta\Phi=\varphi+\beta\Phi_*$ the quantum statistical relation of \cref{sec:thermo} splits into a $\beta$-independent part and a part linear in $\beta$
\begin{align}\label{eq:Isplit}
  I_{\text P}=\beta E-\mathcal S-\beta\Phi\,Q_{\text P}=\mathcal I_{\text P}+\beta\,\mathcal E_{\text P}\,,\qquad \mathcal I_{\text P}=-\mathcal S-\varphi\,Q_{\text P}\,,\qquad \mathcal E_{\text P}=E-\Phi_*Q_{\text P}\,.
\end{align}
On the locus $\mathcal E_{\text P}$ depends on the sources alone, by the relation \eqref{eq:casimirrelation}. $\mathcal I_{\text P}$ is the Chern--Simons functional of a flat $\text{SL}\qty(2,\mathbb C)$ connection, a complexified $\text{SU}\qty(2)_R$ background, the same for every $\upsilon_0$, and equal on the two saddles to the actions of the Euclidean black holes that Choi, Gang and Kim find from M5-branes \cite{Choi:2020baw}. To interpret $\mathcal E_{\text P}$ we then read the sources as a background of the 4d field theory, in which $\upsilon_0$ is a Weyl rate, and find $\mathcal E_{\text P}$ to be the sum of two anomalies.

\subsection{\texorpdfstring{$\mathcal I_{\text P}$}{IP} as a Chern--Simons functional}
On each slice of constant $r$ the $\text{SU}\qty(2)$ field restricted to $\Sigma$ gives the $\text{SU}\qty(2)_R$ background of the field theory
\begin{align}\label{eq:calA}
  \mathcal A_\upsilon=\sqrt2\,g\,A^IT_I=\hat\omega+\upsilon\,\hat e\,,\qquad \upsilon=\upsilon\qty(r)\,,
\end{align}
with $T_I=-\frac{\iu}2\sigma_I$, $\hat\omega=\hat\omega^IT_I$ and $\hat e=\hat e^IT_I$: the spin connection of $\Sigma$, deformed by $\upsilon$ times the coframe. As $r$ runs from the horizon to the boundary, the connection moves along this one-parameter family, from $\mathcal A_{\upsilon_h}$ to the background of the field theory $\mathcal A_\partial=\mathcal A_{\upsilon_0}$. With the Chern--Simons functional in a global gauge (\cref{sec:charges})
\begin{align}
  \mathcal C\qty[\mathcal A]=\frac{\iu}2\int_\Sigma\mathrm{Tr}\qty(\mathcal A\wedge\dd\mathcal A+\frac23\,\mathcal A\wedge\mathcal A\wedge\mathcal A)
\end{align}
and $\mathrm{Tr}\qty(\mathcal A\wedge\dd\mathcal A+\frac23\mathcal A^3)=-g^2\,\mathrm{CS}_3\qty(A)$, the boundary term of \eqref{eq:CS2forms} is a Chern--Simons functional, and so is the difference of the two charges \eqref{eq:q}. With $1/\qty(32\pi G_5)=\mathsf a\,g^3/\qty(4\pi^2)$ from \eqref{eq:anomaly}
\begin{align}\label{eq:QPQM}
  \frac12\int_\Sigma\mathrm{CS}_3\qty(A)=\frac{\iu}{g^2}\,\mathcal C\qty[\mathcal A]\,,\qquad Q_{\text P}-Q_{\text M}=\frac{\iu\,\mathsf a\,g}{2\pi^2}\,\mathcal C\qty[\mathcal A_\partial]\,.
\end{align}
Along the family
\begin{align}\label{eq:CSSigma}
  \mathcal C\qty[\mathcal A_\upsilon]=\mathcal C\qty[\hat\omega]-\frac{\iu}2\qty(\upsilon^3-3\kappa\upsilon)\mathrm{Vol}_\Sigma\,,
\end{align}
the $\upsilon$-dependence being $-\iu g^2h\qty(\upsilon)\mathrm{Vol}_\Sigma$, with $h$ of \eqref{eq:fluxes}. To see this, differentiate in $\upsilon$. With $\mathcal F=\dd\mathcal A+\mathcal A\wedge\mathcal A$ we have
\begin{align}\label{eq:dCS}
  \begin{aligned}
    \delta\,\mathrm{Tr}\qty(\mathcal A\wedge\dd\mathcal A+\frac23\,\mathcal A\wedge\mathcal A\wedge\mathcal A)&=2\,\mathrm{Tr}\qty(\delta\mathcal A\wedge\mathcal F)-\dd\,\mathrm{Tr}\qty(\mathcal A\wedge\delta\mathcal A)\,,\\
    \Longrightarrow\qquad \delta\mathcal C\qty[\mathcal A]&=\iu\int_\Sigma\mathrm{Tr}\qty(\delta\mathcal A\wedge\mathcal F)\,.
  \end{aligned}
\end{align}
The right-hand side is gauge invariant, since $\delta\mathcal A$ and $\mathcal F$ both transform by conjugation, so we may evaluate it in our chart. With $\delta\mathcal A=\delta\upsilon\,\hat e$, the part of \eqref{eq:Fansatz} along $\Sigma$, $\mathcal F=\frac{\upsilon^2-\kappa}2\,\epsilon^{IJK}\hat e^J\wedge\hat e^K\,T_I$, and $\mathrm{Tr}\qty(T_IT_J)=-\frac12\delta_{IJ}$, we obtain
\begin{align}
  \frac{\dd}{\dd\upsilon}\,\mathcal C\qty[\mathcal A_\upsilon]=\iu\int_\Sigma\mathrm{Tr}\qty(\hat e\wedge\mathcal F)=-\frac{3\iu}2\qty(\upsilon^2-\kappa)\mathrm{Vol}_\Sigma\,.
\end{align}
Integrating from $\upsilon=0$ gives \eqref{eq:CSSigma}. The constant $\mathcal C\qty[\hat\omega]=-\iu g^2h_0\mathrm{Vol}_\Sigma$, the Chern--Simons invariant of $\Sigma$, is not the integral of a local density, so the derivative cannot reach it (\cref{sec:charges}).

Note that, unlike in the black string of \cite{Bobev:2026jqd}, no patches or interfaces are needed. There the twist is implemented by a $\text{U}\qty(1)$ field with magnetic flux through $\Sigma_{\mathfrak g}$. It appears bare in the Chern--Simons term $\mathcal A\wedge\mathcal F\wedge\mathcal F$, so it must be defined on patches, and the action picks up interface terms. Here the twist is implemented by the $\text{SU}\qty(2)$ field, which carries no flux, and the field that appears bare in $-\frac12F^I\wedge F^I\wedge B$ is $B=b\,\dd t$, electric and globally defined.

Since $\mathcal F\propto\upsilon^2-\kappa$, the family contains two flat connections, $\hat\omega\pm\iu\sqrt{-\kappa}\,\hat e$. On $S^3$ they are real, $\hat\omega\pm\hat e$. On a hyperbolic $\Sigma$ they are complex, $\hat\omega\pm\iu\,\hat e$, and their Chern--Simons functional is the complex volume of $\Sigma$ \cite{Neumann:1985yjj,Yoshida:1985,Neumann:2004}. Choi, Gang and Kim define the Chern--Simons invariant $\mathrm{cs}_\Sigma$ by $\mathcal C\qty[\hat\omega+\iu\,\hat e]=\mathrm{Vol}_\Sigma+\iu\,\mathrm{cs}_\Sigma$ \cite{Choi:2020baw}, so by \eqref{eq:CSSigma} at $\kappa=-1$
\begin{align}\label{eq:CSabs}
  \mathcal C\qty[\hat\omega]=\iu\,\mathrm{cs}_\Sigma\,,\qquad \mathcal C\qty[\hat\omega\mp\iu\,\hat e]=\mp\qty(\mathrm{Vol}_\Sigma\mp\iu\,\mathrm{cs}_\Sigma)\,.
\end{align}
The Page charge is conserved, so $\mathcal I_{\text P}=-\mathcal S-\varphi\,Q_{\text P}$ can be read at the horizon. With the supersymmetric horizon data of \cref{sec:susy}
\begin{align}\label{eq:horizonPage}
  \mathcal S=\frac{2\mathsf a}{\pi}\,g^3L_h^3\,\mathrm{Vol}_\Sigma\,,\qquad Q_{\text P}=\frac{\iu\,\mathsf a\,g}{2\pi^2}\qty(\mathcal C\qty[\hat\omega]\pm\qty(2g^3L_h^3+\kappa\sqrt{-\kappa})\mathrm{Vol}_\Sigma)
\end{align}
the horizon radius cancels, and $\mathcal I_{\text P}$ is the Chern--Simons functional of one flat connection
\begin{align}\label{eq:IPflat}
  \boxed{\;\mathcal I_{\text P}=\pm\frac{\mathsf a}{\pi}\,\mathcal C\qty[\hat\omega\mp\iu\sqrt{-\kappa}\,\hat e]=\frac{\mathsf a}{\pi}\qty(\kappa\sqrt{-\kappa}\,\mathrm{Vol}_\Sigma\pm\mathcal C\qty[\hat\omega])\;}
\end{align}
for every $\upsilon_0$. Equivalently, the entropy is the Page charge measured from the flat connection, $\mathcal S=-\varphi\qty(Q_{\text P}-\frac{\iu\mathsf a g}{2\pi^2}\,\mathcal C\qty[\hat\omega\mp\iu\sqrt{-\kappa}\,\hat e])$, and $\mathcal I_{\text P}$ is the boundary term with the flat connection in place of $\mathcal A_\partial$. On a hyperbolic $\Sigma$, by \eqref{eq:CSabs}
\begin{align}\label{eq:IPH3}
  \mathcal I_{\text P}=-\frac{\mathsf a}{\pi}\qty(\mathrm{Vol}_\Sigma\mp\iu\,\mathrm{cs}_\Sigma)\,,
\end{align}
and the two saddles differ by a phase.
For $\kappa=-1$, by Mostow rigidity $\mathrm{Vol}_\Sigma$ is a topological invariant of $\Sigma$, but unlike $\mathrm{Vol}\qty(\mathbb H^2/\Gamma)=4\pi\qty(\mathfrak g-1)$ it is not a characteristic number. Accordingly, $\mathrm{Re}\,\mathcal I_{\text P}$ does not follow from anomaly matching, since a one-dimensional theory has no anomalies to match \cite{Bobev:2017uzs}. It is minus the entropy of the extremal supersymmetric black hole of Nieder and Oz \cite{Nieder:2000kc}, $\mathcal S_{\text{BPS}}=\mathsf a\,\mathrm{Vol}_\Sigma/\pi$ \cite{Bobev:2017uzs,Bae:2019poj}, which by \eqref{eq:horizonPage} fixes $g^3L_h^3=\frac12$, the radius of $\Sigma$ in their $\text{AdS}_2\times\mathbb H^3$ near-horizon geometry.

The action $I_{\text M}$, whose quantum statistical relation has the Maxwell charge, differs from $I_{\text P}$ by the Legendre shift of \cref{sec:thermo}, $I_{\text M}=I_{\text P}+\beta\Phi\qty(Q_{\text P}-Q_{\text M})$. With the same split, $I_{\text M}=\mathcal I_{\text M}+\beta\,\mathcal E_{\text M}$ with $\mathcal E_{\text M}=E-\Phi_*Q_{\text M}$, and
\begin{align}\label{eq:IMCS}
  \begin{aligned}
  \mathcal I_{\text M}&=\mathcal I_{\text P}+\varphi\qty(Q_{\text P}-Q_{\text M})=\pm\frac{\mathsf a}{\pi}\qty(\mathcal C\qty[\hat\omega\mp\iu\sqrt{-\kappa}\,\hat e]-\mathcal C\qty[\mathcal A_\partial])\\
  &=\frac{\mathsf a}{\pi}\qty(\kappa\sqrt{-\kappa}\pm\frac{\iu}2\qty(\upsilon_0^3-3\kappa\upsilon_0))\mathrm{Vol}_\Sigma\,.
\end{aligned}
\end{align}
It is a difference of Chern--Simons functionals, in which $\mathcal C\qty[\hat\omega]$ cancels: $I_{\text M}$ sees no $\mathrm{cs}_\Sigma$, and instead depends on $\upsilon_0$ through the background $\mathcal A_\partial$.

That $\mathcal I_{\text P}$ is non-zero may seem to clash with a theorem: the renormalized action of every smooth supersymmetric filling with the boundary conditions of the Donaldson--Witten twist \cite{Witten:1988ze} vanishes \cite{BenettiGenolini:2018iuy}. Those boundary conditions set the $\text{U}\qty(1)$ gauge field to zero at the boundary. Our saddles are complex. They carry the holonomy $g\beta\Phi=g\varphi+g\beta\Phi_*$, with $g\varphi=\pm2\pi\iu$, around a circle that shrinks at the horizon. By \eqref{eq:susypotential} this makes the Killing spinor antiperiodic there. Our saddles therefore lie outside the class of \cite{BenettiGenolini:2018iuy}.

\subsection{The same black hole from M5-branes}
Here $\Sigma$ is hyperbolic, $\kappa=-1$. For $N$ M5-branes on a Riemann surface $C_{\mathfrak g}$ with the $\mathcal N=2$ twist of Maldacena and N\'u\~nez \cite{Maldacena:2000mw}, $\mathsf a\simeq\qty(\mathfrak g-1)N^3/3$\footnote{At large $N$, $\mathsf a\simeq\frac7{48}\qty(\mathfrak g-1)\mathsf a_{6d}$ \cite[eq.~(3.16)]{Bobev:2017uzs}, and $\mathsf a_{6d}\simeq\frac{16}7N^3$ for the $A_{N-1}$ theory.}, and the black hole is the 6d $\mathcal N=\qty(2,0)$ theory on $S^1_\beta\times C_{\mathfrak g}\times\Sigma$. Reducing on $\Sigma$ first gives a 3d theory on $S^1_\beta\times C_{\mathfrak g}$, whose dual Euclidean black holes have the actions \cite{Choi:2020baw}
\begin{align}\label{eq:CGK}
  I\qty[\mathrm{Bolt}_\pm]=-\frac{\mathsf a}{\pi}\qty(\mathrm{Vol}_\Sigma\pm\iu\,\mathrm{cs}_\Sigma)\,.
\end{align}
By \eqref{eq:IPH3} our two saddles are these
\begin{align}
  \mathcal I_{\text P}=I\qty[\mathrm{Bolt}_\mp]\,.
\end{align}
The agreement has three parts of different weight. The real part tests the normalization of $\mathcal C$. The phase is $\mathcal C\qty[\hat\omega]=\iu\,\mathrm{cs}_\Sigma$, which is the definition of $\mathrm{cs}_\Sigma$ and enters as an input. Which of our saddles is $\mathrm{Bolt}_+$ is a choice of orientation of $\Sigma$, since $\mathrm{cs}_\Sigma\to-\mathrm{cs}_\Sigma$ under its reversal. $\mathcal I_{\text M}$ would give the same real part on both saddles, and in place of $\mathrm{cs}_\Sigma$ a phase set by the source $\upsilon_0$, which vanishes at the pure twist.

Why should a five-dimensional saddle agree with a four-dimensional one? Both descend from the 6d theory on $S^1_\beta\times C_{\mathfrak g}\times\Sigma$. Reduced on $C_{\mathfrak g}$, it gives the 4d $\mathcal N=2$ theory on $S^1_\beta\times\Sigma$, whose universal sector is Romans' theory; reduced on $\Sigma$, the 3d theory of \cite{Choi:2020baw}. The supersymmetric partition function does not change under supersymmetric deformations, the sizes of the factors among them, so the two reductions give the same index \cite{Bae:2019poj}. The twisted index of the 4d theory on $S^1\times\Sigma$ is then a topological invariant of $\Sigma$, and at large $N$ it is dominated by the two flat connections $\hat\omega\pm\iu\,\hat e$, with $\log\abs{\mathcal Z}\simeq\mathsf a\,\mathrm{Vol}_\Sigma/\pi$ and a relative phase left undetermined \cite{Bae:2019poj}, which the gravity dual sets by $\mathrm{cs}_\Sigma$ \cite{Choi:2020baw}.
So the index part of the action agrees, and $\mathcal E_{\text P}$, which carries the 4d anomalies, need not. Nor does $\upsilon_0$ have a counterpart in three dimensions: the 4d minimal supergravity of \cite{Choi:2020baw} keeps the $\text{SU}\qty(2)_R$ background on $\Sigma$ fixed to the spin connection. In 5d $\upsilon_0$ is a background of the 4d theory, and $\mathcal I_{\text P}$ does not depend on it.

\subsection{The sources as a four-dimensional background}\label{sec:sources}
Romans' fields are dual to the stress-tensor multiplet of the 4d $\mathcal N=2$ SCFT, and their sources, read on a slice $r=r_c$ and brought to the boundary, are the background fields that couple to it. Together they form the $\mathcal N=2$ Weyl multiplet \cite{Klare:2013dka}. We write them in the normalization of the field theory, a calligraphic letter for the boundary value of the bulk field with the same letter
\begin{center}
\renewcommand{\arraystretch}{1.3}
\begin{tabular}{llll}
\hline
bulk field & operator & $\Delta$ & background field\\
\hline
$g_{\mu\nu}$ & stress tensor $T_{mn}$ & 4 & $g_{\qty(0)}=-c_t^2\,\dd t^2+c_\Sigma^2\,\dd s^2_\Sigma$\\
$A^I$ & $\text{SU}\qty(2)_R$ current & 3 & $\mathcal A=\sqrt2\,g\,A^I_\partial T_I=\hat\omega+\frac{\upsilon_0}{c_\Sigma}\,e$\\
$B$ & $\text{U}\qty(1)_r$ current & 3 & $\mathcal B=\frac g2\,B_\partial=\frac g2\,\Phi\,\dd t$\\
$X$ & scalar & 2 & $\mathcal X=2g^2X_0$\\
$\mathcal A^{\mathfrak a}$ & 2-form & 3 & $T^+=0$\\
\hline
\end{tabular}
\end{center}
Here $e=c_\Sigma\,\hat e$ is the coframe of $\Sigma$ in $g_{\qty(0)}$. The background is supersymmetric when the variations of the Weyl multiplet's gravitino and dilatino vanish \cite{Klare:2013dka}. In our variables, for the half with $\Gamma_{45}=\pm\iu$ of \cref{sec:holo}\footnote{In the variables of \cite{Klare:2013dka}, $A_{m}{}^x\sigma_x=\iu\,\mathcal A_m$, $A_{m0}=\mp\mathcal B_m$, $\tilde d=\mathcal X$, $\eta^i_-=\eta$, and their trace parameter is $\alpha=2\upsilon_0/c_\Sigma$.}
\begin{align}\label{eq:KZ}
  \qty(\nabla_m+\mathcal A_m\pm\iu\,\mathcal B_m)\varepsilon=\gamma_m\eta\,,\qquad \qty(\frac16\,\mathcal F_{mn}\gamma^{mn}\mp\frac{\iu}3\,\mathcal G_{mn}\gamma^{mn}+\frac{\mathcal X}2)\varepsilon=0\,,
\end{align}
with $\mathcal F=\dd\mathcal A+\mathcal A\wedge\mathcal A$ and $\mathcal G=\dd\mathcal B$. The first equation says that $\varepsilon$ is a conformal Killing spinor charged under the R-symmetry, with $\eta$ the parameter of S-supersymmetry. The second fixes the scalar. The derivative $\nabla+\mathcal A\pm\iu\,\mathcal B$ is the boundary value of $D_\mu$ of \cref{sec:theory} on the half $\Gamma_{45}=\pm\iu$, which is what the normalization of $\mathcal A$ and $\mathcal B$ is chosen for.

Supersymmetry does not need the sources to be constant. Keep the metric and the twist, and let the remaining sources be functions on $\Sigma$
\begin{align}\label{eq:bdyfunctions}
  \mathcal A=\hat\omega+\frac{\upsilon_0\qty(x)}{c_\Sigma}\,e\,,\qquad \mathcal B=\frac g2\,\Phi\qty(x)\,\dd t\,,\qquad \mathcal X=\mathcal X\qty(x)\,.
\end{align}
On $\mathbb R_t\times\Sigma$ the spinor is the singlet of the twist: a rotation of $\Sigma$ and the $\text{SU}\qty(2)_R$ rotation that accompanies it act on it with opposite generators. Along $\Sigma$ the twist part $\hat\omega$ of $\mathcal A$ then cancels the spin connection, and only the trace part $\frac{\upsilon_0}{c_\Sigma}e$ is left in the gravitino equation. Its component along $\Sigma$ fixes $\eta$, and its time component, with $\varepsilon\propto\eu^{-\iu\nu t}$, fixes $\nu$. In the dilatino equation $\mathcal G=0$, and on the singlet $\mathcal F_{mn}\gamma^{mn}\varepsilon=-3\,\frac{\upsilon_0^2-\kappa}{c_\Sigma^2}\,\varepsilon$, by the part of \eqref{eq:Fansatz} along $\Sigma$. Altogether \eqref{eq:KZ} holds if and only if, pointwise on $\Sigma$
\begin{align}\label{eq:bdysusy}
  \pm\nu=\mathcal B_t\qty(x)+\frac{\upsilon_0\qty(x)}2\,\frac{c_t}{c_\Sigma}\,,\qquad \mathcal X\qty(x)=\frac{\upsilon_0\qty(x)^2-\kappa}{c_\Sigma^2}\,,\qquad \eta=\frac{\iu\,\upsilon_0\qty(x)}{2c_\Sigma}\,\gamma^{\hat t}\varepsilon\,,
\end{align}
with $\nu$ constant. Nothing else is asked of the functions. The derivatives of $\upsilon_0$ enter the two equations only through $\partial_i\qty(\mathcal B_t+\frac{\upsilon_0}2\frac{c_t}{c_\Sigma})$, which the first condition sets to zero. So $\upsilon_0\qty(x)$ is free, and $\Phi\qty(x)$ and $X_0\qty(x)$ follow it.
The gravity side gives the same three conditions, for the same functions. Near the boundary the 5d Killing spinor is $\varepsilon_{5d}=z^{-1/2}\qty(\varepsilon_++z\,\varepsilon_-)+\dots$, and the gravitino variation at its two lowest powers in $z$ and the dilatino variation at $z^{3/2}$ impose \eqref{eq:bdysusy} pointwise, with $\varepsilon_+$ the spinor $\varepsilon$ and $\varepsilon_-$ proportional to $\eta$. None of the subleading coefficients of the Fefferman--Graham expansion enters.
The sources therefore mean the following in the field theory. $c_t$ and $c_\Sigma$ are the metric. The twist $A_0$ sets the $\text{SU}\qty(2)_R$ background equal to the spin connection of $\Sigma$. $\upsilon_0$ is the trace part of that background, free to be any function on $\Sigma$: a parameter of the supersymmetric background, not a coupling of the SCFT. $\Phi$ is the $\text{U}\qty(1)_r$ chemical potential, tied to $\upsilon_0$ through the frequency $\nu$. $X_0$ is the scalar source, fixed to the $\text{SU}\qty(2)_R$ curvature. At $\Phi=\Phi_*$ the spinor is static, $\nu=0$.

\subsection{The deformation is a Weyl rate}\label{sec:weyl}
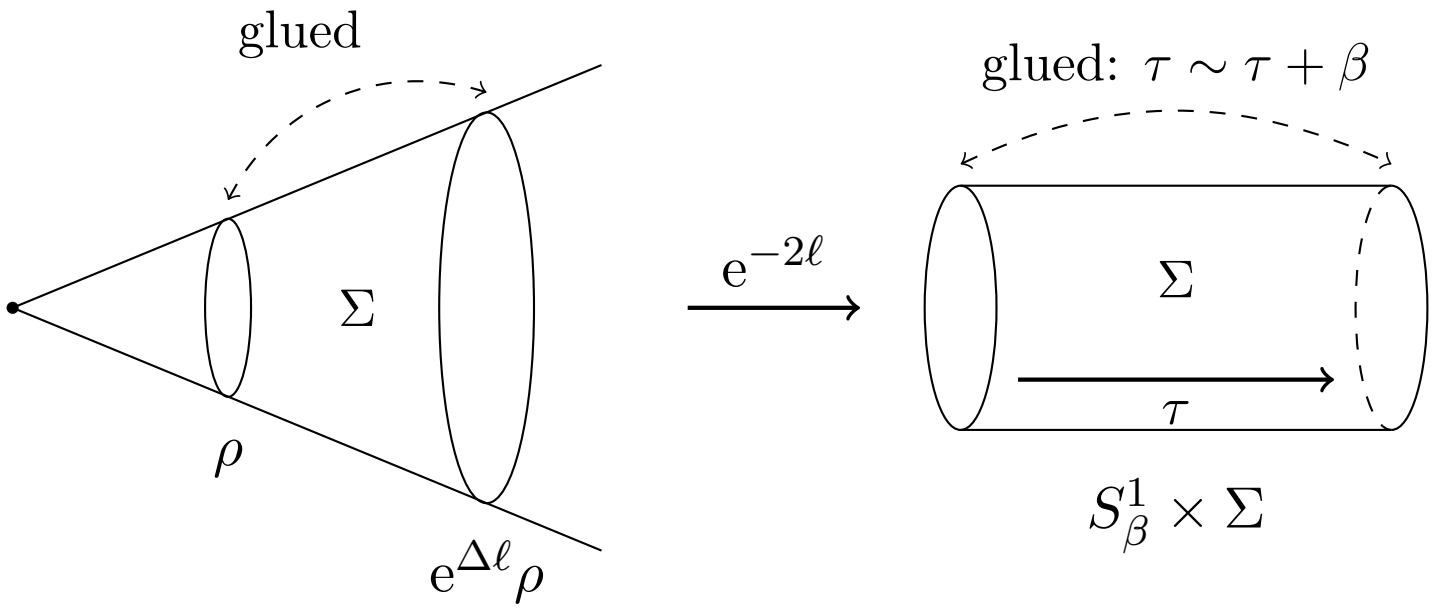
\begin{figure}[!ht]
\centering
\begin{tikzpicture}[scale=0.95]
\draw (0,0) -- (4.1,1.69);
\draw (0,0) -- (4.1,-1.69);
\fill (0,0) circle (1.2pt);
\draw (1.5,0) ellipse (0.16 and 0.62);
\draw (3.3,0) ellipse (0.33 and 1.36);
\node[below] at (1.5,-0.78) {$\rho$};
\node[below] at (3.3,-1.48) {$\eu^{\Delta\ell}\rho$};
\node at (2.4,0) {\small $\Sigma$};
\draw[<->,dashed] (1.5,0.75) to[bend left=40] (3.3,1.5);
\node[above] at (2.0,1.6) {\small glued};
\draw[->,thick] (4.7,0) -- node[above]{$\eu^{-2\ell}$} (5.9,0);
\draw (6.6,0.85) -- (9.6,0.85);
\draw (6.6,-0.85) -- (9.6,-0.85);
\draw (6.6,0) ellipse (0.25 and 0.85);
\draw (9.6,-0.85) arc (-90:90:0.25 and 0.85);
\draw[dashed] (9.6,0.85) arc (90:270:0.25 and 0.85);
\draw[<->,dashed] (6.6,1.0) to[bend left=25] node[above]{\small glued: $\tau\sim\tau+\beta$} (9.6,1.0);
\node at (8.1,0.2) {\small $\Sigma$};
\draw[->,thick] (7.0,-0.5) -- node[below]{\small $\tau$} (9.2,-0.5);
\node[below] at (8.1,-1.05) {$S^1_\beta\times\Sigma$};
\end{tikzpicture}
\caption{Left: the cone \eqref{eq:cone}, each slice a copy of $\Sigma$, and the shell between $\rho$ and $\eu^{\Delta\ell}\rho$. Right: the cylinder $S^1_\beta\times\Sigma$. The rescaling $\eu^{-2\ell}$ brings every slice of the shell to the same size, and the shell becomes the cylinder. Its two ends are glued by the dilatation $\rho\to\eu^{\Delta\ell}\rho$ together with the $R$-rotation by $g\beta\Phi_*$. The rescaling costs the $\mathsf a$-anomaly, and the $R$-rotation the mixed anomaly (\cref{sec:anomalies}).}
\label{fig:cone}
\end{figure}

The trace part of $\mathcal A$ has a geometric meaning. Rescale the Euclidean cylinder, $t=-\iu\tau$, by a factor that grows along the circle
\begin{align}\label{eq:cone}
  \eu^{2\ell}\qty(c_t^2\,\dd\tau^2+c_\Sigma^2\,\dd s^2_\Sigma)=\dd\rho^2+\upsilon_0^2\rho^2\,\dd s^2_\Sigma\,,\qquad \ell=\upsilon_0\,\frac{c_t}{c_\Sigma}\,\tau\,,\qquad \rho=\frac{c_\Sigma}{\upsilon_0}\,\eu^{\ell}\,.
\end{align}
The result is a cone over $\Sigma$ with opening $\upsilon_0$ (\cref{fig:cone}). In its frame $E^0=\dd\rho$, $E^I=\upsilon_0\rho\,\hat e^I$ the spin connection has radial legs $\omega^{0I}=\upsilon_0\,\hat e^I$, and the legs along $\Sigma$ are those of $\hat\omega$. Its self-dual part, as an $\text{SU}\qty(2)$ connection, is therefore
\begin{align}\label{eq:SDcone}
  \omega^{+}_{\text{cone}}=\hat\omega+\upsilon_0\,\hat e=\mathcal A
\end{align}
for one orientation of the cone. The Donaldson--Witten twist sets the $\text{SU}\qty(2)_R$ background equal to the self-dual spin connection. So $\mathcal A$ is the undeformed Donaldson--Witten twist on the cone, and the cylinder is its Weyl image, $g_{\text{cyl}}=\eu^{-2\ell}g_{\text{cone}}$.
The other two conditions of \eqref{eq:bdysusy} follow. Under $g\to\eu^{2\lambda}g$, \eqref{eq:KZ} is covariant with $\varepsilon\to\eu^{\lambda/2}\varepsilon$, $\eta\to\eu^{-\lambda/2}\qty(\eta+\frac12\gamma^m\partial_m\lambda\,\varepsilon)$, $\mathcal X\to\eu^{-2\lambda}\mathcal X$, and $\mathcal A$, $\mathcal B$ unchanged \cite{Klare:2013dka}. On the cone the twist has $\eta=0$ and $\mathcal X=-R_{\text{cone}}/6$. Mapped to the cylinder, $\lambda=-\ell$
\begin{align}\label{eq:weylimage}
  \mathcal X=-\eu^{2\ell}\,\frac{R_{\text{cone}}}6=\frac{\upsilon_0^2-\kappa}{c_\Sigma^2}\,,\qquad \eta=-\frac12\,\gamma^m\partial_m\ell\;\varepsilon\,,\qquad \varepsilon\propto\eu^{-\ell/2}\,,
\end{align}
with $R_{\text{cone}}=6\qty(\kappa-\upsilon_0^2)/\qty(\upsilon_0^2\rho^2)$. These are \eqref{eq:bdysusy} at $\Phi=0$: the scalar source is the curvature of the cone, $\eta$ is generated by the rescaling, and $\eu^{-\ell/2}=\eu^{-\iu\nu t}$ with $\nu=\frac{\upsilon_0}2\frac{c_t}{c_\Sigma}$. The cone is flat only at $\upsilon_0^2=\kappa$, that is on $S^3$, where it is $\mathbb R^4$ and the cylinder is its radial quantization.

At $\Phi\neq0$ the $\text{U}\qty(1)_r$ rotation adds to the frequency, and \eqref{eq:bdysusy} reads
\begin{align}\label{eq:omegasplit}
  \pm\nu=\underbrace{\frac{\upsilon_0}2\,\frac{c_t}{c_\Sigma}}_{\text{dilatation}}+\underbrace{\mathcal B_t}_{R\text{-rotation}}\,.
\end{align}
Around $S^1_\beta$ the $R$ holonomy splits accordingly, $g\beta\Phi=g\varphi+g\beta\Phi_*$. The part $g\varphi=\pm2\pi\iu$ does not depend on $\beta$ and makes the spinor antiperiodic. The part $g\beta\Phi_*=-\upsilon_0\beta c_t/c_\Sigma$ is the $R$-rotation that compensates the dilatation $\Delta\ell=\upsilon_0\beta c_t/c_\Sigma$ of one period. The cylinder is a shell of the cone whose two ends are glued by the dilatation and this $R$-rotation (\cref{fig:cone}).

The field theory explains why $\upsilon_0$ does not enter. The Donaldson--Witten twisted theory on the cone is topological, its partition function independent of the cone's metric \cite{BenettiGenolini:2017zmu}. The cylinder is a Weyl rescaling of the cone, so the two partition functions differ by a local functional of $\ell$, the Wess--Zumino action of the Weyl anomaly. For $\ell$ linear in $\tau$ it is $\beta$ times an energy (\cref{sec:anomalies}). So $\upsilon_0$ can enter only the part linear in $\beta$, and the $\beta$-independent part, the index, does not depend on it, as \eqref{eq:IPflat} found. Conversely, requiring $\mathcal I_{\text P}$ not to depend on $\upsilon_0$ fixes the $\upsilon_0$-dependent part of any finite boundary term $g\beta\Phi\,p\qty(\upsilon_0)$, with $p$ a polynomial of degree at most four, to that of \eqref{eq:CS2forms}.

\FloatBarrier
\subsection{\texorpdfstring{$\mathcal E_{\text P}$}{EP} as two anomalies}\label{sec:anomalies}
Each of the two moves of \cref{fig:cone} costs an anomaly, and $\mathcal E_{\text P}$ splits accordingly
\begin{align}\label{eq:EP}
  \mathcal E_{\text P}=\mathcal E_{\text M}+\mathcal E_{\text{mix}}\,,\qquad \mathcal E_{\text{mix}}=-\Phi_*\qty(Q_{\text P}-Q_{\text M})=\frac{\mathsf a}{\pi}\,\frac{g\Phi_*}{2\pi\iu}\,\mathcal C\qty[\mathcal A_\partial]\,.
\end{align}

The rescaling gives $\mathcal E_{\text M}$. On the locus the part of the trace anomaly built from the sources is proportional to $c_\Sigma^4\mathcal X^2-\qty(\upsilon_0^2-\kappa)^2$ and vanishes by \eqref{eq:bdysusy}. The cylinder and the cone are conformally flat, so the Weyl tensor vanishes, and in the scheme without a finite $R^2$ counterterm what is left is
\begin{align}\label{eq:trace}
  \expval{T^m{}_m}=-\frac{\mathsf a}{16\pi^2}\,E_4\,,\qquad E_4=R_{mnpq}R^{mnpq}-4R_{mn}R^{mn}+R^2\,.
\end{align}
On a conformally flat metric this fixes the stress tensor up to a part that transforms covariantly. The tensor
\begin{align}\label{eq:H3}
  {}^{(3)}H_{mn}=R_m{}^pR_{pn}-\frac23\,R\,R_{mn}-\frac12\,R_{pq}R^{pq}g_{mn}+\frac14\,R^2g_{mn}
\end{align}
is conserved when the Weyl tensor vanishes \cite{Herzog:2013ed}, and then ${}^{(3)}H^m{}_m=\frac12E_4$. So
\begin{align}\label{eq:Tsplit}
  \expval{T^m{}_n}=-\frac{\mathsf a}{8\pi^2}\,{}^{(3)}H^m{}_n+\mathcal T^m{}_n\,,
\end{align}
with $\mathcal T$ traceless, conserved, and of Weyl weight $-4$, $\mathcal T^m{}_n\to\eu^{-4\sigma}\mathcal T^m{}_n$ under $g\to\eu^{2\sigma}g$. On the cone the twisted theory is topological, and $\expval{T^m{}_n}=0$ \cite{BenettiGenolini:2017zmu}. This fixes $\mathcal T$ on the cone, and carried to the cylinder, $g_{\text{cyl}}=\eu^{-2\ell}g_{\text{cone}}$, it gives
\begin{align}\label{eq:Tcyl}
  -\expval{T^\tau{}_\tau}_{\text{cyl}}=\frac{\mathsf a}{8\pi^2}\qty({}^{(3)}H^\tau{}_\tau\qty[g_{\text{cyl}}]-\eu^{4\ell}\,{}^{(3)}H^\tau{}_\tau\qty[g_{\text{cone}}])=\frac{\mathsf a}{8\pi^2}\qty(\frac{3\kappa^2}{c_\Sigma^4}-\frac{3\qty(\upsilon_0^2-\kappa)^2}{c_\Sigma^4})\,.
\end{align}
The first term is the vacuum energy density of the cylinder itself. The second removes what the cone already has, and depends on $\upsilon_0$ through the cone's opening. Both are constant on the cylinder. The energy $E=c_tc_\Sigma^3\mathrm{Vol}_\Sigma\qty(-\expval{T^t{}_t})$ is
\begin{align}\label{eq:EM}
  \mathcal E_{\text M}=-\frac{3\mathsf a\,c_t}{8\pi^2c_\Sigma}\,\upsilon_0^2\qty(\upsilon_0^2-2\kappa)\mathrm{Vol}_\Sigma\,,
\end{align}
in agreement with the holographic \eqref{eq:casimirenergy}, for every $\kappa$. At $\kappa=\upsilon_0^2=1$ the cone is $\mathbb R^4$, its ${}^{(3)}H$ vanishes, and $\mathcal E_{\text M}=\frac34\mathsf a$ is the Casimir energy of radial quantization on $S^3$. At the pure twist the two terms cancel, and $\mathcal E_{\text M}=0$.

The energy is not found by integrating the trace anomaly along the path of metrics from the cone to the cylinder. Every metric on that path, $\eu^{2\qty(1-s)\ell}\qty(\dd\ell^2+\upsilon_0^2\,\dd s^2_\Sigma)$ with $0\leq s\leq1$, is itself a cone, of opening $\qty(1-s)\upsilon_0$, and $E_4$ vanishes on all of them. Except at $s=1$ these metrics are not periodic in $\tau$, so they are not metrics on $S^1_\beta\times\Sigma$, and the variation of $\log Z$ under a Weyl rescaling by a function on $S^1_\beta\times\Sigma$ does not apply along the path. The energy comes from the Weyl factor not being a function on $S^1_\beta\times\Sigma$: $\ell$ grows by $\Delta\ell=\upsilon_0\beta c_t/c_\Sigma$ around the circle. The Wess--Zumino action of Komargodski and Schwimmer \cite{Komargodski:2011vj} shows this directly
\begin{align}\label{eq:KS}
  \Gamma_{\text{WZ}}=-\frac{\mathsf a}{16\pi^2}\int\dd^4x\,\sqrt{g}\,\qty[4G^{mn}\partial_m\ell\,\partial_n\ell-4\qty(\partial\ell)^2\Box\ell+2\qty(\partial\ell)^4]\,,
\end{align}
with $g$ the cone's metric. On the cone $\ell=\log\qty(\upsilon_0\rho/c_\Sigma)$ and
\begin{align}
  G^{\rho\rho}=\frac{3\qty(\upsilon_0^2-\kappa)}{\upsilon_0^2\rho^2}\,,\qquad \qty(\partial\ell)^2=\frac1{\rho^2}\,,\qquad \Box\ell=\frac2{\rho^2}\,,\qquad \sqrt g=\upsilon_0^3\rho^3\sqrt{g_\Sigma}\,,
\end{align}
so the integrand is $6\upsilon_0\qty(\upsilon_0^2-2\kappa)\,\dd\ell\,\sqrt{g_\Sigma}\,\dd^3x$, a total derivative. Over one period it gives $\Gamma_{\text{WZ}}=\beta\,\mathcal E_{\text M}$.

The $R$-rotation gives $\mathcal E_{\text{mix}}=-\Phi_*\,\Delta Q$, \eqref{eq:EP}, with $\Delta Q\equiv Q_{\text P}-Q_{\text M}$. The mixed 't~Hooft anomaly $\mathsf k=\mathrm{Tr}\,R\,T^aT^b$ keeps the generating functional from being invariant under both background gauge symmetries at once, and the two choices of \cref{sec:choiceofaction} differ by a local counterterm, the boundary term of \eqref{eq:CS2forms}. Its variation with respect to $B_t$ is a charge density, the Chern--Simons density of the background, and by \eqref{eq:QPQM}
\begin{align}\label{eq:DeltaQ}
  \Delta Q=\frac1{32\pi G_5}\int_\Sigma\mathrm{CS}_3\qty(A_\partial)=\frac{\iu\,\mathsf a\,g}{2\pi^2}\,\mathcal C\qty[\mathcal A_\partial]\,.
\end{align}
This is the $\text{U}\qty(1)_r$ charge that the anomaly assigns to the $\text{SU}\qty(2)_R$ background: $Q_{\text M}$ is the charge of the $\text{SU}\qty(2)_R$-covariant current, $Q_{\text P}$ that of the conserved one. In general $\mathsf k=\pm\qty(4\mathsf a-2\mathsf c)$ \cite[eq.~(2.12)]{Shapere:2008zf}, with the trace over Weyl fermions, $R$ in units of $g/2$ and $T^a=\sigma^a/2$. In the bulk $\mathsf k$ sets the coefficient of $B\wedge F^I\wedge F^I$, and $\mathsf k=\pm2\mathsf a$ at $\mathsf a=\mathsf c$, its sign that of the preserved supercharge's $R$-charge.
On $S^1_\beta\times\Sigma$ the backgrounds are static, and the counterterm is the $R$ holonomy around the circle times this charge, \eqref{eq:actionshift}. Split the holonomy as in \eqref{eq:omegasplit}, $\beta\Phi=\varphi+\beta\Phi_*$
\begin{align}\label{eq:mixsplit}
  I_{\text P}-I_{\text M}=-\beta\Phi\,\Delta Q=\underbrace{-\varphi\,\Delta Q}_{\mathcal I_{\text P}-\mathcal I_{\text M}}+\beta\,\underbrace{\qty(-\Phi_*\,\Delta Q)}_{\mathcal E_{\text{mix}}}\,.
\end{align}
The $\beta$-independent part, at $g\varphi=\pm2\pi\iu$, turns $\mathcal I_{\text M}$ into $\mathcal I_{\text P}$, \eqref{eq:IMCS}. The $\beta$-linear part is the $R$-rotation that glues the two ends of the shell: it weighs the anomaly-induced charge by its angle, as the dilatation costs the $\mathsf a$-anomaly through \eqref{eq:KS}.

In the field theory the counterterm comes from the Kaluza--Klein tower on $S^1_\beta$. A Weyl fermion of $\text{U}\qty(1)_r$ charge $q$ in the $\text{SU}\qty(2)_R$ doublet, antiperiodic around $S^1_\beta$ and in the $R$ holonomy $\vartheta=\mp\oint\mathcal B=\pm\frac\iu2\,g\beta\Phi$, gives 3d fermions of masses proportional to $n+\alpha$, $n\in\mathbb Z$, with $\alpha=\frac12+\frac{q\vartheta}{2\pi}$. By the parity anomaly each shifts the $\text{SU}\qty(2)_R$ Chern--Simons level on $\Sigma$ by $\frac12\,\mathrm{sign}\qty(n+\alpha)$, and for $0<\alpha<1$ the $\zeta$-regularized sum is
\begin{align}\label{eq:KKlevel}
  \sum_{n\in\mathbb Z}\frac12\,\mathrm{sign}\qty(n+\alpha)=\frac12-\alpha=-\frac{q\,\vartheta}{2\pi}\,.
\end{align}
Summed over the doublets, $\sum q=2\mathsf k$, the induced level and its action are, with $\mathsf k=\pm2\mathsf a$,
\begin{align}\label{eq:inducedCS}
  k_{\text{3d}}=-\frac{\mathsf k\,\vartheta}\pi\,,\qquad \frac{k_{\text{3d}}}{2\pi}\,\mathcal C\qty[\mathcal A_\partial]=-\beta\Phi\,\Delta Q\,:
\end{align}
the counterterm, linear in the holonomy with the slope set by the mixed anomaly. The saddles sit at the edge of the window, $\alpha=0$ for $q=1$, where a Kaluza--Klein mode is massless and the linear continuation in $\vartheta$ is a choice of branch.

At two derivatives both coefficients are multiples of $\mathsf a$, which hides that they belong to different anomalies: $\mathcal E_{\text M}$ to the $\mathsf a$-anomaly and the rescaling, $\mathcal E_{\text{mix}}$ to $\mathrm{Tr}\,R\,T^aT^b$ and the $R$-rotation.

\subsection{The term linear in \texorpdfstring{$\beta$}{beta}}\label{sec:Escheme}
The comparisons of this section concern $\mathcal I_{\text P}$, and they do not depend on the renormalization scheme. With static sources on $S^1_\beta\times\Sigma$, a finite local counterterm invariant under diffeomorphisms and both gauge symmetries is $\beta$ times an integral over $\Sigma$. By \eqref{eq:finiteaction} it shifts the energy and leaves $\mathcal I_{\text P}$ alone. By \eqref{eq:thermalweyl} the same holds for a change of the conformal representative of the boundary metric. The one boundary term that is not gauge invariant, $\frac12B\wedge\mathrm{CS}_3\qty(A)$, does change $\mathcal I_{\text P}$, \eqref{eq:mixsplit}, but it is fixed by the quantization of the $\text{U}\qty(1)_r$ charge (\cref{sec:choiceofaction}). The remaining dependence on the scheme sits entirely in $\mathcal E_{\text P}$. Here we explain why we stop at the anomalies of \cref{sec:anomalies}, rather than trying to remove $\mathcal E_{\text P}$ or to turn it into a supersymmetric Casimir energy.

A term of this kind is familiar from other black holes. For the supersymmetric rotating black holes of minimal gauged supergravity \cite{Chong:2005hr}, holographic renormalization without finite counterterms gives an on-shell action that exceeds the one found by background subtraction by $\beta E_0$, the action of empty $\text{AdS}_5$ with the same $\beta$ \cite{Cassani:2019mms,Hong:2026xmu}. Here $E_0$ is the energy of global $\text{AdS}_5$, which is $\frac34\mathsf a$ on a unit $S^3$. A finite counterterm proportional to $\sqrt{h}\,R^2$ shifts $E_0$ at will, and one choice of its coefficient removes it \cite{Cassani:2019mms,Hong:2026xmu}. For the $\text{AdS}_7$ black holes of \cite{Bobev:2023bxl} the same role is played by $\beta$ times the energy of global $\text{AdS}_7$, which a finite counterterm cubic in the curvature removes \cite{Bobev:2025xan}. In both cases the coefficient is tuned on a round sphere, where the candidate counterterms are not independent. In both cases the term removed is $\beta$ times the ordinary Casimir energy of the SCFT on the sphere, which in four dimensions depends on the scheme \cite{Assel:2015nca}. Global $\text{AdS}_5$ with a flat $\text{SU}\qty(2)$ connection is a solution of Romans' theory too, and at $\kappa=\upsilon_0^2=1$ our \eqref{eq:EM} gives the same $\frac34\mathsf a$.

Supersymmetry does not allow this tuning. The counterterm $\sqrt h\,R^2$ is not a superconformal invariant \cite{Papadimitriou:2017kzw}, and on our sources the finite invariants of $\mathcal N=2$ conformal supergravity leave $\mathcal E_{\text M}$ and $\mathcal E_{\text P}$ unchanged for every $\upsilon_0$ (\cref{app:susycounterterms}). Removing $\mathcal E_{\text P}$ would therefore break supersymmetry or gauge invariance. Reaching instead the supersymmetric Casimir energy of \cite{Assel:2014paa,Assel:2015nca}, which on $S^3$ differs from $\frac34\mathsf a$, requires boundary terms that are not both diffeomorphism and gauge invariant \cite{BenettiGenolini:2016qwm,BenettiGenolini:2016tsn}. In the field theory, a partition function holomorphic in the background parameters likewise requires a scheme that breaks diffeomorphism invariance, as shown for flavor parameters in \cite{Closset:2019ucb}. How to interpret the difference between the two schemes is still debated \cite{Papadimitriou:2017kzw,Ntokos:2021duk,Closset:2019ucb}, and we do not try to settle it.

We work in a covariant supersymmetric scheme, as in \cite{Papadimitriou:2017kzw,Ntokos:2021duk}, and borrow from them the structure, not the interpretation. In such a scheme the term linear in $\beta$ is the constant in a BPS relation among the charges, a local functional of the sources, which \cite{Ntokos:2021duk} call the supersymmetric Casimir energy and attribute to an anomaly of supersymmetry. The relation \eqref{eq:casimirrelation} is of this kind: the energy $E$ depends on the state through the responses, while $E-\Phi_*Q_{\text M}$ depends on the sources alone. Beyond its anomalous variations a local functional of the sources can be changed by a choice of scheme \cite{Closset:2012vp,Komargodski:2011vj}. In \cref{sec:anomalies} we wrote $\mathcal E_{\text P}$ as the Wess--Zumino action of the $\mathsf a$-anomaly for the Weyl map from the cone, plus the term of the mixed anomaly that the quantization of the $\text{U}\qty(1)_r$ charge fixes. For this reason we do not call $\mathcal E_{\text P}$ a supersymmetric Casimir energy. At the pure twist $\mathcal E_{\text P}$ vanishes. This is expected, because in the minimal scheme the renormalized action of the holographic twisted theory does not depend on the boundary metric \cite{BenettiGenolini:2017zmu}, and $\beta$ is one of its parameters.

\section{The BPS limit}\label{sec:bps}
In the limit $\beta\to\infty$ the supersymmetric saddles give way to real extremal BPS black holes, those of Nieder and Oz \cite{Nieder:2000kc} deformed by $\upsilon_0$. We start from the supersymmetric saddle at finite $\beta$ of \cref{sec:susy}, given by its two expansions. Near the boundary $g_{tt}$ and $g_\Sigma$ are $\eu^{2gr}$ times a series in $\eu^{-2gr}$ and $gr$, and $X$, $\upsilon$ and $b$ are such series themselves. We write $f_{\qty(n,k)}$ for the coefficient of $\qty(gr)^k\eu^{-ngr}$ in the series of $f$. The field equations leave four responses, $b_{\qty(2,0)}$, $\upsilon_{\qty(2,0)}$, $X_{\qty(2,0)}$ and $g_{\Sigma\qty(4,0)}$, and the expansion starts as
\begin{align}\label{eq:UVbeta}
\begin{aligned}
g_{tt}&=c_t^2\,\eu^{2gr}\qty(1+\frac{\kappa}{2g^2c_\Sigma^2}\,\eu^{-2gr}+\dots)\,,\\
g_\Sigma&=c_\Sigma^2\,\eu^{2gr}-\frac{\kappa}{2g^2}+\qty(g_{\Sigma\qty(4,0)}+\dots)\eu^{-2gr}+\dots\,,\\
X&=1+\qty(X_{\qty(2,0)}-X_0\,gr)\eu^{-2gr}+\dots\,,\\
\upsilon&=\upsilon_0+\qty(\upsilon_{\qty(2,0)}+\frac{\upsilon_0\qty(\kappa-\upsilon_0^2)}{g\,c_\Sigma^2}\,r)\eu^{-2gr}+\dots\,,\\
b&=\Phi+b_{\qty(2,0)}\,\eu^{-2gr}+\dots\,,
\end{aligned}
\end{align}
where the dots next to $g_{\Sigma\qty(4,0)}$ are its powers of $gr$, fixed by the field equations. Supersymmetry fixes the source of $X$ and two of the responses
\begin{align}\label{eq:UVsusy}
\begin{aligned}
X_0&=\frac{\upsilon_0^2-\kappa}{2g^2c_\Sigma^2}\,,\qquad b_{\qty(2,0)}=\frac{3c_t}{2g\,c_\Sigma}\qty(2\upsilon_0X_{\qty(2,0)}-\upsilon_{\qty(2,0)})\,,\\
g_{\Sigma\qty(4,0)}&=\frac{\kappa^2+6\kappa\upsilon_0^2-3\upsilon_0^4+8g^2c_\Sigma^2\qty(\kappa+3\upsilon_0^2)X_{\qty(2,0)}-32g^4c_\Sigma^4X_{\qty(2,0)}^2-16g^2c_\Sigma^2\upsilon_0\upsilon_{\qty(2,0)}}{64g^4c_\Sigma^2}\,,
\end{aligned}
\end{align}
and gives the frequency of the Killing spinor $\varepsilon\propto\eu^{-\iu\nu t}$, $\nu=\pm\qty(\frac g2\Phi+\frac{\upsilon_0c_t}{2c_\Sigma})$, as in \eqref{eq:bdysusy}. Near the horizon, with $r$ the proper distance from it, the fields are Taylor series in $r$
\begin{align}\label{eq:IRbeta}
\begin{aligned}
g_{tt}&=\qty(\frac{2\pi}\beta)^2r^2+\dots\,,\qquad g_\Sigma=L_h^2+g_{\Sigma\qty(2)}r^2+\dots\,,\\
X&=X_h+X_{\qty(2)}r^2+\dots\,,\qquad \upsilon=\upsilon_h+\upsilon_{\qty(2)}r^2+\dots\,,\qquad b=b_{\qty(2)}r^2+\dots\,,
\end{aligned}
\end{align}
with the data of \eqref{eq:BCIR} and $b_{\qty(2)}$. Supersymmetry at the horizon fixes $\nu=\iu\pi/\beta$ and two of the data\footnote{The Killing spinor equations at the horizon also allow $\upsilon_h=\pm\iu\qty(2gL_hX_h+\sqrt{-\kappa})$. On that branch the Page charge, $q_{\text P}-h_0=\pm\iu\qty(2gL_h^3-\kappa\sqrt{-\kappa}/g^2)$, does not vanish at any positive radius, so it has no BPS limit (\cref{sec:bpsflows}).}
\begin{align}\label{eq:IRsusy}
\upsilon_h=\pm\iu\qty(2gL_hX_h-\sqrt{-\kappa})\,,\qquad \beta\,b_{\qty(2)}=\pm\frac{2\pi\iu}{L_hX_h^4}\qty(gL_h\qty(1+2X_h^3)-3X_h^2\sqrt{-\kappa})\,,
\end{align}
and the two frequencies together give $\varphi=\pm2\pi\iu/g$, \eqref{eq:varphi}. The field equations then fix the next coefficients
\begin{align}\label{eq:IRsusy2}
\begin{aligned}
g_{\Sigma\qty(2)}&=\frac{gL_h}{3X_h^4}\qty(gL_h\qty(1+8X_h^3)-6X_h^2\sqrt{-\kappa})\,,\\
X_{\qty(2)}&=\frac{g^2}3\qty(5+\frac1{X_h^3})-\frac{2g\qty(1+X_h^3)\sqrt{-\kappa}}{L_hX_h}-\frac{2\kappa X_h}{L_h^2}\,,\\
\upsilon_{\qty(2)}&=\pm\frac{2\iu g}{L_hX_h}\qty(g^2L_h^2X_h-gL_h\qty(1+2X_h^3)\sqrt{-\kappa}-2\kappa X_h^2)\,.
\end{aligned}
\end{align}
None of them depends on $\beta$, and up to $r^{10}$ neither does any higher coefficient, except through the overall $\qty(2\pi/\beta)^2$ of $g_{tt}$ and $1/\beta$ of $b$.

The BPS limit is $\beta\to\infty$ at fixed sources. The Killing spinor becomes static, $\nu=\iu\pi/\beta\to0$, and $\Phi\to\Phi_*$. At $\nu=0$ the BPS equations have a real section, on which every boson is real (\cref{sec:susy}). The two expansions fare differently in the limit. At the boundary $\beta$ enters only through $\Phi$, so \eqref{eq:UVbeta} and \eqref{eq:UVsusy} hold at $\beta=\infty$ as they stand. At the horizon $\beta$ only normalizes $t$: at fixed $L_h$ and $X_h$, $\beta\to\infty$ merely rescales $t$. The BPS black hole is reached instead by moving the horizon data to those of Nieder and Oz, and there the horizon recedes to infinite proper distance, out of reach of any Taylor series in $r$. We therefore derive the expansion at the extremal horizon anew (\cref{sec:bpsIR}), fix the boundary data at $\beta=\infty$ and shoot the flows between the two (\cref{sec:bpsflows}), and discuss the pure twist (\cref{sec:bpsNO}) and large deformations (\cref{sec:bpsLif}).

\subsection{The extremal horizon}\label{sec:bpsIR}
At the extremal horizon $g_{tt}$ has a double zero, at $r\to-\infty$ in the gauge $N=1$. The ingoing coordinates
\begin{align}
v=t+\int\frac{\dd r}{\sqrt{g_{tt}}}\,,\qquad R=\int\sqrt{g_{tt}}\,\dd r
\end{align}
bring it to $R=0$, where the metric
\begin{align}\label{eq:ingoing}
\dd s^2=-g_{tt}\,\dd v^2+2\,\dd v\,\dd R+g_\Sigma\,\dd s^2_\Sigma
\end{align}
is regular. At $\nu=0$ the BPS equations have one fixed point at finite $g_\Sigma$ with real fields, for every $g$ and $\kappa<0$. It is the $\text{AdS}_2\times\mathbb H^3$ of Nieder and Oz \cite{Nieder:2000kc}
\begin{align}\label{eq:NO}
X=X_*\equiv2^{-2/3}\,,\qquad g_\Sigma=-\frac{\kappa X_*}{g^2}\,,\qquad \upsilon=0\,,\qquad g_{tt}=\frac{R^2}{\ell_2^2}\,,\qquad \ell_2=\frac{2^{-4/3}}g\,,
\end{align}
whose radius, for $\kappa=-1$, is the $g^3L_h^3=\frac12$ of \cref{sec:holo}. Near it a mode $\eu^{\lambda r}$ of the linearized flow is a power $R^{\lambda\ell_2}$, since $R\propto\eu^{r/\ell_2}$. The exponents are $\lambda\ell_2=\pm1$, each twice, with no Jordan block. The two regular modes are both linear in $R$, and no higher power is resonant with them, so to every order the fields are power series in $R$ without logarithms\footnote{Around the extremal horizon of the black string of \cite{Bobev:2026jqd} the powers are instead rational \cite[Sec.~2.2]{Bernamonti:2007bu}, because there a breathing mode of $\Sigma_{\mathfrak g}$ grows at a rate that is not an integer multiple of the $\text{AdS}_3$ one. Here both modes grow at the rate of $\text{AdS}_2$ itself.}
\begin{align}\label{eq:IRT0}
\begin{aligned}
X&=X_*+a_XR+\qty(\frac{5\,a_\upsilon^2}{6\cdot2^{2/3}\kappa}-3\cdot2^{-1/3}a_X^2)R^2+\dots\,, \\
\upsilon&=a_\upsilon R-2^{5/3}a_Xa_\upsilon R^2+\dots\,,\\
g_\Sigma&=-\frac{\kappa}{g^2}\qty(X_*+4a_XR+\qty(6\cdot2^{-1/3}a_X^2+\frac{a_\upsilon^2}{2^{2/3}\kappa})R^2+\dots)\,,\\
g_{tt}&=\frac{R^2}{\ell_2^2}\qty(1-3\cdot2^{2/3}a_XR+\dots)\,.
\end{aligned}
\end{align}
The amplitude $a_X$ is the mode of Nieder and Oz, along $\delta g_\Sigma/g_\Sigma=4\,\delta X/X$, and $a_\upsilon$ switches on the $\text{SU}\qty(2)$ hair. Every higher coefficient is fixed by the two, and with real amplitudes every boson is real. The rescaling $R\to\lambda R$, $v\to v/\lambda$ rescales both amplitudes alike, so the flows are labeled by $a_\upsilon/a_X$. In the gauge of the Killing spinor $b$ vanishes as $R^2$, so there is no electric field on the horizon.

\subsection{The BPS flows}\label{sec:bpsflows}
\begin{figure}[!t]
\centering
\begin{tikzpicture}
\node[anchor=south west,inner sep=0] (im) at (0,0) {\includegraphics[width=\textwidth]{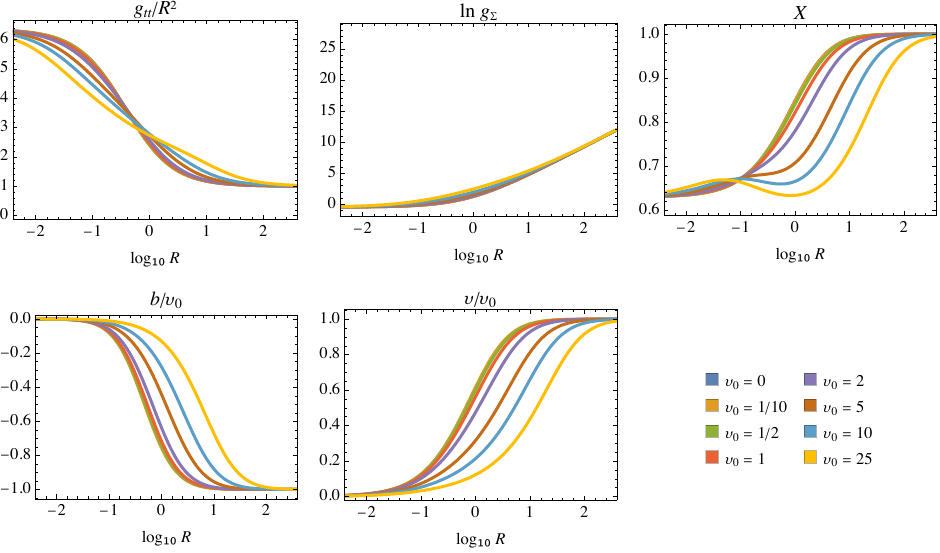}};
\begin{scope}[x={(im.south east)},y={(im.north west)}]
\fill[white] (0.73,0.10) rectangle (1.0,0.40);
\end{scope}
\end{tikzpicture}
\caption{The BPS flows at eight values of $\upsilon_0$ ($g=1$, $\kappa=-1$), against the ingoing coordinate $R$ on a logarithmic axis, with $c_t=c_\Sigma$. $g_{tt}/R^2$ runs from $1/\ell_2^2=2^{8/3}$ at the horizon to $1$ at the boundary, $\ln g_\Sigma$ from $\ln X_*$ to $2\ln R$, and $X$ from $X_*$ to $1$, at large $\upsilon_0$ turning back toward the Lifshitz value $\qty(1+\sqrt7)/6$ of \cref{sec:bpsLif}. $b$, in the gauge of the Killing spinor, and $\upsilon$ run from $0$ to $\Phi_*=-\upsilon_0/g$ and to $\upsilon_0$, and are shown divided by $\upsilon_0$; at the pure twist both vanish. The colors label the flows as in \cref{tab:bps}.}
\label{fig:bpsfields}
\end{figure}
At fixed sources $\beta\to\infty$ moves only the potential, $\Phi=\Phi_*+\varphi/\beta\to\Phi_*$, by \eqref{eq:varphi}. The conditions \eqref{eq:UVsusy} do not involve $\beta$, and solving the BPS equations at $\nu=0$ on the real section anew, order by order in \eqref{eq:UVbeta}, gives them again, with $\Phi=\Phi_*$. Two responses are left, $\upsilon_{\qty(2,0)}$ and $X_{\qty(2,0)}$, and the Page charge fixes the first.
The Page charge is conserved, so it can be read at the horizon. At finite $\beta$, by \eqref{eq:IRsusy}, it depends on the horizon radius alone
\begin{align}\label{eq:qPbeta}
q_{\text P}-h_0=\pm\iu\qty(2gL_h^3+\frac{\kappa\sqrt{-\kappa}}{g^2})\,,
\end{align}
which is the $Q_{\text P}$ of \eqref{eq:horizonPage}, and it vanishes at the radius of Nieder and Oz. At the extremal horizon we see this directly. There $\upsilon=0$, so $h=0$, and the electric flux $q_{\text M}=\eu^{3c}X^4\partial_Rb$ vanishes with $\partial_Rb$. So on every BPS flow
\begin{align}\label{eq:QPT0}
q_{\text P}=h_0\,,\qquad Q_{\text P}=\frac{\iu\,\mathsf a\,g}{2\pi^2}\,\mathcal C\qty[\hat\omega]\,,
\end{align}
the Chern--Simons functional of the twist, for every $\upsilon_0$. At the boundary $q_{\text P}-h_0=h\qty(\upsilon_0)-3c_\Sigma^2\qty(2\upsilon_0X_{\qty(2,0)}-\upsilon_{\qty(2,0)})$, so
\begin{align}\label{eq:u20T0}
\upsilon_{\qty(2,0)}=\frac{\upsilon_0}{6g^2c_\Sigma^2}\qty(3\kappa-\upsilon_0^2+12g^2c_\Sigma^2X_{\qty(2,0)})\,.
\end{align}
The response of the scalar, $X_{\qty(2,0)}$, is the one datum that the boundary leaves free: the whole flow decides it, and we find it by shooting.

We shoot the flows at $g=1$ and $\kappa=-1$. Each starts at $R=10^{-3}$ from \eqref{eq:IRT0}, continued to $R^6$, with $a_X=1$, so that $a_\upsilon$ labels the flows. The BPS equations carry it out to the boundary. Matching there the expansion \eqref{eq:UVbeta}, with \eqref{eq:UVsusy}, $\Phi=\Phi_*$ and \eqref{eq:u20T0}, gives $c_t$, $c_\Sigma$, $\upsilon_0$ and $X_{\qty(2,0)}$, and a root search in $a_\upsilon$ hits a given $\upsilon_0$. A flow reaches $\text{AdS}_5$ for $0\leq a_\upsilon<a_\upsilon^*=4.4786680045$, and $\upsilon_0$ grows without bound as $a_\upsilon\to a_\upsilon^*$. The matched expansion reproduces the flow on either side of the matching point to $10^{-12}$. This includes $b$, which is not fitted and carries $\Phi_*$ and $b_{\qty(2,0)}$, while moving any one of the conditions by one percent spoils the match by orders of magnitude. As an independent check, the second-order field equations of \cref{sec:radial}, integrated from the BPS data at the start, follow the flows to $4\cdot10^{-12}$.

In the ingoing coordinates the flow is five functions of $R$, $g_{tt}$, $g_\Sigma$, $X$, $b$ and $\upsilon$, and the Maxwell flux follows from $\upsilon$, $q_{\text M}=-h\qty(\upsilon)$ by \eqref{eq:QPT0}. For the BPS black holes no period fixes the scale of $t$, and we fix it by $c_t=c_\Sigma$. Then $g_{tt}/R^2$ and $g_\Sigma/R^2$ both tend to $g^2$ at the boundary, while at the horizon $g_{tt}/R^2=1/\ell_2^2$ by \eqref{eq:NO}. \Cref{fig:bpsfields} shows the five functions for eight flows. The hair delays the approach to $\text{AdS}_5$, and at large $\upsilon_0$ the scalar turns back toward smaller $X$ on the way.

\Cref{tab:bps} lists the eight flows of \cref{fig:bpsfields}, each row in the color of its curves, with the hair at the horizon and the response of the scalar.
\begin{table}[!htbp]
\centering
\renewcommand{\arraystretch}{1.2}
\begin{tabular}{c|lll}
\hline
& $\upsilon_0$ & $a_\upsilon$ & $X_{\qty(2,0)}$\\
\hline
\swatch{solA} & $0$ & $0$ & $-0.134475470$\\
\swatch{solB} & $0.1$ & $0.3166246191$ & $-0.131088441$\\
\swatch{solC} & $0.5$ & $1.4901368914$ & $-0.0441882702$\\
\swatch{solD} & $1$ & $2.5628458163$ & $\phantom{-}0.284388328$\\
\swatch{solE} & $2$ & $3.6058512184$ & $\phantom{-}2.11429876$\\
\swatch{solF} & $5$ & $4.2727701789$ & $\phantom{-}22.2926124$\\
\swatch{solG} & $10$ & $4.4176269490$ & $\phantom{-}121.203194$\\
\swatch{solH} & $25$ & $4.4669049783$ & $\phantom{-}1037.29645$\\
\hline
\end{tabular}
\caption{The BPS flows of \cref{fig:bpsfields} at $g=c_\Sigma=1$, $\kappa=-1$, each row in the color of its curves: the hair at the horizon and the response of the scalar at the boundary. The first row is the pure twist, \eqref{eq:X20NO}.}
\label{tab:bps}
\end{table}

Every flow is real and smooth, and its horizon is the $\text{AdS}_2\times\mathbb H^3$ of \eqref{eq:NO}. The entropy is therefore the same for every $\upsilon_0$, $\mathcal S=\mathsf a\qty(-\kappa)^{3/2}\mathrm{Vol}_\Sigma/\pi$, which for $\kappa=-1$ is $\mathcal S_{\text{BPS}}$ of \cref{sec:holo}. Each flow preserves two of the sixteen real supercharges, the Killing spinor and its symplectic-Majorana partner, and the attractor four. On the real section the BPS equations at $\nu=0$ are the same for both signs of $\Gamma_{45}$, so we expect the two supercharges to be the limits of those of the two complex conjugate saddles.

\FloatBarrier
\subsection{The pure twist}\label{sec:bpsNO}
At $a_\upsilon=0$ the flow stays on the plane $\upsilon=0$, where the BPS equations reduce to the two-dimensional flow of Nieder and Oz \cite{Nieder:2000kc}. In the variables $G=-g^2g_\Sigma/\kappa$ and $gr$, in which $g$ and $\kappa$ drop out, this flow has a second integral
\begin{align}\label{eq:NOint}
C=G\qty(\frac1X-X^2)-\frac34\log G+\frac32\log X\,,
\end{align}
the relation (58) of \cite{Nieder:2000kc}, which Nieder and Oz use to fix the constant for which the flow reaches the attractor. At the attractor $C=\frac34-\frac12\log2$, and this level set is the orbit of the flow, given explicitly by
\begin{align}\label{eq:NOorbit}
G=-\frac{3X}{4\qty(1-X^3)}\,W_{-1}\qty(-\frac{2^{8/3}X\qty(1-X^3)}{3\eu})\,,
\end{align}
with $W_{-1}$ the lower branch of Lambert's function. At the attractor the argument of $W_{-1}$ is $-1/\eu$, its branch point, since $X\qty(1-X^3)$ is largest at $X^3=\frac14$, and on the branch $W_{-1}$ the volume $G$ grows without bound as $X\to1$. The rest follows by quadratures. On the orbit $X'$ is elementary in $X$ and $W_{-1}$, so $g_{rr}\dd r^2=\dd X^2/X'^2$ is too, and $g_{tt}$ is one quadrature in $X$. In the coordinate $X$ the metric is therefore explicit up to one quadrature. Expanded at the boundary, the orbit gives the response of the scalar explicitly. At $g=c_\Sigma=1$, $\kappa=-1$
\begin{align}\label{eq:X20NO}
X_{\qty(2,0)}=-\frac14+\frac{\log2}6\,,
\end{align}
which the shot at $a_\upsilon=0$ reproduces to $10^{-10}$. Up to sign it is the critical value in (59) of \cite{Nieder:2000kc}. Off the plane $C$ is not conserved, and we know no other integral. The BPS equations are invariant under $\qty(\upsilon,b)\to-\qty(\upsilon,b)$, with the angle of the Killing spinor reversed, so $X_{\qty(2,0)}$ is even in $\upsilon_0$, and the flows of \cref{tab:bps} approach the pure twist as $\upsilon_0^2$.

\subsection{Large deformations}\label{sec:bpsLif}
As $a_\upsilon\to a_\upsilon^*$ the flows reach ever larger $\upsilon_0$ by lingering near another fixed point. Where $g_\Sigma$ is large the curvature of $\Sigma$, $\kappa/g_\Sigma$, drops out of the BPS equations, which then close on $y=\upsilon/\sqrt{g_\Sigma}$, $X$ and the angle of the Killing spinor. At $g=1$ they have, besides $\text{AdS}_5$ at $y=0$, $X=1$, one real fixed point
\begin{align}\label{eq:Lif}
X=\frac{1+\sqrt7}6\,,\qquad y^2=\frac{4\sqrt7-2}9\,,
\end{align}
a supersymmetric Lifshitz solution with flat slices, $g_{tt}\propto\eu^{2z\lambda_\Sigma r}$ and $g_\Sigma\propto\eu^{2\lambda_\Sigma r}$, where
\begin{align}
z=\sqrt7-1\,,\qquad \lambda_\Sigma=2\sqrt{\frac{\sqrt7-2}3}\,.
\end{align}

\begin{figure}[!h]
\centering
\includegraphics[width=0.46\textwidth]{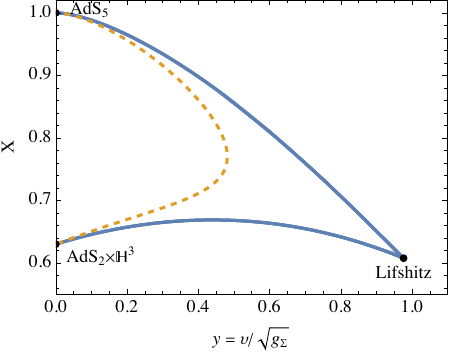}
\caption{The flows near the edge, $\delta=10^{-3},\dots,10^{-7}$ (solid), in the plane of $y=\upsilon/\sqrt{g_\Sigma}$ and $X$, at $g=1$, $\kappa=-1$. They leave the $\text{AdS}_2\times\mathbb H^3$ of Nieder and Oz, pass the Lifshitz point \eqref{eq:Lif}, and end at $\text{AdS}_5$; in this plane they are indistinguishable. The flow at $\upsilon_0=2$ (dashed) turns back well before the point.}
\label{fig:edge}
\end{figure}

Toward the boundary the curvature of $\Sigma$ decays at the rate $2\lambda_\Sigma$, and one mode of the point grows, at the rate $\lambda_+=\frac{\lambda_\Sigma}2\qty(\sqrt{65-8\sqrt7}-3)$. Seen from the horizon out, a flow near the edge leaves $\text{AdS}_2\times\mathbb H^3$, comes to the Lifshitz point along the decaying curvature, and leaves it for $\text{AdS}_5$ along the growing mode. At $a_\upsilon=a_\upsilon^*-\delta$ it stays near the point for a distance $\log\qty(1/\delta)/\lambda_+$, over which $\upsilon=y\sqrt{g_\Sigma}$ grows as $\eu^{\lambda_\Sigma r}$. Hence
\begin{align}\label{eq:edge}
\upsilon_0\propto\delta^{-\lambda_\Sigma/\lambda_+}\,,\qquad \frac{\lambda_\Sigma}{\lambda_+}=\frac2{\sqrt{65-8\sqrt7}-3}\approx0.5524\,.
\end{align}
\Cref{fig:edge} shows the passage. The shots give the exponent to $10^{-5}$ from $\delta=10^{-6}$ and $10^{-7}$, and the closest approach to the point shrinks as $\delta^{2\lambda_\Sigma/\qty(2\lambda_\Sigma+\lambda_+)}$, to one percent.

\FloatBarrier
\section{Discussion}\label{sec:discussion}
We have followed the black holes of Romans' supergravity with a twisted hyperbolic boundary along the whole route: from real thermal solutions, through complex supersymmetric saddles, to real BPS black holes. The localization of the radial action kept the thermodynamics analytic in the boundary and horizon data at every step, although the solutions themselves are numerical. The main result is \eqref{eq:introIP}. The part of the action that does not depend on $\beta$ is minus $\mathsf a/\pi$ times the complex volume of $\Sigma$, for every deformation of the twist at which we construct the saddles.

For class $\mathcal S$ theories the modulus of \eqref{eq:introIP} is known at large $N$ \cite{Bae:2019poj}. The phase has not been derived in field theory: Choi, Gang and Kim turned it into a conjecture on twisted Reidemeister--Ray--Singer torsion and checked it numerically in examples \cite{Choi:2020baw}. Our result predicts the same phase for every holographic 4d $\mathcal N=2$ SCFT, so a computation for a class of theories other than class $\mathcal S$ would test it from a new side.

Supersymmetry holds pointwise on $\Sigma$, so $\upsilon_0$, $\Phi$ and $X_0$ can be functions on $\Sigma$, tied together by \eqref{eq:bdysusy}, and the twist itself needs only a Riemannian metric on $\Sigma$, not the hyperbolic one \cite{BenettiGenolini:2017zmu}. The solutions with such data are no longer of cohomogeneity one, and finding them means solving partial differential equations. Since the index is topological, we expect $\mathcal I_{\text P}$ to remain \eqref{eq:introIP}, with $\mathrm{Vol}_\Sigma$ the hyperbolic volume fixed by the topology. We also expect the extremal horizon to remain the hyperbolic $\Sigma$, as in holographic uniformization for Riemann surfaces \cite{Anderson:2011cz,Bobev:2020jlb}. For constant $\upsilon_0$ the Weyl map to the cone of \cref{sec:weyl} explains why $\mathcal I_{\text P}$ does not depend on it. For $\upsilon_0$ varying over $\Sigma$ the field theory argument is still to be found.

Our action localizes to the horizon and the boundary for a reason that has nothing to do with supersymmetry, the homogeneity of the radial Lagrangian under a rescaling of time (\cref{sec:loc}). Equivariant localization in supergravity reaches a similar result through the fixed loci of a Killing vector \cite{BenettiGenolini:2023kxp,BenettiGenolini:2023ndb,Cassani:2024kjn,Colombo:2025yqy}, and it has been applied to boundaries $S^1\times M_3$ with $M_3$ a squashed sphere or a lens space \cite{Park:2025fon}. For M5-branes on $\Sigma$ it expresses the action of any supersymmetric solution of 4d supergravity through fixed points, with the complex volume of $\Sigma$ as the result \cite{Genolini:2021qbi}. In our solutions the fixed locus of $\partial_\tau$ is the horizon, a copy of $\Sigma$ with no continuous isometries, so it is three-dimensional and carries a non-abelian gauge field. A localization formula for such a locus, with the Chern--Simons invariant entering through the Page charge, should reproduce $\mathcal I_{\text P}$ from the horizon alone.

We have accounted for $\mathcal E_{\text P}$ by anomalies in the minimal scheme, and checked that the finite invariants of $\mathcal N=2$ conformal supergravity do not change it on our backgrounds (\cref{app:susycounterterms}). A complete supersymmetric holographic renormalization of Romans' theory would turn this check into a general statement.

At two derivatives $\mathsf a=\mathsf c$, and both parts of $\mathcal E_{\text P}$ are multiples of $\mathsf a$, while in general the mixed anomaly of a 4d $\mathcal N=2$ SCFT is proportional to $2\mathsf a-\mathsf c$ \cite{Shapere:2008zf}. Four-derivative corrections separate $\mathsf a$ from $\mathsf c$, and they would test the attribution of $\mathcal E_{\text M}$ to the $\mathsf a$-anomaly and of $\mathcal E_{\text{mix}}$ to the mixed anomaly. They would also give the first correction to $\mathcal I_{\text P}$, to be compared with the $1/N$ expansion of the index of class $\mathcal S$ theories, whose modulus is known to all perturbative orders \cite{Bae:2019poj}. These corrections are known in minimal gauged supergravity \cite{Bobev:2021qxx,Cassani:2022lrk,Bobev:2022bjm}, but, to our knowledge, not yet in Romans' theory.

The BPS flows at large $\upsilon_0$ pass close to a supersymmetric Lifshitz fixed point of Romans' theory. We expect it to describe the regime in which the deformation dominates the curvature of $\Sigma$. Its holographic meaning is open.

The agreement with the saddles of \cite{Choi:2020baw} rests on the 6d theory on $S^1\times C_{\mathfrak g}\times\Sigma$. Solutions of 7d gauged supergravity with this boundary, in which M5-branes wrap both $C_{\mathfrak g}$ and $\Sigma$ \cite{Gauntlett:2001jj}, would contain both reductions in one geometry.

At low temperature the approach to the extremal horizon $\text{AdS}_2\times\Sigma$ governs the near-BPS thermodynamics, through the super-Schwarzian modes of $\text{AdS}_2$ \cite{Stanford:2017thb,Iliesiu:2020qvm,Heydeman:2020hhw,Boruch:2022tno}. Since $\Sigma$ has no continuous isometries, no rotational modes arise, and the problem is simpler than for rotating black holes.

\acknowledgments
We would like to thank Junho Hong for useful discussions and for helping coordinate the submissions of the present paper and the one by Soumya Adhikari, Junho Hong, and Suhyun Lee \cite{Adhikari:2026}, to appear on the same day. NB is supported in part by FWO projects G003523N, G094523N, and G0E2723N, as well as by the KU Leuven C1 project C16/25/01. VD is supported by the Bulgarian National Science Fund under contract KP-06-DB/2 of the programme ``Petar Beron and NIE''. This work was supported in part by Anthropic's AI for Science program.

\section*{Use of AI tools}
Many of the computations in this work were carried out by AI agents (Claude Opus 5.5, Anthropic) under the direction of the authors, and driving \texttt{Mathematica} through the package \texttt{SolutionsX} \cite{Dimitrov:2026hqg}, built on \texttt{xAct} \cite{Martin-Garcia:2008ysv} and \texttt{FieldsX} \cite{Frob:2020gdh}. The authors checked the calculations and take responsibility for the correctness of the results. In the process seventeen interconnected \texttt{Mathematica} notebooks were AI generated and human verified. We hope to report soon with an update of the internal version of \texttt{SolutionsX} used throughout, which is still under active development.

\newpage 
\appendix
\section{Signs and conventions}\label{app:conv}

In this appendix we state our conventions, write the supersymmetry variations with every sign that a transcription from the literature leaves undetermined, and fix those signs from the consistency of the theory.

The signature is $\qty(-,+,+,+,+)$, with $\mu,\nu,\dots$ coordinate indices and $a,b,\dots$ frame indices, $\eta_{ab}=\text{diag}\qty(-1,1,1,1,1)$. The orientation is fixed by
\begin{align}
\epsilon_{01234}=+1\,,
\end{align}
in the frame, and $\epsilon_{\mu_1\dots\mu_5}=\sqrt{-g}\,[\mu_1\dots\mu_5]$ in a positively oriented chart. A $p$-form is $\omega=\frac1{p!}\omega_{\mu_1\dots\mu_p}\dd{x^{\mu_1}}\wedge\dots\wedge\dd{x^{\mu_p}}$, and the Hodge dual is
\begin{align}
\qty(\star\omega)_{\nu_1\dots\nu_{5-p}}=\frac1{p!}\,\omega^{\mu_1\dots\mu_p}\epsilon_{\mu_1\dots\mu_p\nu_1\dots\nu_{5-p}}\,,
\end{align}
so that $\star1=\sqrt{-g}\,\dd^5x$, $\star\star=-1$ and $\omega\wedge\star\omega=\frac1{p!}\omega_{\mu_1\dots\mu_p}\omega^{\mu_1\dots\mu_p}\star1$. The curvature is $[\nabla_\mu,\nabla_\nu]v^\rho=R_{\mu\nu}{}^\rho{}_\sigma v^\sigma$, $R_{\mu\nu}=R_{\mu\rho\nu}{}^\rho$, so that $\text{AdS}_5$ of radius $1/g$ has $R_{\mu\nu}=-4g^2g_{\mu\nu}$.
The spacetime gamma matrices obey $\qty{\gamma^a,\gamma^b}=2\eta^{ab}$. We use
\begin{align}
\gamma^0=\iu\sigma_1\otimes\mathbbm 1\,,\quad \gamma^1=\sigma_2\otimes\mathbbm 1\,,\quad \gamma^2=\sigma_3\otimes\sigma_1\,,\quad \gamma^3=\sigma_3\otimes\sigma_2\,,\quad \gamma^4=\sigma_3\otimes\sigma_3\,,
\end{align}
for which $\gamma^{01234}=-\iu$, that is
\begin{align}\label{eq:g5}
\gamma^{abcde}=\iu\,\epsilon^{abcde}\,.
\end{align}
In five dimensions this is a choice: $\gamma^a\to-\gamma^a$ gives the other, inequivalent, representation, with the opposite sign in \eqref{eq:g5}. The spinor covariant derivative is $\nabla_\mu=\partial_\mu+\frac14\omega_{\mu ab}\gamma^{ab}$, and $\bar\psi=\psi^\dagger\iu\gamma^0$.
The R-symmetry acts on the suppressed $\text{USp}\qty(4)$ index through the hermitian $\text{Spin}\qty(5)$ matrices
\begin{align}
\Gamma_I=\sigma_3\otimes\sigma_I\,,\qquad \Gamma_4=\sigma_2\otimes\mathbbm 1\,,\qquad \Gamma_5=\sigma_1\otimes\mathbbm 1\,,\qquad \Gamma_{12345}=+1\,,
\end{align}
with $\Gamma_{\mathfrak a}=\qty(\Gamma_4,\Gamma_5)$. The $\text{U}\qty(1)$ is generated by $\Gamma_{45}=\Gamma_4\Gamma_5$, with $\Gamma_{45}^2=-1$, and the $\text{SU}\qty(2)$ by $T_I=\frac12\Gamma_I\Gamma_{45}$. The sign of $\Gamma_{12345}$ is not free: it gives
\begin{align}
\Gamma_I\Gamma_J=\delta_{IJ}-\epsilon_{IJK}\Gamma_K\Gamma_{45}\,,\qquad [T_I,T_J]=\epsilon_{IJK}T_K\,,
\end{align}
which is what the sign of $g_2$ in $F^I$ requires for the spinor covariant derivative $D_\mu$ of \cref{sec:theory} to have curvature $F^I$. The spinors carry the $\text{USp}\qty(4)$ index and are treated as Dirac spinors; no symplectic-Majorana condition is imposed.

The supersymmetry variations of Romans \cite{Romans:1985ps}, as printed by Nieder and Oz \cite{Nieder:2000kc} and translated into the variables of \cref{sec:theory}, have the form $\delta\psi_\mu=\mathcal D_\mu\varepsilon$, $\delta\chi=\Delta\varepsilon$ with
\begin{align}
\mathcal D_\mu={}&\nabla_\mu+\frac{\sigma_q g_1}2B_\mu\Gamma_{45}+\frac{g_2}2A^I_\mu\Gamma_I\Gamma_{45}-\iu\sigma_\gamma\,\mathcal T\gamma_\mu\Gamma_{45}\nonumber\\
&-\frac{\iu\sigma_\gamma}{12\sqrt2}\qty(\gamma_\mu{}^{\nu\rho}-4\delta_\mu^\nu\gamma^\rho)\qty(X^{-1}F^I_{\nu\rho}\Gamma_I+\sigma_{\mathcal A}X^{-1}\mathcal A^{\mathfrak a}_{\nu\rho}\Gamma_{\mathfrak a}+\frac{\sigma_\Omega}{\sqrt2}X^2G_{\nu\rho})\,,\label{eq:Dsigns}\\
\Delta={}&\frac{\iu\sigma_\gamma\sqrt3}{2X}\gamma^\mu\partial_\mu X-\mathfrak A\,\Gamma_{45}-\frac1{4\sqrt6}\gamma^{\mu\nu}\qty(X^{-1}F^I_{\mu\nu}\Gamma_I+\sigma_{\mathcal A}X^{-1}\mathcal A^{\mathfrak a}_{\mu\nu}\Gamma_{\mathfrak a}-\sqrt2\,\sigma_\Omega X^2G_{\mu\nu})\,,\nonumber
\end{align}
and $\mathcal T$, $\mathfrak A$ as in \cref{sec:theory}. Four signs depend on conventions that the transcription has to guess:
\begin{center}
\renewcommand{\arraystretch}{1.2}
\begin{tabular}{lll}
\hline
sign & multiplies & origin\\
\hline
$\sigma_\gamma$ & every term odd in $\gamma$ & the orientation of the gamma matrices against $\epsilon$\\
$\sigma_q$ & the $B$ connection & the $\text{U}\qty(1)$ charge of the spinors\\
$\sigma_\Omega$ & the $G$ terms & the lowering of the $\text{USp}\qty(4)$ index\\
$\sigma_{\mathcal A}$ & the 2-form terms & the coupling of the 2-forms to the spinors\\
\hline
\end{tabular}
\end{center}

Integrability fixes two of them. If $\mathcal D_\mu\varepsilon=0$ for every $\mu$, then also $\gamma^\nu[\mathcal D_\mu,\mathcal D_\nu]\varepsilon=0$. In a supersymmetric theory this is not a new condition: it must be a combination of the bosonic equations of motion and of terms that vanish on any Killing spinor, $\Delta\varepsilon$ and $[\mathcal D_\nu,\Delta]\varepsilon$. At $\mathcal A^{\mathfrak a}=0$, of the eight choices of $\qty(\sigma_\gamma,\sigma_q,\sigma_\Omega)$ exactly two pass
\begin{align}
\sigma_q=\sigma_\Omega=-\sigma_\gamma\,,
\end{align}
and for them
\begin{align}
\gamma^\nu[\mathcal D_\mu,\mathcal D_\nu]\varepsilon={}&\qty(-\frac12\mathcal E_{\mu\nu}\gamma^\nu+\frac{\iu}{12X^2}\mathcal E_B^\nu\gamma_{\mu\nu}-\frac{\iu}{6X^2}\mathcal E_{B\,\mu})\varepsilon\nonumber\\
&+\frac{\iu\sigma_\gamma X}{3\sqrt2}\qty(\mathcal E^I_{A\,\mu}-\frac12\mathcal E_A^{I\nu}\gamma_{\mu\nu})\Gamma_I\varepsilon+\dots\,,
\end{align}
where $\mathcal E_{\mu\nu}$ is the Einstein equation (left minus right side), and
\begin{align}
\mathcal E_{B\,\mu}&=-\nabla^\nu\qty(X^4G_{\mu\nu})+\frac18\epsilon_{\mu\nu\rho\sigma\tau}F^{I\nu\rho}F^{I\sigma\tau}\,,\nonumber\\
\mathcal E^I_{A\,\mu}&=-D^\nu\qty(X^{-2}F^I_{\mu\nu})+\frac14\epsilon_{\mu\nu\rho\sigma\tau}F^{I\nu\rho}G^{\sigma\tau}
\end{align}
are the $\text{U}\qty(1)$ and $\text{SU}\qty(2)$ equations in components. The dots are terms proportional to $\Delta\varepsilon$ and $[\mathcal D_\nu,\Delta]\varepsilon$. The scalar equation enters through the latter.
At $\mathcal A^{\mathfrak a}=0$ the two solutions are one theory. $\Gamma_4$ anticommutes with $\Gamma_{45}$ and with $\Gamma_I$, and commutes with $\Gamma_I\Gamma_{45}$. The redefinition
\begin{align}\label{eq:G4map}
\varepsilon\to\Gamma_4\varepsilon\,,\qquad \psi_\mu\to\Gamma_4\psi_\mu\,,\qquad \chi\to-\Gamma_4\chi
\end{align}
therefore flips the $B$ connection, the $\mathcal T$ term and the $F$ terms of $\mathcal D_\mu$ and $\Delta$, and keeps the $\text{SU}\qty(2)$ connection and the $G$ terms: it maps $\qty(\sigma_\gamma,\sigma_q,\sigma_\Omega)\to-\qty(\sigma_\gamma,\sigma_q,\sigma_\Omega)$. With the 2-forms present it fails, since $\Gamma_4$ commutes with $\Gamma_4$ but anticommutes with $\Gamma_5$.
The 2-forms select one of them. Under $B\to B+\dd\lambda$ the doublet rotates, $\mathcal A^{\mathfrak a}\to\mathcal A^{\mathfrak a}+c_\lambda\lambda\,\epsilon^{\mathfrak a\mathfrak b}\mathcal A^{\mathfrak b}$, and the spinor rotates with its charge, $\varepsilon\to\varepsilon-\sigma_q\frac{g_1}2\lambda\,\Gamma_{45}\varepsilon$. The covariance of $\mathcal F^{\mathfrak a}$ requires $c_\lambda=-g_1$, while that of the 2-form terms of $\mathcal D_\mu$ and $\Delta$ requires $c_\lambda=-\sigma_q g_1$. Hence $\sigma_q=+1$, and
\begin{align}
\qty(\sigma_\gamma,\sigma_q,\sigma_\Omega)=\qty(-,+,+)\,,
\end{align}
the values used in the main text. The remaining sign $\sigma_{\mathcal A}$ is a convention, since $\mathcal L_B$ is even in $\mathcal A^{\mathfrak a}$; we take $\sigma_{\mathcal A}=+1$.

With these signs the coefficients of $\mathcal L_F$ in \cref{sec:theory}, within the structure of Romans' action \cite{Romans:1985ps}, are fixed by requiring invariance under the variations at $\mathcal A^{\mathfrak a}=0$. On a pure-gauge gravitino $\psi_\mu=\mathcal D_\mu\varepsilon$ the Rarita--Schwinger term reduces, by the integrability identity above, to equations of motion plus terms in $\Delta\varepsilon$, which the mixing term must cancel on $\chi=\Delta\varepsilon$; this selects $\bar\Delta\gamma^\mu\chi$. In the dilatino equation the derivatives of $\varepsilon$ cancel only for the mixing $-\gamma^\mu\Delta\psi_\mu$, and what remains must be equations of motion, which fixes $\mathcal M$. The two mixings come out each other's conjugates, so the action is real.

Our signs are those of Romans' transformations \cite{Romans:1985ps}, read in our orientation, and those of Ohl and Uhlemann and of Nieder and Oz, once read consistently, are their image under \eqref{eq:G4map}. The action of Ohl and Uhlemann \cite[eq.~(2)]{Ohl:2010au} agrees with ours term by term through the dictionary
\begin{align}
\begin{gathered}
\xi=X^{-1}\,,\qquad \varphi=-\sqrt{\tfrac32}\,\log X\,,\qquad g=2g_2\,,\\
F^I_{\text{OU}}=\tfrac12F^I\,,\qquad f=\tfrac12G\,,\qquad \chi_{\text{OU}}=-\chi\,.
\end{gathered}
\end{align}
Their signature is $\qty(+,-,-,-,-)$, so that $\gamma^\mu=\iu\gamma^\mu_{\text{OU}}$. Their spinors are symplectic Majorana, so a cross term $\bar\psi\chi$ written once stands for both orderings and carries a factor $\frac12$ in our Dirac normalization. Their symplectic metric $\Omega$, which multiplies the $G$ terms, gives $\sigma_\Omega=-1$, and the comparison holds at $\qty(\sigma_\gamma,\sigma_q,\sigma_\Omega)=\qty(+,-,-)$. The transcription of Nieder and Oz \cite{Nieder:2000kc}, with their gamma matrices identified with ours and their $\text{U}\qty(1)$ potential taken as $a_{\text{NO}}=+B/2$, gives $\qty(+,+,+)$, which fails the integrability test. With $a_{\text{NO}}=-B/2$, which flips $\sigma_q$ and $\sigma_\Omega$ together, it becomes $\qty(+,-,-)$. This is not an inconsistency of \cite{Nieder:2000kc}: they fix no orientation, and they write the field equations at $a_{\text{NO}}=0$, where the Chern--Simons term, the one place an orientation would enter, drops out, so neither choice is tested there.

\section{Finite counterterms and renormalization scheme}
\label{app:counterterms}

In \cref{sec:thermo} we worked in the renormalization
scheme defined by the counterterms in \eqref{eq:counterterms}.
Here we discuss the dependence of the thermodynamic quantities
on the addition of finite local covariant counterterms and
subsequently restrict our attention to the supersymmetric locus.

\subsection{Scheme dependence of the thermodynamic quantities}\label{app:scheme}

The finite counterterms constructed from the boundary metric,
the scalar and the gauge fields that contribute on our ansatz
can be parametrized as
\begin{align}\label{eq:finitecounterterms}
 \mathcal L_{\text{fin}}=
 c_{R^2}\frac{\bar R^2}{g^3}
 +c_{F^2}\frac{F^I_{ij}F^{Iij}}{g}
 +c_{X^2}\frac{(X-1)^2}{gr_c^2}
 +c_{RX}\frac{(X-1)\bar R}{g^2r_c}\,.
\end{align}
The coefficients $c_{R^2}$, $c_{F^2}$, $c_{X^2}$ and
$c_{RX}$ are not fixed by the requirement of finiteness
of the on-shell action. Their contribution to the
holographic stress tensor follows from
\eqref{eq:BYtensor}. In particular, the energy in
\eqref{eq:thermalenergy} is shifted by
\begin{align}\label{eq:finiteenergy}
 E_{\text{fin}}=-\frac{c_t\,\mathrm{Vol}_\Sigma}{16\pi G_5c_\Sigma g^3}\qty[72c_{R^2}\kappa^2+6c_{F^2}\qty(\kappa-\upsilon_0^2)^2+2g^4c_{X^2}\widehat{X}_0^2-12g^2c_{RX}\kappa\widehat{X}_0]\,,
\end{align}
where $\widehat{X}_0=c_\Sigma^2X_0$.
The finite counterterms contribute equally to the two
actions $I_{\text M}$ and $I_{\text P}$. Since the
integrand of the finite boundary action depends on
$c_t$ only through the volume element, its contribution
to the on-shell action is related to
\eqref{eq:finiteenergy} by
\begin{align}\label{eq:finiteaction}
 I_{\text{fin}}=\beta E_{\text{fin}}\,.
\end{align}
The entropy and the electric charges are unaffected by
\eqref{eq:finitecounterterms}. The quantum statistical
relations \eqref{eq:QSRM} and \eqref{eq:QSRP} therefore
hold independently of the choice of the coefficients
in \eqref{eq:finitecounterterms}.

Another ambiguity in the definition of the energy is
associated with the choice of conformal representative
of the boundary metric. A constant shift of the radial
coordinate induces a Weyl rescaling
\begin{align}
 g_{(0)}\longrightarrow \eu^{2\ell_0}g_{(0)}\,,
 \qquad
 X_0\longrightarrow \eu^{-2\ell_0}X_0\,.
\end{align}
Using the transformation of the coefficients in the
asymptotic expansion of \cref{sec:UVexp}, we find
\begin{align}\label{eq:thermalweyl}
\begin{aligned}
 \Delta E&=-\frac{c_t\,\mathrm{Vol}_\Sigma}{16\pi G_5c_\Sigma}\,\ell_0\qty[3g\widehat{X}_0^2-\frac{3\qty(\kappa-\upsilon_0^2)^2}{4g^3}]\,,\\
 \Delta I_{\text{M,P}}&=\beta\Delta E\,.
\end{aligned}
\end{align}
The quantities $\beta$, $\Phi$, $\mathcal S$, $Q_{\text M}$
and $Q_{\text P}$ remain unchanged. In particular,
the dependence of the energy and the on-shell action
on the constant Weyl rescaling vanishes when
\begin{align}
 2g^2\widehat{X}_0=\pm(\kappa-\upsilon_0^2)\,.
\end{align}
The supersymmetric boundary conditions satisfy one of
these two relations.

\subsection{Finite counterterms on the supersymmetric locus}
\label{app:susycounterterms}

We now restrict to the supersymmetric locus, on which
the source of the scalar is fixed by
\begin{align}
 \widehat{X}_0=\frac{\upsilon_0^2-\kappa}{2g^2}\,.
\end{align}
Substituting this relation into \eqref{eq:finiteenergy},
we obtain the contribution of the finite counterterms
to $\mathcal E_{\text M}$ and $\mathcal E_{\text P}$,
\begin{align}\label{eq:finitecasimir}
 E_{\text{fin}}=-\frac{c_t\,\mathrm{Vol}_\Sigma}{64\pi G_5c_\Sigma g^3}\qty[288c_{R^2}\kappa^2+\qty(24c_{F^2}+2c_{X^2})\qty(\kappa-\upsilon_0^2)^2+24c_{RX}\kappa\qty(\kappa-\upsilon_0^2)]\,.
\end{align}
Since the finite counterterms in
\eqref{eq:finitecounterterms} do not contribute to the
electric charges, the shift is
the same for $\mathcal E_{\text M}$ and $\mathcal E_{\text P}$.

The boundary sources discussed in \cref{sec:sources} form
the Weyl multiplet of four-dimen\-sional $\mathcal N=2$
conformal supergravity. In a supersymmetric
renormalization scheme the finite counterterms must
admit a supersymmetric completion in terms of the
fields of this multiplet. In the absence of sources
for compensating multiplets, the relevant
four-derivative invariants are the Weyl-squared
invariant and the kinetic-multiplet invariant, whose
sum gives the supersymmetric Gauss--Bonnet invariant.
To evaluate these invariants on our background we use
the field theory normalization of the sources
introduced in \cref{sec:sources}. In particular,
$\mathcal X=2g^2X_0$ and the curvature of the
$\text{SU}\qty(2)_R$ connection is
$\mathcal F=\dd{\mathcal A}+\mathcal A\wedge\mathcal A$.
The curvature $R(V)$ appearing in the conformal
supergravity invariants is normalized as
$R(V)=2\mathcal F$.
The boundary metric is conformally flat and satisfies
\begin{align}
 R_{ij}R^{ij}-\frac13R^2=0\,.
\end{align}
Moreover, the 2-form sources and the field strength
of the $\text{U}\qty(1)_r$ background vanish. The
remaining terms in the bosonic parts of the two
invariants are proportional, on our background, to
the combination
\begin{align}\label{eq:susyctinvariant}
 12\mathcal X^2+R(V)\cdot R(V)\,,
\end{align}
where the contraction of $R(V)$ includes a trace
over the $\text{SU}\qty(2)_R$ indices.
Using the supersymmetric boundary conditions we find
\begin{align}
 12\mathcal X^2+R(V)\cdot R(V)
 =
 12\mathcal X^2
 -\frac{12(\upsilon_0^2-\kappa)^2}{c_\Sigma^4}
 =0\,.
\end{align}

In terms of the field theory sources, the contribution
of the finite counterterms in \eqref{eq:finitecounterterms}
to the boundary action can be written as the integral
of the following density,
\begin{align}
 \frac{1}{4g^3}\qty[
 4c_{R^2}R^2
 -c_{F^2}R(V)\cdot R(V)
 +c_{X^2}\mathcal X^2
 -2c_{RX}\mathcal X R
 ]\,.
\end{align}
Matching this expression to the combination in
\eqref{eq:susyctinvariant} gives
\begin{align}\label{eq:susyctcoefficients}
 c_{R^2}=c_{RX}=0\,,
 \qquad
 c_{X^2}=-12c_{F^2}\,.
\end{align}
Substituting \eqref{eq:susyctcoefficients} into
\eqref{eq:finitecasimir} we obtain
\begin{align}
 E_{\text{fin}}=0\,.
\end{align}
Thus the finite supersymmetric invariants considered
above do not modify $\mathcal E_{\text M}$ and $\mathcal E_{\text P}$ on our class of
supersymmetric backgrounds. In particular, they do not
affect the comparison with the field theory calculation
in \cref{sec:anomalies}.
This argument concerns the ambiguity associated with
the addition of finite supersymmetric invariants and
does not constitute a general construction of
supersymmetric holographic renormalization for Romans'
supergravity.

\newpage
\bibliographystyle{JHEP}
\bibliography{biblio.bib}

\end{document}